\documentclass[11pt, english]{article} 

\usepackage[utf8]{inputenc}

\usepackage[T1]{fontenc}

\usepackage{amsmath,amsthm,amssymb,bm,mathrsfs,MnSymbol,empheq}

\usepackage{enumitem}

\usepackage{cite}
\usepackage{hyperref}
\hypersetup{colorlinks, linkcolor={blue}, citecolor={blue}, urlcolor={blue}}
\usepackage[nameinlink]{cleveref}

\usepackage[text={16cm, 23cm}, centering, a4paper]{geometry}
\allowdisplaybreaks 

\usepackage{aliascnt}

\newtheorem{theorem}{Theorem}[section]

\newaliascnt{lemma}{theorem}
\newtheorem{lemma}[lemma]{Lemma}
\aliascntresetthe{lemma}

\newaliascnt{proposition}{theorem}
\newtheorem{proposition}[proposition]{Proposition}
\aliascntresetthe{proposition}

\newaliascnt{definition}{theorem}
\newtheorem{definition}[definition]{Definition}
\aliascntresetthe{definition}

\newaliascnt{remark}{theorem}
\newtheorem{remark}[remark]{Remark}
\aliascntresetthe{remark}

\newaliascnt{example}{theorem}

\aliascntresetthe{example}

\newaliascnt{assumption}{theorem}
\newtheorem{assumption}[assumption]{Assumption}
\aliascntresetthe{assumption}

\newaliascnt{rn}{theorem}
\newtheorem{rn}[rn]{Remark and Notation}
\aliascntresetthe{rn}

\newaliascnt{corollary}{theorem}
\newtheorem{corollary}[corollary]{Corollary}
\aliascntresetthe{corollary}

\crefname{theorem}{theorem}{theorems}
\Crefname{theorem}{Theorem}{Theorems}

\crefname{lemma}{lemma}{lemmas}
\Crefname{lemma}{Lemma}{Lemmas}

\crefname{proposition}{proposition}{propositions}
\Crefname{proposition}{Proposition}{Propositions}

\crefname{definition}{definition}{definitions}
\Crefname{definition}{Definition}{Definitions}

\crefname{remark}{remark}{remarks}
\Crefname{remark}{Remark}{Remarks}

\crefname{example}{example}{examples}
\Crefname{example}{Example}{Examples}

\crefname{assumption}{assumption}{assumptions}
\Crefname{assumption}{Assumption}{Assumptions}

\crefname{rn}{remark and notation}{remarks and notation}
\Crefname{rn}{Remark and Notation}{Remarks and Notation}

\crefname{corollary}{corollary}{corollaries}
\Crefname{corollary}{Corollary}{Corollaries}

\numberwithin{equation}{section}

\newcommand{\tabs}[1]{\vert #1 \vert}
\newcommand{\tnorm}[1]{\Vert #1 \Vert}
\newcommand{\abs}[1]{\left\lvert #1 \right\rvert}
\newcommand{\norm}[1]{\left\lVert #1 \right\rVert}
\newcommand{\ddd}{\,d}
\newcommand{\R}{\mathbb{R}}
\newcommand{\N}{\mathbb{N}}
\newcommand{\Indi}{\boldsymbol{1}}
\newcommand{\MF}{\mathrm{MF}}
\newcommand{\bmo}{\mathrm{BMO}}

\DeclareMathOperator{\diag}{diag}
\DeclareMathOperator*{\esssup}{ess\,sup}
\DeclareMathOperator*{\essinf}{ess\,inf}

\title{Super- and Quadratic-Hedging Mean-Field Games as\\
Risk Aversion Limits of Portfolio Games}
\author{Dirk Becherer \thanks{Humboldt-Universität zu Berlin, Berlin, Germany (dirk.becherer+at+hu-berlin.de).}
\and Stefanie Hesse \thanks{Humboldt-Universität zu Berlin, Berlin, Germany (stefanie.hesse+at+hu-berlin.de).}
\and Ludovic Tangpi \thanks{Princeton University, Princeton, USA (ludovic.tangpi+at+princeton.edu).}}
\date{November 30, 2026}

\begin{document}

\maketitle

\begin{abstract}
We introduce a novel superhedging mean-field game and show that it arises as an infinite risk aversion limit of a mean-field game of competitive investment and hedging under exponential utility preferences, as relevant mean-field quantities converge. In the opposite regime of vanishing risk aversion, we identify another limiting game, namely a quadratic hedging mean-field game. Moreover, we reveal a further connection between the exponential and quadratic hedging games through an analytic expansion of equilibrium strategies under liability perturbations. For each of the three games, we establish existence and uniqueness of the mean-field equilibrium. Our analysis reveals one-to-one connections between equilibria of the superhedging mean-field game, minimal supersolutions of an associated McKean-Vlasov BSDE, and minimal supersolutions of a corresponding non-McKean-Vlasov BSDE. The latter characterize the solution of an associated single-agent control problem, from which the mean-field equilibrium can be constructed directly. Analogous correspondences and single-agent characterizations are established for the other two mean-field games. 
\end{abstract}


\section{Introduction}

We study the small and large risk aversion limits of a mean-field game of competitive investment and hedging under exponential utility preferences in an incomplete market, when the risk aversion vanishes or tends to infinity. Agents have access to the same  financial market, but their contingent claim liabilities depend on both common and idiosyncratic risk factors. Agents can differ in their competition weights and, in the exponential utility mean-field game, in their individual risk aversion parameters and initial capital endowments. We show how, in the limit of vanishing risk tolerance or vanishing risk aversion, novel mean-field games of superhedging and, respectively, quadratic hedging arise. For each of the three mean-field games, we establish well-posedness of the mean-field equilibrium (MFE) and show how it can be constructed in three different ways, namely from the (minimal super-)solution of a suitable McKean-Vlasov backward stochastic differential equation (BSDE), from the (minimal super-)solution of an associated BSDE that is not of McKean-Vlasov type, and from the solution of an associated single-agent problem. This also yields sensitivity results for MFE strategies to perturbations in the liabilities. 

\paragraph{Motivation and relation to the literature.}

Portfolio optimization under exponential (CARA) utility preferences is a classical problem for optimal investment and hedging in incomplete markets; see, e.g., Rouge and El Karoui \cite{rouge2000pricing}, Delbaen et al. \cite{delbaen2002exponential}, Mania and Schweizer \cite{mania2005dynamic} and Hu et al. \cite{hu2005utility}. At the single-agent level, there is a well-known connection between exponential utility maximization and superhedging as well as quadratic hedging. In particular, the compensating capital, that is the initial capital that makes the maximal expected exponential utility in the presence of a contingent claim equal to that in its absence (also called the utility indifference value), together with the corresponding utility indifference hedging strategy, converge, in the limit of vanishing risk tolerance or vanishing risk aversion, to the superhedging price and strategy or, respectively, to a quadratic hedging price and strategy; see for instance Mania and Schweizer \cite{mania2005dynamic} and references therein. Thus, exponential utility maximization provides a connection to two classical hedging problems arising in distinct asymptotic regimes. The quadratic hedging problem goes back to the theories of risk minimization and mean-variance hedging; see Föllmer and Sondermann \cite{foellmer1986hedging}, Schweizer \cite{schweizer2001a} and references therein. Superhedging, in contrast, characterizes the minimal initial capital required to dominate a contingent claim almost surely  through dynamic hedging; see, e.g., El Karoui and Quenez \cite{el1995dynamic} and Kramkov \cite{kramkov1996optional}. This naturally raises the question of whether an analogous connection can be established when the underlying optimization problems are replaced by a game between multiple agents. 

Our paper builds on portfolio games with relative performance concerns, as in Espinosa and Touzi \cite{espinosa2010stochastic,espinosa2015optimal} which were subsequently studied in, e.g., \cite{lacker2019mean,fu2023mean1,tangpi2024optimal,becherer2027common}. The idea behind these games is that agents not only maximize their own utility, but also compare their performance with that of their peers. The competition weight parameter specifies how strongly the player relates to the average performance of her peers. In addition to existence and uniqueness of equilibria for such mean-field portfolio games, Fu and Zhou \cite{fu2023mean1} study asymptotic expansions around the (standard) benchmark case of vanishing competition weight, while Tangpi and Zhou \cite{tangpi2024optimal} also study the effect of relative performance concerns via the competition indifference capital, the initial capital compensation that leaves the relative utility unchanged for an investor with and without (i.e.\ zero competition weight) performance concerns. The present paper studies limiting mean-field game structures for mean-field games of competitive investment and hedging under exponential utility preferences which are related to asymptotics of the risk aversion. While some related convergence results for vanishing risk aversion were obtained in Becherer and Hesse \cite{becherer2027common}, we note that our dynamic formulation of the limiting quadratic hedging MFG additionally identifies the limiting compensating capital process; see \Cref{remark:BHref} for a comparison of the results. Beyond risk aversion asymptotics, we study the sensitivity of mean-field equilibrium strategies to perturbations of the terminal claim in each mean-field game. The effect of the competition weight is even explicit in the representation of the MFE strategies that we obtain.

\paragraph{Main contributions and methodology.}
We show in \Cref{theorem:SuperConvergenceIntro,theorem:L2QConvergence} how known classical limiting relations between exponential utility maximization and superhedging as well as quadratic hedging for vanishing risk tolerance and vanishing risk aversion can be extended from single-agent problems \cite{mania2005dynamic} to limiting results at the level of mean-field games.

We prove convergence for both the compensating capital process and the optimal strategy adjustment of the exponential MFG, the latter being given by the difference between the equilibrium strategies for such MFGs posed with and without the contingent claim liability. Those processes converge to the corresponding mean-field price processes and respective strategies of the superhedging and quadratic hedging MFGs. If the exponential MFG problem is already posed under a martingale measure (that is, when the market price of risk is zero), the optimal strategy adjustment coincides with the MFE strategy, so that one obtains convergence of the MFE strategy itself; see the penultimate paragraph in \Cref{subsec:mainResults}. We further establish well-posedness of the MFG for each of the three games; see \Cref{theorem:wellPosedExpMFG,theorem:wellPosedSuperMFG,theorem:wellPosedMVMFG}. 

We formulate, in \Cref{definition:MFEmvMFG}, the MFG of quadratic hedging in a dynamic sense (in comparison to \cite[Sec.~7]{becherer2027common}). At any time $t$, the representative agent chooses both the current capital and the strategy to minimize the conditional quadratic hedging error against the mean-field adjusted claim, consisting of the contingent claim and the mean-field term. This formulation naturally yields both a mean-field quadratic hedging price process and a mean-field quadratic hedging strategy. Our convergence result, \Cref{theorem:L2QConvergence}, demonstrates that, as risk aversion vanishes, the compensating capital process and optimal strategy adjustment of the exponential MFG converge to the aforementioned processes. The vanishing risk tolerance regime leads to a different limiting MFG of superhedging. We introduce a new MFG of this type, in which, at any time $t$, the representative agent seeks the minimal current capital from which the mean-field adjusted claim can be superreplicated (see \Cref{definition:MFESuperhedgingMFG}). This formulation naturally yields both a mean-field superhedging price process and a mean-field superhedging strategy. The convergence result of \Cref{theorem:SuperConvergenceIntro} reveals how, as risk tolerance vanishes (i.e.\ risk aversion tends to infinity), the compensating capital process and optimal strategy adjustment of the exponential MFG converge to these processes. To the best of our knowledge the superhedging mean-field game, and its emergence as an infinite risk aversion limit of an exponential MFG, is a new contribution to the literature. For this reason, the main focus of the present paper is on these two aspects.

From a methodological point of view, we exploit that all three mean-field games share a common structure. Mean-field equilibria, (minimal super-)solutions of a characterizing McKean-Vlasov BSDE, and (minimal super-)solutions of a BSDE without mean-field terms are in one-to-one connection, while the latter BSDE also characterizes the solution of a single-agent problem. More precisely, we show for each game that mean-field equilibria are in one-to-one connection with (minimal super-)solutions of an associated McKean-Vlasov BSDE (see \Cref{prop:characterization.mfg.hedging}, proof of \Cref{theorem:wellPosedExpMFG}, and proof of \Cref{theorem:wellPosedMVMFG}). The latter are in one-to-one connection to (minimal super-)solutions of an associated BSDE that is not of McKean-Vlasov type (see \Cref{prop:characterization.mfg.hedging}, proof of \Cref{lemma:SoluMKVbsdeOld}, and proof of \Cref{lemma:Alpha0SoluMKVbsde}). Finally the (minimal super-)solution of the latter BSDE characterizes the solution of an associated single-agent problem (see \Cref{proposition:ReprMFESuperMFG}, \Cref{corollary:RepresentationMFEExpMFG} and \Cref{corollary:RepresentationMFEmvMFG}). By proving well-posedness of the (minimal super-)solution of the BSDE, we obtain existence and uniqueness for the related problems at all four levels of correspondences, in particular of the MFE in \Cref{theorem:wellPosedExpMFG,theorem:wellPosedSuperMFG,theorem:wellPosedMVMFG}. Moreover, these correspondences yield three different ways to construct the MFE, one from the solution of a single-agent control problem, one from the (minimal super-)solution of a BSDE, and one from the (minimal super-)solution of a McKean-Vlasov BSDE; see \Cref{proposition:ReprMFESuperMFG} and \Cref{corollary:RepresentationMFEExpMFG,corollary:RepresentationMFEmvMFG}. 

Moreover, the compensating capital and optimal strategy adjustment for the exponential MFG, as well as the mean-field price processes and mean-field hedging strategies in the superhedging and quadratic hedging MFG, are all obtained by applying the same mapping to the (minimal super-)solution of an associated BSDE (cf.\ \Cref{lemma:DffProcessSOluMFBSDEAndTauConstruction} combined with \Cref{proposition:WellPosedMFIndifference}, and \Cref{proposition:ReprMFESuperMFG} and \Cref{corollary:RepresentationMFEmvMFG}). To obtain the convergence results, we therefore first establish convergence of the underlying BSDEs in \Cref{subsec:ConvBSDEs}. In \Cref{subsec:convergenceExpMFG} we then use the common mapping to prove convergence of the compensating capital and optimal strategy adjustment of the exponential MFG as risk tolerance and risk aversion vanish. In the regime of vanishing risk aversion, we additionally establish a rate of convergence. 

In addition to risk aversion asymptotics, we study in \Cref{sec:ComparativeStatics} the sensitivity of mean-field equilibrium strategies to changes in the liability profile, arising from perturbations of the representative agent's contingent claim. In the exponential game the MFE strategy admits an expansion for small perturbations of the liability profile  (\Cref{proposition:ExpStatTerminal}) and reveals a further connection between exponential and quadratic hedging MFGs (see the discussion following \Cref{proposition:ExpStatTerminal}). The MFE strategy is linear in the liability profile in the quadratic hedging game (\Cref{proposition:L2StatTerminal}) and locally $\frac{1}{2}$-Hölder continuous in the liability profile in the superhedging game (\Cref{proposition:SuperStatTerminal} and subsequent comment). Again all these results are obtained by first establishing corresponding results on the level of BSDEs (\Cref{lemma:BSDEVarepsBSuperConv,lemma:ExpStatBSDETerminal}, and the proof of \Cref{proposition:L2StatTerminal}) and then lifting them to the level of MFE strategies using their construction from the (minimal super-)solution of  the BSDEs.

\paragraph{Organization of the paper.}
\Cref{sec:mainStatements} introduces the stochastic basis and financial market and formulates the exponential, superhedging, and quadratic hedging mean-field games. It also states the well-posedness results for the three equilibrium problems and our main convergence theorems. \Cref{sec:WellposednessAndCharMFE} proves the well-posedness statements and provides the structural characterization of the corresponding mean-field equilibria through single-agent problems, BSDEs and McKean-Vlasov BSDEs. \Cref{sec:asymptoticAnalysis} establishes asymptotic results for the associated quadratic BSDEs in \Cref{subsec:ConvBSDEs}, which provides the basis to then prove convergence at the mean-field level for both vanishing and infinite risk aversion in \Cref{subsec:convergenceExpMFG}.  \Cref{sec:ComparativeStatics} studies the sensitivity of mean-field equilibrium strategies to perturbations of the liability profiles. \Cref{sec:Conclusion} summarizes the main results. Auxiliary results and supplementary proofs are in the \hyperref[sec:appendix]{Appendix}.

\section{Main Statements}\label{sec:mainStatements}

In this section, we introduce the stochastic basis and the notation of function spaces used throughout the paper in \Cref{subsec:StochBasis}, followed by the financial market framework in \Cref{subsec:FinancialMarketFramework}. In \Cref{subsec:mainResults}, we then define the three mean-field games and state our main results.

\subsection{Stochastic Basis and Notions of Spaces}\label{subsec:StochBasis}

Let $(\Omega, \mathcal{F}, \mathbb{P})$ be a probability space  carrying  independent Brownian motions $W^0,W^{\perp,0}, W^{\perp,1}$ of dimension $d^0, d^{\perp, 0}$ and $d^{\perp, 1}$, where $d^0\ge 1$ and $d^{\perp,0} + d^{\perp, 1}=:d^\perp \ge 0 $. Let $W^\perp=(W^{\perp,0}, W^{\perp,1})$ be the resulting $d^\perp$-dimensional Brownian motion.  Fix a finite time horizon $T>0$. Let $\mathbb{F}^{W^0,W^{\perp, 0}}=(\mathcal{F}_t^{W^0,W^{\perp, 0}})_{t\in [0,T]}$ and $\mathbb{F}^{W^0,W^\perp}=(\mathcal{F}_t^{W^0,W^{\perp}})_{t\in [0,T]}$ denote the natural filtrations generated by $(W^0, W^{\perp,0})$ and  $(W^0, W^{\perp})$. Let $\mathcal{F}_0$ be a $\sigma$-field independent of $\mathcal{F}_T^{W^0,W^\perp}$. The overall filtration $\mathbb{F}$ is the usual augmentation of $(\mathcal{F}_0 \lor \mathcal{F}_t^{W^0,W^{\perp}})_{t\in [0,T]}$ and  $\mathbb{F}^0:=\mathbb{F}^{W^0,W^{\perp,0}}$ is the common noise filtration. Alternatively, $\mathbb{F}^0$ may be taken to be the usual augmentation of $\mathbb{F}^{W^0,W^{\perp,0}}$. Either convention may be used throughout the paper. 

For any sub-filtration $\mathbb{G}\subseteq \mathbb{F}$, let $\mathcal{P}(\mathbb{G})$ denote the predictable $\sigma$-field on $\Omega\times[0,T]$ w.r.t.\ $\mathbb{G}$. A process which is $\mathcal{P}(\mathbb{G})$-measurable is called $\mathbb{G}$-predictable. 

We next introduce some spaces used throughout the paper. Let $\mu$ denote a generic probability measure on $(\Omega,\mathcal{F})$. For a sub-$\sigma$-algebra $\mathcal{G}\subseteq \mathcal{F}$, let $L^0(\mathcal{G})$ denote the space of $\mathcal{G}$-measurable random variables. Let $L^\infty(\mu)$ denote the space of bounded random variables $X$ with $\tnorm{X}_{{L^\infty(\mu)}}=\esssup \abs{X}=\inf \{c: \mu(\tabs{X}>c)=0\}<\infty$, and let $L^p(\mu)$ denote the space of random variables $X$ with $\tnorm{X}_{{L^p(\mu)}}^p:=(\mathbb{E}^{\mu}[\abs{X}^p])<\infty$ for $p\in (0,\infty)$, where $\tnorm{\cdot}_{L^p(\mu)}$ is merely a quasi-norm if $p\in (0,1)$.

Let $\mathbb{S}(\mu)$ denote the space of $\R$-valued $\mathbb{F}$-adapted càdlàg semimartingales w.r.t. the measure $\mu$. For $p\in (0,\infty]$, let $\mathbb{S}^p(\mu)$ be the space of $Y\in \mathbb{S}(\mu)$ such that $\tnorm{Y}_{\mathbb{S}^p(\mu)}:=\tnorm{\sup_{t\in [0,T]}\tabs{Y_t}}_{L^p(\mu)}<\infty$. For $p\in (0,1)$, this is again just a quasi-norm. We say a càdlàg semimartingale $Y\in \mathbb{S}(\mu)$ is of class $D(\mu)$, if the collection $\{Y_\tau:  \text{ $\tau$ is $[0,T]$-valued stopping time}\}$ is uniformly $\mu$-integrable. 

For $n\in \N$ let $\mathbb{H}^{2}(\mu,\R^n)$ denote the space of $\mathbb{F}$-predictable $\R^n$-valued processes $Z$ satisfying  $\tnorm{Z}_{\mathbb{H}^2(\mu)}^2:=\mathbb{E}^\mu[\int_0^T \abs{Z_t}^2 \ddd t]<\infty$. We also recall the BMO spaces. Let $M$ be a uniformly integrable $\mu$-martingale with $M_0=0$. For $p\in[1,\infty)$, set $\tnorm{M}_{\bmo_p(\mu)}=\sup_\tau \tnorm{\left(\mathbb{E}^{\mu}[\tabs{M_T-M_\tau }^p \vert \mathcal{F}_\tau]\right)^{1/p}}_{L^\infty(\mu)}$ where the supremum is taken over all stopping times $\tau\le T$. If $M$ is a continuous square-integrable $\mu$-martingale with $M_0=0$, then $\tnorm{M}_{\bmo_2(\mu)}=\sup_\tau \tnorm{\left(\mathbb{E}^{\mu}[[M]_T-[M]_\tau  \vert \mathcal{F}_\tau]\right)^{1/2}}_{L^\infty(\mu)}$ (see \cite{kazamaki1994continuous}) and by \cite[Corollary~2.1]{kazamaki1994continuous}, the norms $\norm{\cdot}_{\bmo_p(\mu)}$ are equivalent for all $p\in [1,\infty)$. Denote the corresponding space of martingales by $\bmo(\mu)$. Finally, let $\mathbb{H}_{\bmo}^2(\mu, \R^n)$ denote the space of $\mathbb{F}$-predictable  $\R^n$-valued stochastic processes $Z$ for which $\tnorm{Z}_{\mathbb{H}_{\bmo}^2(\mu, \R^n)}^2:=\sup_{t\in [0,T]}\tnorm{\mathbb{E}^\mu[\smallint_t^T \tabs{Z_s}^2 \ddd s \vert \mathcal{F}_t]}_{L^\infty(\mu)}$ is finite, where the supremum is taken over  deterministic times $t$. Since throughout the paper $\mathbb{H}_{\bmo}^2$ is used for Brownian integrands, this agrees with the usual formulation in terms of stopping times. More precisely, see \cite[Theorem~10.9 and its proof]{he1992semimartingale}, if $W^\mu$ is an $n$-dimensional $\mu$-Brownian motion, then $Z$ is in $\mathbb{H}_{\bmo}^2(\mu, \R^n)$ if and only if $\int_0^\cdot Z_s \ddd W_s^\mu\in \bmo(\mu)$, and 
\begin{align}
    \norm{Z}_{\mathbb{H}_{\bmo}^2(\mu, \R^n)}=\norm{\int_0^\cdot Z_s \ddd W_s^\mu}_{\bmo_2(\mu)}. \label{H2BMOEqualBMO2Mu}
\end{align}
For brevity, we simply write $\mathbb{E}$ for expectations $\mathbb{E}^{\mathbb{P}}$ under $\mathbb{P}$.

\subsection{Financial Market Framework}\label{subsec:FinancialMarketFramework}

The market contains a riskless numeraire asset (with unit price one) and $d^0$ risky assets, whose (discounted) price processes evolve as an It\^{o} process, described by the SDE
\begin{equation}
    \ddd S_t=\diag(S_t)\sigma_t(\varphi_t\ddd t + \ddd W_t^0), \quad t\in [0,T], \label{MertonSDE}
\end{equation}
with $S_0\in (0,\infty)^{d^0}$, where $\diag(x)$ denotes the $d^0\times d^0$ diagonal matrix with entries $x\in \R^{d^0}$ on the diagonal. The market price of risk $\varphi$ is an $\mathbb{F}^0$-predictable, $\R^{d^0}$-valued and bounded process. The volatility $\sigma$ is an $\R^{d^0\times d^0}$-valued, $\mathbb{F}^0$-predictable process such that $\sigma_t$ is invertible ($\mathbb{P}\otimes dt$-a.e.) and integrable with respect to
\begin{equation}
	\widehat{W}^0:=W^0+\int_0^\cdot  \varphi_t \ddd t.\label{DefWHat}
\end{equation}

An investment strategy $\vartheta$ is taken to be an $\mathbb{F}$-predictable, $S$-integrable, $\R^{d^0}$-valued process. A strategy $\vartheta$ describes the dynamic holding of risky assets $S$ over time. The discounted gains process associated with the strategy $\vartheta$ is given by 
\begin{equation}
	\left(\int_0^t \vartheta_s \cdot \ddd S_s\right)_{t\in [0,T]}.\label{DPP}
\end{equation}
We define $\Sigma_t:=(\diag(S_t^i)_{i\in \{1,\dotsc, d^0\}})\sigma_t$, {write $\Sigma^\top$ for the process of transposed matrices}, and will use the parametrization $\theta=\Sigma^\top\vartheta$ to simplify the exposition in the following, keeping in mind that by 
\begin{equation}
	\theta(\vartheta):=\Sigma^{\top}\vartheta\quad \text{and}\quad \vartheta(\theta):=(\Sigma^{\top})^{-1}\theta \label{parametrizationVarthetaTheta}
\end{equation}
we have a bijection between the parameterizations of strategies $\theta$ and $\vartheta$. The discounted gains process \eqref{DPP} can thereby simply be written as 
\begin{equation}
	\left(\int_0^t \theta_s \cdot  \ddd \widehat{W}_s^0\right)_{t\in [0,T]}.\label{eq:gainsintegral}
\end{equation}

\begin{remark}
   1. The financial market is in general incomplete as the market price of risk $\varphi$ and the volatility $\sigma$ may depend on both $W^0$ and $W^{\perp,0}$. In particular, the model covers, for example, stochastic volatility models in which even European put or call options are not replicable.\\
   2. Henceforth, we call a probability measure $Q \ll \mathbb{P}$ on $(\Omega,\mathcal{F})$ a martingale measure, if $\widehat{W}^0$ (or, equivalently, $S$) is a local $\mathbb{F}$-martingale under $Q$. In that case, $\widehat{W}^0$ is even a $Q$-martingale and a $Q$-Brownian motion by L\'{e}vy's characterization. Clearly, gains processes as in \eqref{eq:gainsintegral}  are local martingales under such $Q$. We note that in general there are infinitely many martingale measures. 
\end{remark}

\subsection{Main Results}\label{subsec:mainResults}

Our main objective is to identify a superhedging mean-field game as the infinite risk aversion limit of an exponential MFG of competitive investment and hedging. We also study the opposite regime of vanishing risk aversion, which leads to a mean-field game of quadratic hedging type. In this subsection, we formulate the three mean-field games, state the corresponding assumptions, and give an overview of our main results. Throughout this paper, uniqueness of a strategy $\theta$ is understood up to indistinguishability of the associated gains process $\int_0^\cdot \theta_s \ddd \widehat{W}_s^0$.  

The following standing assumption will be in force throughout.

\begin{assumption}\label{ass:AinitialSigmaFieldIntro}
\begin{enumerate}
    \item The (representative) agent's contingent claim $\xi$ satisfies $\xi\in L^\infty(\mathcal{F}_T)$.
    \item The (representative) agent's competition weight $\rho\in L^\infty(\mathcal{F}_0)$ satisfies $\mathbb{E}[\rho]\neq 1$. 
\end{enumerate}
\end{assumption} 

For the exponential MFG and the convergence results, we additionally impose the following assumption. 
\begin{assumption}\label{ass:AinitialSigmaFieldExpIntro}
    The (representative) agent's initial capital endowment $x_0$ satisfies $x_0\in L^2(\mathcal{F}_0, \mathbb{P})$.
\end{assumption}
We consider possibly random risk aversion coefficients from the set 
\begin{equation*}
    \mathcal{A}:=\{\alpha\in L^\infty(\mathcal{F}_0): \alpha \text{ is strictly positive, and bounded away from $0$}\}.
\end{equation*}

\paragraph{The Exponential MFG}

In the exponential MFG, we consider an investor who aims to maximize her relative utility with respect to the mean-field (e.g., industry) average by finding an optimal investment \textit{and} (partial) hedging strategy given her liabilities $\xi$ in the financial market ($S$, respectively $\widehat{W}^0$), in competition with other agents who trade in the same market. An equilibrium to our MFG of investment and hedging is then defined as described below.

\begin{definition}[MFE of Exponential MFG] \label{definition:ExpMFG}
    For risk aversion $\alpha\in \mathcal{A}$ we call a pair $(\theta,F)\in \mathbb{H}_{\bmo}^2\times L^0(\mathcal{F}_T^0)$ a mean-field equilibrium for the exponential mean-field game ExpMFG$(\xi,\alpha)$ with risk aversion $\alpha$ (that is, with risk tolerance $1/\alpha$) and contingent claim $\xi$ if 
    \begin{itemize}
        \item[(i)] $F=\mathbb{E}[x_0 + \int_0^T \theta_s \ddd \widehat{W}_s^0 \vert \mathcal{F}_T^0]$ and
        
        \item[(ii)] we have that \begin{align*}
            &\mathbb{E}\left[-\exp\left(-\alpha\left(x_0+\int_0^T \theta_s \ddd \widehat{W}_s^0-\left(\xi+\rho F\right)\right)\right)\middle\vert \mathcal{F}_0\right]\\
            &=\underset{\theta'\in \mathbb{H}_{\bmo}^2}{\esssup} \mathbb{E}\left[-\exp\left(-\alpha\left(x_0+\int_0^T \theta_s' \ddd \widehat{W}_s^0-\left(\xi+\rho F\right)\right)\right) \middle \vert \mathcal{F}_0\right].
        \end{align*}
    \end{itemize}
\end{definition}

Since $x_0$ is independent of $\mathcal{F}_T^0$, it enters the mean-field term $F$ by adding $\mathbb{E}[x_0]$, and the conditional expected relative utility only through the factor $e^{-\alpha( x_0 - \rho \mathbb{E}[x_0])}>0$. Thereby, the MFE strategy is independent of $x_0$. We include $x_0$ to formulate the relative performance criterion in terms of terminal wealth, as is customary in the literature on relative utility maximization.

\begin{theorem}[Existence and uniqueness of MFE]\label{theorem:wellPosedExpMFG}
    Let \Cref{ass:AinitialSigmaFieldIntro,ass:AinitialSigmaFieldExpIntro} hold and let $\alpha\in \mathcal{A}$. Then, there is a unique MFE for \hyperref[definition:ExpMFG]{ExpMFG$(\xi,\alpha)$}.
\end{theorem}

The above theorem establishes well-posedness of the MFE for \hyperref[definition:ExpMFG]{ExpMFG$(\xi,\alpha)$} even when the risk aversion $\alpha$ is random. However, for the convergence results in \Cref{theorem:SuperConvergenceIntro} and \Cref{theorem:L2QConvergence} from \hyperref[definition:ExpMFG]{ExpMFG$(\xi,\alpha)$} to the limiting MFGs, we consider deterministic $\alpha\rightarrow \infty$ and $\alpha \rightarrow 0$.
    
\paragraph{The Superhedging MFG}

Next, we introduce the superhedging mean-field game. The intuition is to determine the equilibrium hedging strategy and minimal initial capital needed to dominate almost surely a combination of a contingent claim $\xi$ and the average of the gains taken across the population. Throughout, we fix a contingent claim $\xi \in L^\infty(\mathcal{F}_T)$ and a competition parameter $\rho \in L^\infty(\mathcal{F}_0)$. In the superhedging game, a mean-field equilibrium is then defined as described below.

\begin{definition}[MFE of Superhedging MFG] \label{definition:MFESuperhedgingMFG}
    A tuple $(X, \theta,F)\in \mathbb{S}\times \mathbb{H}_{\bmo}^2\times L^0(\mathcal{F}_T^0)$ is an MFE for the MFG SuperMFG$(\xi)$ of superhedging type  if
    \begin{itemize}
        \item[(i)] $F:=\mathbb{E}[\int_0^T \theta_s \ddd \widehat{W}_s^0\vert \mathcal{F}_T^0]$,
        \item[(ii)] for all $t\in [0,T]$, we have that  $X_t+\int_t^T  \theta_s \ddd \widehat{W}_s^0\ge \xi+\rho F$, and 
        \item[(iii)] for all $t\in [0,T]$,  $(x_t,\theta')\in L^0(\mathcal{F}_t)\times  \mathbb{H}_{\bmo}^2$ with $x_t+\int_t^T \theta_s' \ddd \widehat{W}_s^0\ge \xi + \rho F$  it holds that $X_t\le x_t$ a.s.
    \end{itemize}
    For an MFE $(X, \theta,F)$ to SuperMFG$(\xi)$ we call $X$ a mean-field superhedging price process and $\theta$ a mean-field superhedging strategy.
\end{definition}

\begin{theorem}[Existence and uniqueness for SuperMFG$(\xi)$]\label{theorem:wellPosedSuperMFG}
    Let \Cref{ass:AinitialSigmaFieldIntro} hold. Then, 
    there is a unique MFE for \hyperref[definition:MFESuperhedgingMFG]{SuperMFG$(\xi)$}.
\end{theorem}

\paragraph{The quadratic hedging MFG}

For the quadratic hedging game, we also use the equivalent martingale measure $\mathbb{Q}$, introduced later in \eqref{DefGeneralMeasureQ}. For the set of strategies we have the identity $\mathbb{H}_{\bmo}^2(\mathbb{P})=\mathbb{H}_{\bmo}^2(\mathbb{Q})$ (see \hyperref[item:HBMOmuEqHBMOnu3]{\Cref*{proposition:ChangeOfMeasureMuNu}.3} and definition of $\mathbb{Q}$ in \eqref{DefGeneralMeasureQ}). If $\mathbb{P}$ is already a martingale measure, then the measures $\mathbb{P}$ and $\mathbb{Q}$ coincide. The reader may wonder why in the following MFG both probability measures $\mathbb{P}$ and $\mathbb{Q}$ occur. It will be shown in \Cref{theorem:L2QConvergence}, that this is the natural limit arising from the exponential MFG for $\alpha\rightarrow 0$.

\begin{definition}[MFE of Quadratic Hedging MFG]\label{definition:MFEmvMFG}
A tuple $(X, \theta,F)\in \mathbb{S}^2(\mathbb{Q})\times \mathbb{H}_{\bmo}^2\times L^0(\mathcal{F}_T^0)$ is an MFE for the MFG QH-MFG$(\xi)$ of quadratic hedging type if
\begin{itemize}
        \item[(i)]  $F:=\mathbb{E}^{\mathbb{P}}[\int_0^T \theta_s \ddd \widehat{W}_s^0\vert \mathcal{F}_T^0]$ and
        \item[(ii)] for all $t\in [0,T]$, we have that \\
        $\mathbb{E}^{\mathbb{Q}}[\tabs{X_t+\int_t^T \theta_s \ddd \widehat{W}_s^0-(\xi+\rho F)}^2\vert \mathcal{F}_t]=\underset{(x_t,\theta')\in L^2(\mathcal{F}_t, \mathbb{Q})\times\mathbb{H}_{\bmo}^2}{\essinf} \mathbb{E}^{\mathbb{Q}}[\tabs{x_t+\int_t^T \theta_s' \ddd \widehat{W}_s^0-(\xi+\rho F)}^2\vert \mathcal{F}_t]$.
    \end{itemize}
    For an MFE $(X, \theta,F)$ to QH-MFG$(\xi)$ we call $X$ a mean-field quadratic hedging price process and $\theta$ a mean-field quadratic hedging strategy.
\end{definition}

\begin{theorem}[Existence and uniqueness for QH-MFG$(\xi)$]\label{theorem:wellPosedMVMFG}
    Let \Cref{ass:AinitialSigmaFieldIntro} hold. Then, 
    there is a unique MFE for \hyperref[definition:MFEmvMFG]{QH-MFG$(\xi)$}.
\end{theorem}

We emphasize, that the assumption $\mathbb{E}[\rho]\neq 1$ in the well-posedness statements (\Cref{theorem:wellPosedExpMFG,theorem:wellPosedSuperMFG,theorem:wellPosedMVMFG}) of the three different mean-field games is not just a technical condition needed for the proofs. Indeed, in the special case $\rho=1$, it is easy to construct examples, where no or infinitely many mean-field equilibria exist. 

In addition to the well-posedness results for each MFG, we show in \Cref{proposition:ReprMFESuperMFG}, \Cref{corollary:RepresentationMFEExpMFG}, and \Cref{corollary:RepresentationMFEmvMFG} that the MFE of each of the three MFGs can be constructed in three different ways: from a (minimal super-)solution of a McKean-Vlasov BSDE, a (minimal super-)solution of a BSDE that is not of McKean-Vlasov type, and from the solution of a single-agent problem directly, that means without a fixed point iteration.

\paragraph{Convergence results}
We will see that the compensating capital and optimal strategy adjustment for \hyperref[definition:ExpMFG]{ExpMFG$(\xi,\alpha)$} are the quantities that converge as $\alpha\rightarrow \infty$ and $\alpha \rightarrow 0$ to the mean-field price processes and strategies of \hyperref[definition:MFESuperhedgingMFG]{SuperMFG$(\xi)$} and \hyperref[definition:MFEmvMFG]{QH-MFG$(\xi)$}. To define the compensating capital and optimal strategy adjustment for \hyperref[definition:ExpMFG]{ExpMFG$(\xi,\alpha)$} we compare \hyperref[definition:ExpMFG]{ExpMFG$(\xi,\alpha)$} with the corresponding game \hyperref[definition:ExpMFG]{ExpMFG$(0,\alpha)$} without a contingent claim. Let \Cref{ass:AinitialSigmaFieldIntro,ass:AinitialSigmaFieldExpIntro} hold and let $\alpha\in \mathcal{A}$. Then, by \Cref{theorem:wellPosedExpMFG} there is a unique MFE $(\widetilde{\theta}^{\xi,\alpha}, \widetilde{F}^{\xi,\alpha})$ for \hyperref[definition:ExpMFG]{ExpMFG$(\xi,\alpha)$} and  $(\widetilde{\theta}^{0,\alpha}, \widetilde{F}^{0,\alpha})$ for \hyperref[definition:ExpMFG]{ExpMFG$(0,\alpha)$}.  We define for $\beta\in \{\xi,0\}$ the mean-field adjusted claim
\begin{align*}
    \kappa^{\beta,\alpha}:=\beta+ \rho \widetilde{F}^{\beta,\alpha},
\end{align*}
which is the claim the representative player has to hedge in the mean-field and for any time $t\in [0,T]$ the value function
\begin{align*}
    V_t^{\kappa^{\beta,\alpha},\alpha}(x):=\esssup_{\theta'\in \mathbb{H}_{\bmo}^2}\mathbb{E}\left[-\exp\left(-\alpha\left(x+\int_t^T \theta_s' \ddd \widehat{W}_s^0-\kappa^{\beta,\alpha}\right)\right)\middle \vert \mathcal{F}_t \right].
\end{align*}
The compensating capital $\widetilde{\pi}_t^\alpha$ for \hyperref[definition:ExpMFG]{ExpMFG$(\xi,\alpha)$} at time $t\in[0,T]$ is the unique random variable in $L^2(\mathbb{P}, \mathcal{F}_t)$ satisfying
\begin{equation}\label{eqn:UID}
    V_t^{\kappa^{0,\alpha},\alpha}(x)=V_t^{\kappa^{\xi,\alpha},\alpha}(x+\widetilde{\pi}_t^\alpha), \quad x\in \R.
\end{equation}
Its existence and uniqueness and the continuous version of $\widetilde{\pi}^\alpha$ are established in
\Cref{proposition:WellPosedMFIndifference}. The associated optimal strategy adjustment is defined by
\begin{equation}\label{eqn:stratadjust}
    \widetilde{\psi}^{\alpha}:=\widetilde{\theta}^{\xi,\alpha}-\widetilde{\theta}^{0,\alpha}
\end{equation}
and is therefore also well-defined. The two quantities just introduced play key roles in the notion of the limiting mean-field games revealed by the  \Cref{theorem:SuperConvergenceIntro,theorem:L2QConvergence}.

\begin{theorem}[Infinite risk aversion limit, that means vanishing risk tolerance limit]\label{theorem:SuperConvergenceIntro}
     Let \Cref{ass:AinitialSigmaFieldIntro,ass:AinitialSigmaFieldExpIntro} hold and let $0<\alpha_n \le \alpha_{n+1} \uparrow\infty$ be an increasing deterministic sequence. Let $\widetilde{\pi}^{\alpha_n}$ and $\widetilde{\psi}^{\alpha_n}$ be the compensating capital process and optimal strategy adjustment for \hyperref[definition:ExpMFG]{ExpMFG$(\xi,\alpha_n)$}. Furthermore, let $(\widetilde{X}^\infty, \widetilde{\theta}^\infty, \widetilde{F}^\infty)\in \mathbb{S}\times \mathbb{H}_{\bmo}^2\times L^0(\mathcal{F}_T^0)$ be the unique MFE to \hyperref[definition:MFESuperhedgingMFG]{SuperMFG$(\xi)$} of superhedging type with claim $\xi$. Then we have that
    \begin{itemize}
        \item[(i)] the strategies $\widetilde{\psi}^{\alpha_n}\overset{n\rightarrow \infty}{\longrightarrow}\widetilde{\theta}^\infty$ converge strongly in $L^p(\mathbb{P}\otimes dt)$ for $p\in (0,2)$, the corresponding gains $\int_0^t\widetilde{\psi}_s^{\alpha_n} \ddd \widehat{W}_s^0 \rightarrow \int_0^t \widetilde{\theta}_s^\infty \ddd \widehat{W}_s^0$ converge weakly in $L^p(\mathbb{P})$ for all $t\in [0,T]$, $p\in [1,\infty)$, and 
        \item[(ii)] the compensating capital  $\widetilde{\pi}_t^{\alpha_n} \overset{n\rightarrow \infty}{\longrightarrow} \widetilde{X}_t^{\infty}$ converges  weakly in $L^p(\mathbb{P})$ for  all $t\in [0,T]$, $p\in [1,\infty)$.
    \end{itemize}
\end{theorem}  

\begin{remark}
    Let us relate the quantities in \eqref{eqn:UID}, \eqref{eqn:stratadjust} to classical theory from economics and also mathematical finance terminology, cf.\ \cite{varian1992microeconomic,becherer2010utility}. The $\widetilde{\pi}_t$ describes the \textit{compensating variation} (in the sense of John R.\ Hicks, see \cite[Ch.10]{varian1992microeconomic}) in initial monetary capital (at time $t$), which is required to achieve an unchanged (conditional) optimal expected relative utility in the MFE where the liability profile in the terminal condition at time $T$ is changed from $0$ to $\xi$. We refer to $\widetilde{\pi}_t$ from \eqref{eqn:UID} as the \textit{compensating capital} (similar to indifference capital in \cite{becherer2010utility,tangpi2024optimal}) and to $\widetilde{\psi}^{\alpha}$ from \eqref{eqn:stratadjust} as the \textit{optimal-strategy adjustment}, that is the difference between the MFE strategies under a change of the liability profile of the economy. Since the MFE problem is posed from the perspective of a representative agent, the same adjustment equivalently applies to any agent in the economy.
    
    A standard consequence of exponential utility is that a change in the reference capital $x$ multiplies both sides of the indifference relation \eqref{eqn:UID} by the same positive factor. The compensating capital is therefore independent of $x$. The optimal strategy adjustment $\widetilde{\psi}^{\alpha}$ defined in \eqref{eqn:stratadjust} also admits an equilibrium interpretation. It is the MFE strategy of a variant of the exponential MFG in \Cref{definition:ExpMFG} with $x_0=0$, where the agent maximizes conditional expected relative utility in part~(ii) under the measure $\mathbb{Q}$ defined in \eqref{DefGeneralMeasureQ}, while the conditional expectation defining the mean-field term in part~(i) is taken under $\mathbb{P}$ (cf.\ \Cref{remark:InterpretationVariancePenalization}.2).
\end{remark}

In addition to the convergence of the compensating capital process and the optimal strategy adjustment for \hyperref[definition:ExpMFG]{ExpMFG$(\xi,\alpha)$}, the  \Cref{proposition:ConsumptionConvergence} and its subsequent text show that, for $\alpha\to\infty$, the variance penalization process associated with the compensating capital process converges at every stopping time, weakly in $L^p(\mathbb{P})$ for all $p\in[1,\infty)$, to the cumulative consumption process associated with the MFE of \hyperref[definition:MFESuperhedgingMFG]{SuperMFG$(\xi)$}. Next, we turn to the case of vanishing risk aversion.

\begin{theorem}[Vanishing risk aversion limit]\label{theorem:L2QConvergence}
    Let \Cref{ass:AinitialSigmaFieldIntro,ass:AinitialSigmaFieldExpIntro} hold. Let $\widetilde{\pi}^{\alpha}$ and $\widetilde{\psi}^{\alpha}$ be the compensating capital process and optimal strategy adjustment for \hyperref[definition:ExpMFG]{ExpMFG$(\xi,\alpha)$} and let $(\widetilde{X}^{L^2},\widetilde{\theta}^{L^2},\widetilde{F}^{L^2})\in \mathbb{S}^2(\mathbb{Q})\times \mathbb{H}_{\bmo}^2\times L^0(\mathcal{F}_T^0)$ denote the unique MFE to \hyperref[definition:MFEmvMFG]{QH-MFG$(\xi)$}. Then
    \begin{itemize}
        \item[(i)] there exists a constant $C>0$ such that for all deterministic $\alpha>0$:  $\tnorm{\widetilde{\psi}^{\alpha}-\widetilde{\theta}^{L^2}}_{\mathbb{H}_{\bmo}^2}\le C \alpha$. Moreover, for the corresponding gains, for
        every $p>0$ there is some constant $C>0$ such that for all deterministic $\alpha>0$: $\tnorm{\int \widetilde{\psi}_s^{\alpha} \ddd \widehat{W}_s^0-\int \widetilde{\theta}_s^{L^2} \ddd \widehat{W}_s^0}_{\mathbb{S}^p(\mathbb{P})}\le C \alpha$;
        \item[(ii)] for any $p>0$ there exists a constant $C>0$ such that for all deterministic $\alpha>0$: \\
        $\tnorm{\widetilde{\pi}^\alpha -\widetilde{X}^{L^2}}_{\mathbb{S}^p(\mathbb{P})}\le C\alpha$.
    \end{itemize} 
\end{theorem}

\begin{remark}\label{remark:BHref}
Becherer and Hesse \cite[Theorem~7.1]{becherer2027common} established the vanishing risk aversion limit of the optimal strategy adjustment in a model where jumps driven by integer-valued random measures can affect market coefficients and agents' liabilities. In their limiting game, the agent minimizes the expected squared terminal hedging error for a given initial capital. In our dynamic formulation (\Cref{definition:MFEmvMFG}), the agent chooses both the capital at time $t$ and the hedging strategy from $t$ to $T$ to minimize the conditional squared hedging error. The resulting mean-field quadratic hedging price process is shown to be the limit of the compensating capital process, with the $O(\alpha)$ estimate in \Cref{theorem:L2QConvergence}.(ii).
\end{remark}

The convergence results \Cref{theorem:SuperConvergenceIntro,theorem:L2QConvergence} identify the compensating capital process and optimal strategy adjustment for \hyperref[definition:ExpMFG]{ExpMFG$(\xi,\alpha)$} as the quantities which converge to the MFE of the limiting MFGs. If, in addition, the measure $\mathbb{P}$ is already a martingale measure, meaning the market price of risk $\varphi$ is equal to $0$, then using the explicit representation \eqref{CharMFEExpMFGViaSingleAgent} of the MFE in \Cref{corollary:RepresentationMFEExpMFG}, we obtain $\widetilde{\theta}^{0, \alpha}= 0$ and hence $\widetilde{\psi}^\alpha = \widetilde{\theta}^{\xi, \alpha}$. In this case, the MFE strategy $\widetilde{\theta}^{\xi, \alpha}$ of \hyperref[definition:ExpMFG]{ExpMFG$(\xi, \alpha)$} itself converges to the corresponding MFE strategy of the limiting MFGs.

\Cref{sec:ComparativeStatics} studies the sensitivity of the MFE strategies to perturbations of the liability profile in each of the three games. In the exponential MFG, the Gâteaux derivative of the MFE strategy at a reference liability $\xi$ in direction $B$ is itself an MFE strategy of a quadratic hedging game for $B$, in which the quadratic hedging criterion is evaluated under the marginal utility-based pricing measure $\mathbb{Q}^{\xi}$ (defined in \eqref{DefQXi}), while the conditional expectation defining the mean-field term is taken under $\mathbb{P}$. 

\section{Characterization and Well-posedness of Mean-Field Equilibria}\label{sec:WellposednessAndCharMFE}

In this section we will prove existence and uniqueness of the MFE for the three different MFGs (\Cref{theorem:wellPosedSuperMFG,theorem:wellPosedExpMFG,theorem:wellPosedMVMFG}). Moreover, we show that each MFE can be constructed in three different ways, namely by a (minimal super-)solution of a McKean-Vlasov BSDE, a (minimal super-)solution of a BSDE that is not of McKean-Vlasov type, and by the solution of a single-agent problem; see \Cref{proposition:ReprMFESuperMFG}, \Cref{corollary:RepresentationMFEExpMFG}, and \Cref{corollary:RepresentationMFEmvMFG}. 

We show this by establishing a collection of one-to-one connections. For each game mean-field equilibria are in one-to-one connection with (minimal super-)solutions of an associated McKean-Vlasov BSDE (see \Cref{prop:characterization.mfg.hedging}, proof of \Cref{theorem:wellPosedExpMFG}, and proof of \Cref{theorem:wellPosedMVMFG}). The latter are in one-to-one connection to (minimal super-)solutions of an associated BSDE, that is not of McKean-Vlasov type (see \Cref{prop:characterization.mfg.hedging}, proof of \Cref{lemma:SoluMKVbsdeOld}, and proof of \Cref{lemma:Alpha0SoluMKVbsde}). Finally the (minimal super-)solution of the latter BSDE yields the solution of an associated single-agent problem (see \Cref{proposition:ReprMFESuperMFG}, \Cref{corollary:RepresentationMFEExpMFG} and \Cref{corollary:RepresentationMFEmvMFG}). 

To this end, we first provide in \Cref{subsec:PreliminariesCharMFGs} some preliminaries, before considering the superhedging MFG in \Cref{sec:MFGofSuperhedging}, the exponential MFG in \Cref{subsec:ExpMFG}, and the quadratic hedging MFG in \Cref{subsec:QuadraticMFG}.

\subsection{Preliminaries}\label{subsec:PreliminariesCharMFGs}

Before turning to the proofs of existence and uniqueness of the MFE for the different MFGs, we recall in \Cref{proposition:ChangeOfMeasureMuNu} classical results from BMO theory based on Kazamaki \cite{kazamaki1994continuous}. We then define the equivalent martingale measure $\mathbb{Q}$, on which most of the proofs of the theorems stated in \Cref{subsec:mainResults} rely. Finally, we prove our inverse shifting lemma (\Cref{lemma:InverseShifting}), which serves as the central technical tool of the paper for relating MFEs, and the associated McKean-Vlasov BSDEs, to standard BSDEs without mean-field.

The next proposition recalls classical BMO theory, mainly based on Kazamaki \cite{kazamaki1994continuous}.

\begin{proposition}\label{proposition:ChangeOfMeasureMuNu}
    Let $\mu$ be a probability measure on $(\Omega, \mathcal{F}, \mathbb{F})$ and let $W^\mu$ be an $n$-dimensional $\mu$-Brownian motion. Let $\Lambda\in \mathbb{H}_{\bmo}^2(\mu, \R^n)$ and define $M^\mu:=\int_0^\cdot \Lambda_s \ddd W_s^\mu$. Then
    \begin{align}
        \frac{\ddd \nu}{\ddd \mu}\bigg\vert_{\mathcal{F}_t}:=\mathscr{E}\left(M^\mu\right)_t, \quad t\in [0,T],  \label{DefdNudMu}
    \end{align}
    defines an equivalent probability measure $\nu$. Moreover, the following statements hold.
    \begin{enumerate}
        \item \label{item:WnuDef1} The process $W^\nu:=W^\mu-\int_0^\cdot \Lambda_s \ddd s$ is an $n$-dimensional $\nu$-Brownian motion. 
        \item \label{item:SMuEqSNu2} We have $\mathbb{S}(\mu)=\mathbb{S}(\nu)$ and $\mathbb{S}^\infty(\mu)=\mathbb{S}^\infty(\nu)$. 
        \item \label{item:HBMOmuEqHBMOnu3} We have $\mathbb{H}_{\bmo}^2(\mu)=\mathbb{H}_{\bmo}^2(\nu)$ and there are constants $c,C>0$ such that
        \begin{align*}
            c\norm{z}_{\mathbb{H}_{\bmo}^2(\mu)}
            \le \norm{z}_{\mathbb{H}_{\bmo}^2(\nu)}
            \le C \norm{z}_{\mathbb{H}_{\bmo}^2(\mu)}.
        \end{align*}
        \item \label{item:RadonNikodymDensMuNuMoments4} There is a $q>1$, such that \label{Test}
        \begin{align}
            \mathbb{E}^{\nu}\left[\left(\frac{\ddd \mu}{\ddd \nu}\right)^{q}\right]<\infty \quad \text {and} \quad \mathbb{E}^{\mu}\left[\left(\frac{\ddd \nu}{\ddd \mu}\right)^{q}\right]<\infty. \label{FiniteMomentsRadonNikodymDensityMuNu}
        \end{align}
    \end{enumerate}
\end{proposition}

\begin{proof}
    To see that \eqref{DefdNudMu} defines an equivalent probability measure, note that $M^\mu$ is a continuous BMO$(\mu)$-martingale. Therefore, \cite[Theorem~2.3]{kazamaki1994continuous} implies that the stochastic exponential $\mathscr{E}(M^\mu)$ is a (strictly positive) uniformly integrable $\mu$-martingale. Hence \eqref{DefdNudMu} defines an equivalent probability measure $\nu$. Moreover, by Girsanov \cite[Sec.~3.5, Theorem~5.1]{karatzas2019brownian} we obtain the statement 1. Since the semimartingale property is invariant under equivalent changes of measures, we obtain 2. Moreover the equivalence of the norms in 3 follows from the observation that $M^\mu$ is a continuous BMO$(\mu)$-martingale starting at 0, together with \cite[Theorem~3.6]{kazamaki1994continuous} and the identity \eqref{H2BMOEqualBMO2Mu}. Finally, to prove 4 we first note that the Radon-Nikodym densities have the representation
    \begin{align*}
        \frac{\ddd \nu}{\ddd \mu}\bigg \vert_{\mathcal{F}_t}= \mathscr{E}\left(M^{\mu}\right)_t \quad \text{and}\quad \frac{\ddd \mu}{\ddd \nu}\bigg \vert_{\mathcal{F}_t}= \mathscr{E}\left(M^{\nu}\right)_t, 
    \end{align*}
    where the process $M^{\mu}=\int_0^\cdot  \Lambda_s \ddd W^\mu$ is a continuous BMO$(\mu)$-martingale and the process $M^{\nu}$ is according to \cite[Proof of Theorem~1.8]{kazamaki1994continuous} given by $M^{\nu}:=-\int_0^\cdot \Lambda_s \ddd W_s^\nu$ and by 1 and 3 a continuous BMO$(\nu)$-martingale. Hence, by \cite[Theorem~3.1]{kazamaki1994continuous}, the stochastic exponentials $\mathscr{E}\left(M^{\mu}\right)$ and $\mathscr{E}\left(M^{\nu}\right)$ satisfy a reverse Hölder inequality $(R_q)$ (as defined in \cite[Def.3.1]{kazamaki1994continuous}) for some $q>1$. Consequently, we obtain \eqref{FiniteMomentsRadonNikodymDensityMuNu}.
\end{proof}

All changes of probability measure considered in this paper are of the form covered by \Cref{proposition:ChangeOfMeasureMuNu}. Since all the measures will be equivalent we will not distinguish between statements holding $\mu$-almost surely and $\nu$-almost surely. Moreover we will often omit the probability measure in the notation for $L^\infty$, $\mathbb{S}$, $\mathbb{S}^\infty$ and $\mathbb{H}_{\bmo}^2$ as the corresponding $\mathbb{H}_{\bmo}^2$-spaces coincide and their norms are equivalent and also the corresponding space $L^\infty$, $\mathbb{S}$, $\mathbb{S}^\infty$ coincide by \Cref{proposition:ChangeOfMeasureMuNu}. 

Next, we introduce the equivalent martingale measure $\mathbb{Q}$, which, besides the measure $\mathbb{P}$, will be the main probability measure used throughout the paper. It is defined by its density process 
\begin{align}
    &\frac{\ddd \mathbb{Q}}{\ddd \mathbb{P}} \bigg\vert_{\mathcal{F}_t}:=\mathscr{E}\left(-\int_0^\cdot \varphi_s \ddd W_s^0 + \int_0^\cdot U_s^{0} \ddd W_s^\perp \right)_t, \quad t\in [0,T], \label{DefGeneralMeasureQ}
\end{align}
where $(Y^0,Z^0,U^0)\in \mathbb{S}^\infty(\mathbb{P})\times \mathbb{H}_{\bmo}^2(\mathbb{P},\R^{d^0})\times \mathbb{H}_{\bmo}^2(\mathbb{P}, \R^{d^\perp})$ is the unique solution (see \Cref{lemma:ExistenceSoluBSDEsingleAgentProbForExponentialMFG} for existence and uniqueness) to the BSDE
\begin{align}
    &\left\{\arraycolsep=1pt \def\arraystretch{1.2}
    \begin{array}{ll}
    	\ddd Y_t^{0}&= \left(Z_t^{0}\varphi_t + \frac{\abs{\varphi_t}^2}{2} - \frac{1}{2}\abs{U_t^0}^2 \right)\ddd t
        + Z_t^0 \ddd W_t^0 + U_t^0 \ddd W_t^\perp, \quad t\in [0,T],\\
		Y_T^{0}&=0.
    \end{array} \right. \label{BSDEforChangeOfMeasureQ}
\end{align}
Since the market price of risk $\varphi$ is bounded and hence in $\mathbb{H}_{\bmo}^2$ and in addition $U^0$ is in $\mathbb{H}_{\bmo}^2$ this defines an equivalent martingale measure by \Cref{proposition:ChangeOfMeasureMuNu}. Moreover, all statements from \Cref{proposition:ChangeOfMeasureMuNu} hold and in particular the processes 
\begin{equation}
    \widehat{W}^0:=W^0+\int_0^\cdot \varphi_s \ddd s \quad \text{and} \quad \widehat{W}^\perp:=W^\perp-\int_0^\cdot U_s^0 \ddd s \text{ are independent $\mathbb{Q}$-Brownian motions.} \label{DefQBMsWidehatWWidehatWPerp}
\end{equation}

Note that if $\mathbb{P}$ is already a martingale measure, meaning that the market price of risk $\varphi$ equals $0$, then $\mathbb{P}=\mathbb{Q}$. Let us remark, even though this is not used in the sequel, that the measure $\mathbb{Q}$ is the minimal entropy martingale measure with respect to $\mathbb{P}$, where the relative entropy is minimized over the set of equivalent martingale measures that agree with $\mathbb{P}$ on $\mathcal{F}_0$, and that this entropy minimization problem is dual to exponential utility maximization; see, e.g. \cite{schweizer2010minimal,fritelliEtal11,becherer03,becherer2006bounded,grandits2002minimal}.

Next, we introduce a projection map, which is used in the subsequent shifting lemma, in the one-to-one connection results between McKean-Vlasov BSDEs and BSDEs occurring in this paper and also for the construction of the MFE. 

\begin{rn}\label{rn:defPiOld} 
    For any $z\in L^2(\Omega\times [0,T], \mathcal{F}\otimes \mathcal{B}([0,T]), \mathbb{P}\otimes dt)$ the $\mathcal{P}(\mathbb{F}^0)$-conditional expectation of $z$ with respect to the measure $\mathbb{P}\otimes dt$ exists, since $(\Omega\times [0,T], \mathcal{F}\otimes \mathcal{B}([0,T]), \mathbb{P}\otimes dt)$ is a finite measure space. Let $\Pi^0(z)$ denote this $\mathbb{F}^0$-predictable process. We call this map the $\mathbb{F}^0$-predictable projection for simplicity. We note that a differently defined notion of predictable projection, which however plays no role in the present paper, exists in the general theory of processes (see \cite[Theorem~VI.43]{dellacherie1982probabilities}). Our map $\Pi^0$ is to be applied in the sequel  only to yield integrand processes $\Pi^0(z)$ for stochastic integrals from integrand processes $z$ (e.g., in \Cref{lemma:La}), and can be seen as an orthogonal projection on a closed subspace in $L^2(\mathbb{P}\otimes dt)$.
\end{rn}

The following inverse shifting lemma will be used repeatedly throughout the paper. In particular, the mapping $\mathcal{T}^{-1}$ introduced below will allow us to construct the MFE of each MFG by applying $\mathcal{T}^{-1}$ to the (minimal super-)solution of a corresponding BSDE.

\begin{lemma}[Inverse Shifting]
\label{lemma:InverseShifting}
    Let $\bar{\rho}:=\mathbb{E}[\rho]\neq 1$. For a bounded random variable $\delta\in L^\infty(\mathcal{F}_0)$, a bounded $\mathbb{F}$-predictable process $\gamma$ and a strategy $z\in \mathbb{H}_{\bmo}^2$, define
    \begin{equation}
        \eta^z:=\rho \Pi^0(z + \gamma), \qquad
        A^z_t:=\delta + \int_0^t \eta^z_s \ddd\widehat{W}_s^0
    \label{eq:etaZ-AZL}
    \end{equation}
    and
    \begin{equation}
        \Phi^{z}:=\frac{\rho}{1-\bar{\rho}}\, \Pi^0(z+\gamma), 
        \qquad
        B^{z}_t:= \delta + \int_0^t \Phi^{z}_s \ddd\widehat{W}_s^0.
    \label{eq:Phi-thetaL}
    \end{equation}
    Consider the mappings
    \begin{align*}
        &\mathcal{T}: \mathbb{S} \times \mathbb{H}_{\bmo}^2 \longrightarrow \mathbb{S} \times \mathbb{H}_{\bmo}^2, \qquad
        \mathcal{T}(Y, Z) := \left(Y - A^Z, Z - \eta^Z\right),\\
        &\mathcal{T}^{-1}: \mathbb{S} \times \mathbb{H}_{\bmo}^2 \longrightarrow \mathbb{S} \times \mathbb{H}_{\bmo}^2, \qquad
        \mathcal{T}^{-1}(\bar{Y}, \bar{Z}):=\left(\bar{Y} + B^{\bar{Z}}, \bar{Z}+\Phi^{\bar{Z}}\right).
    \end{align*}
    Then $\mathcal{T}$ and $\mathcal{T}^{-1}$ are well defined and inverse to one another. In particular, they define a bijection on $\mathbb{S}\times\mathbb{H}_{\bmo}^2$ onto itself. Moreover, for each $\mu\in\{\mathbb{P},\mathbb{Q}\}$, both $\mathcal{T}$ and $\mathcal{T}^{-1}$ map $\mathbb{S}^2(\mu)\times\mathbb{H}_{\bmo}^2(\mu)$ into itself. In particular, they are inverse to each other on this smaller space.
\end{lemma}

\begin{proof}
    Let $\delta\in L^\infty(\mathcal{F}_0)$, $z\in \mathbb{H}_{\bmo}^2$ and $\gamma$ an $\mathbb{F}$-predictable and bounded process. Then by the linearity of $\mathbb{H}_{\bmo}^2$, the process $z+\gamma$ is in $\mathbb{H}_{\bmo}^2$. By \Cref{lemma:zBMOozBMOOld} $\tnorm{\Pi^0(z+\gamma)}_{\mathbb{H}_{\bmo}^2(\mathbb{P})}\le \tnorm{z+\gamma}_{\mathbb{H}_{\bmo}^2(\mathbb{P})}$. Moreover, by \hyperref[item:HBMOmuEqHBMOnu3]{\Cref*{proposition:ChangeOfMeasureMuNu}.3} $\tnorm{\cdot}_{\mathbb{H}_{\bmo}^2(\mathbb{P})}$ and $\tnorm{\cdot}_{\mathbb{H}_{\bmo}^2(\mathbb{Q})}$ are equivalent. Since $\rho\in L^\infty(\mathcal{F}_0)$ is bounded and $\bar{\rho}\neq 1$, it follows that $\eta^z=\rho \Pi^0(z+\gamma)$ and $\Phi^z=\frac{\rho}{1-\bar{\rho}}\Pi^0(z+ \gamma)$ are well-defined and belong to $\mathbb{H}_{\bmo}^2$. Since, moreover $\delta$ is $\mathcal{F}_0$-measurable and bounded, $A^z$ and $B^z$ are well-defined continuous semimartingales. Thus, $\mathcal{T}$ and $\mathcal{T}^{-1}$ are well-defined on $\mathbb{S}\times \mathbb{H}_{\bmo}^2$. 

    We next show, that the two mappings $\mathcal{T}$ and $\mathcal{T}^{-1}$ are inverse to one another. 

    Let $(Y,Z)\in \mathbb{S}\times \mathbb{H}_{\bmo}^2$ be given and consider the process $ (\bar{Y},\bar{Z}):=\mathcal{T}((Y,Z))$, i.e.\ $\bar{Y}:=Y-A^Z$ and $\bar{Z}:=Z-\eta^Z$. Taking $\mathbb{F}^0$-predictable projection $\Pi^0$ and using that $\rho$ is independent of $\mathcal{F}_T^0$, gives 
    \begin{align*}
        \Pi^0(\bar{Z})=\Pi^0(Z)- \bar{\rho}\, \Pi^0(Z+ \gamma)=(1-\bar{\rho})\Pi^0(Z)-\bar{\rho}\, \Pi^0(\gamma).
    \end{align*}
    Therefore
    \begin{equation}
        \eta^Z=\rho\Pi^0(Z)+\rho \Pi^0(\gamma)=\frac{\rho}{1-\bar{\rho}}\Pi^0(\bar{Z}) + \frac{\rho}{1-\bar{\rho}} \bar{\rho}\, \Pi^0(\gamma) + \rho \Pi^0( \gamma)
        =\frac{\rho}{1-\bar{\rho}} \Pi^0(\bar{Z}+\gamma).
    \label{eq:projection.theta=z1}
    \end{equation}
    This shows that 
    \begin{equation}
        Z = \bar{Z} + \frac{\rho}{1-\bar{\rho}}\Pi^0(\bar{Z}+\gamma)
        \text{ and } Y = \bar{Y} + A^Z = \bar{Y} + \delta + \int_0^\cdot \frac{\rho}{1-\bar{\rho}}\Pi^0(\bar{Z}+ \gamma)_s \ddd\widehat{W}_s^0.
    \label{eqXtoY}
    \end{equation}
    Thus we recover $(Y,Z)$.

    Conversely, given $(\bar{Y},\bar{Z})$, define $(Y,Z):=\mathcal{T}^{-1}((\bar{Y},\bar{Z}))$, i.e.\ $Y:=\bar{Y}+B^{\bar{Z}}$ and $Z:=\bar{Z}+\Phi^{\bar{Z}}$. Then we have
    \begin{equation}
        \Pi^0(Z)=\Pi^0(\bar{Z})+ \frac{\bar{\rho}}{1-\bar{\rho}} \Pi^0(\bar{Z}+  \gamma)=\frac{1}{1-\bar{\rho}} \Pi^0(\bar{Z})+ \frac{\bar{\rho}}{1-\bar{\rho}}\Pi^0( \gamma). \label{eq:projection.theta=z2}
    \end{equation}
    That is,
    \begin{equation}
        \rho \Pi^0(Z+ \gamma)=\rho \Pi^0(Z)+\rho \Pi^0( \gamma)= \frac{\rho}{1-\bar{\rho}}\Pi^0(\bar{Z})+ \frac{\rho}{1-\bar{\rho}}\bar{\rho}\,\Pi^0( \gamma) + \rho \Pi^0( \gamma) = \frac{\rho}{1-\bar{\rho}}\Pi^0(\bar{Z}+\gamma)=\Phi^{\bar{Z}}. \label{PhiZPrimeEqRhoPi0Z}
    \end{equation}
    Hence $\bar{Z} = Z - \Phi^{\bar{Z}} = Z - \rho \Pi^0(Z+\gamma)$ and $\bar{Y} = Y -\delta-\int_0^\cdot \Phi_s^{\bar{Z}}d\widehat{W}_s^0 = Y - \delta - \int_0^\cdot \rho \Pi^0(Z+\gamma)_sd\widehat{W}_s^0$. Thus we recover $(\bar{Y},\bar{Z})$.
    
   Finally, fix $\mu\in \{\mathbb{P}, \mathbb{Q}\}$. If $(Y,Z)\in \mathbb{S}^2(\mu)\times \mathbb{H}_{\bmo}^2$, then $\eta^Z$ is in $\mathbb{H}_{\bmo}^2$ and  \Cref{lemma:BMOqMartAllMoments}.(i) yields $\int_0^\cdot \eta_s^{Z} \ddd \widehat{W}_s^0$ is in $\mathbb{S}^2(\mu)$. Since additionally $\delta$ is bounded, $A^Z$ is in $\mathbb{S}^2(\mu)$. Thus, $Y-A^Z\in \mathbb{S}^2(\mu)$. Hence, $\mathcal{T}$ maps $\mathbb{S}^2(\mu)\times \mathbb{H}_{\bmo}^2$ into itself. The same argument, applied to $\Phi^{\bar{Z}}$ and $B^{\bar{Z}}$ shows that $\mathcal{T}^{-1}$ also maps this space into itself. Since the two maps are inverse on the larger space, they remain inverse on $\mathbb{S}^2(\mu)\times \mathbb{H}_{\bmo}^2$.
\end{proof}

\subsection{Mean-Field Game of Superhedging}\label{sec:MFGofSuperhedging}

In this subsection we prove \Cref{theorem:wellPosedSuperMFG} about the existence and uniqueness of the MFE to \hyperref[definition:MFESuperhedgingMFG]{SuperMFG$(\xi)$}. Moreover, in \Cref{proposition:ReprMFESuperMFG} we show that the MFE can be constructed from the minimal supersolution of an associated BSDE or equivalently from the solution of some single-agent problem of superhedging type via the mapping $\mathcal{T}^{-1}$ from the inverse shifting \Cref{lemma:InverseShifting} (with $\delta=0,\, \gamma=0$).

Let us now address the key characterization of the MFG of superhedging type. To this end, let us recall the notion of minimal supersolution of BSDEs and introduce minimal supersolutions of McKean-Vlasov BSDEs. Let $g:\R^{d^\perp}\to [0,\infty]$ be a given Borel-measurable function and $\xi$ and $\rho$ fixed as in \Cref{ass:AinitialSigmaFieldIntro}. Following \cite{drapeau2013minimal,drapeau2016Duality} let us recall the following concepts:

\begin{definition}[Minimal supersolution of the BSDE]\label{definition:minimalBSDEgXi}
    A triple $(Y,Z,U)\in\mathbb{S}\times \mathbb{H}^2_{\bmo}\times \mathbb{H}^2_{\bmo}$ is a supersolution of BSDE$(g,\xi)$ if, for all $0\le s\le t\le T$,
    \begin{equation}
        Y_s- \int_s^t g(U_r) \ddd r+
        \int_s^t Z_r \ddd \widehat{W}_r^0 + \int_s^t U_r \ddd \widehat{W}_r^\perp
        \ge
        Y_t, \quad \text{ and } \quad  Y_T\ge \xi,
    \label{eq:base-dynamic-super}
    \end{equation}
    where $\int_s^t g(U_r) \ddd r$ is defined as a Lebesgue integral of a non-negative integrand, taking values in $[0,\infty]$.
    
    A supersolution $(Y,Z,U)$ is minimal if for every other supersolution $(Y', Z', U')$ and every $t\in[0,T]$, one has (almost surely)
    \begin{equation}
        Y_t\le Y'_t.
    \label{eq:base-minimality}
    \end{equation}

    Note that for $Y_T=\xi$ the formulation \eqref{eq:base-dynamic-super} is equivalent to the existence of an adapted càdlàg increasing process $A$ with $A_0=0$, such that
    \begin{align}
        Y_t=\xi+\int_t^T g(U_r) \ddd r- \int_t^T Z_r \ddd \widehat{W}_r^0 - \int_t^T U_r \ddd \widehat{W}_r^\perp + (A_T-A_t), \quad t\in [0,T]. \label{DefSupersoluByProcessK}
    \end{align}
    For a general supersolution $(Y,Z,U)$ with $Y_T\ge\xi$, one may replace $Y_T$ by $\xi$, leaving $Z,U$ unchanged and $Y_t$ unchanged for $t<T$. The resulting process is again a supersolution.    
\end{definition}

\begin{definition}[Minimal supersolution of the McKean-Vlasov BSDE] \label{definition:MVBSDEgXi}
    A triple $(Y,Z,U)\in\mathbb{S}\times \mathbb{H}^2_{\bmo}\times \mathbb{H}^2_{\bmo}$ is a supersolution of MVBSDE$(g,\xi)$ if, for all $0\le s\le t\le T$,
    \begin{equation}
        Y_s-\int_s^tg(U_r) \ddd r +
        \int_s^t Z_r \ddd\widehat{W}_r^0 + \int_s^t U_r \ddd \widehat{W}_r^\perp
        \ge
        Y_t,\text{ and } Y_T\ge \xi + \rho \mathbb{E}\left[\int_0^T Z_r \ddd\widehat{W}_r^0 \middle\vert \mathcal{F}_T^0\right].
    \label{eq:mv-dynamic-super}
    \end{equation}
    A supersolution $(Y,Z,U)$ is minimal if for every other supersolution $(Y', Z', U') \in \mathbb{S}\times \mathbb{H}^2_{\bmo}\times \mathbb{H}^2_{\bmo}$ and for every $t\in[0,T]$, one has (almost surely)
    \begin{equation}
        Y_t-\rho\mathbb{E}\left[\int_0^tZ_sd\widehat{W}_s^0 \middle\vert \mathcal{F}_t^0\right]
        \le
        Y'_t-\rho\mathbb{E}\left[\int_0^tZ'_sd\widehat{W}_s^0\middle\vert \mathcal{F}_t^0\right].
    \label{eq:mv-shifted-minimality}
    \end{equation}
    By \Cref{lemma:La}, the inequality \eqref{eq:mv-shifted-minimality} holds almost surely if and only if
    \begin{equation}
        Y_t-\int_0^t \rho\Pi^0(Z)_sd\widehat{W}_s^0 
        \le Y'_t-\int_0^t \rho\Pi^0(Z')_sd\widehat{W}_s^0,
    \label{eq:mv-shiftedPi-minimality}
    \end{equation}
    holds almost surely, which we will use in the following.
\end{definition} 

\begin{remark}
    In comparison to the definition of minimal supersolutions of a non-McKean-Vlasov BSDE in \Cref{definition:minimalBSDEgXi}, minimality of a supersolution to \hyperref[definition:MVBSDEgXi]{MVBSDE$(g,\xi)$} is defined by comparing for each $t\in [0,T]$ the shifted random variable  $Y_t-\rho \mathbb{E}[\int_0^t Z_s \ddd \widehat{W}_s^0\vert \mathcal{F}_t^0]$ instead of $Y_t$ itself.
\end{remark}

In the remainder of this paper $g$ always denotes the generator 
\begin{equation}
    g(u):= \begin{cases}
        0, & u=0,\\
        +\infty, & u\neq0.
        \end{cases}
    \label{eq:g-indicator}
\end{equation} 
Thus any finite supersolution must have $U=0$. We still keep the third component in the notation in order to preserve the BSDE structure.

For $Z\in \mathbb{H}^2_{\bmo}$, define 
\begin{equation}
    F^Z:= \mathbb{E}\left[\int_0^T Z_sd\widehat{W}_s^0\middle \vert \mathcal{F}_T^0\right].
    \label{eq:Fz}
\end{equation}
Note that, by condition (i) in \Cref{definition:MFESuperhedgingMFG}, if $(Y,Z,F)$ is an MFE to \hyperref[definition:MFESuperhedgingMFG]{SuperMFG$(\xi)$}, then necessarily $F=F^Z$. 

\begin{proposition}[Characterization]
\label{prop:characterization.mfg.hedging}
    Let \Cref{ass:AinitialSigmaFieldIntro} hold and let $\mathcal{T}$ and $\mathcal{T}^{-1}$ be defined as in \Cref{lemma:InverseShifting} for $\delta = 0, \gamma = 0$ and let $(Y,Z),(X,\theta)\in \mathbb{S}\times\mathbb{H}_{\bmo}^2$ be related by
    \begin{equation}
        (X,\theta)=\mathcal{T}((Y,Z)), \quad \text{or, equivalently, by} \quad (Y,Z)=\mathcal{T}^{-1}((X,\theta)). \label{XThetaYZAndReverse}
    \end{equation} 
    Then the following statements are equivalent: 
    \begin{enumerate}[label=\textup{(\arabic*)}]
        \item $(Y,Z,0)$ is a minimal supersolution of the \hyperref[definition:MVBSDEgXi]{MVBSDE$(g,\xi)$}.
        \item $(X,\theta,0)$ is a minimal supersolution of the  \hyperref[definition:minimalBSDEgXi]{BSDE$(g,\xi)$}.
        \item $(Y,Z,F^Z)$ is a mean-field equilibrium of \hyperref[definition:MFESuperhedgingMFG]{SuperMFG$(\xi)$}.
    \end{enumerate}
    In particular, the superhedging game admits a unique mean-field equilibrium if and only if the  \hyperref[definition:minimalBSDEgXi]{BSDE$(g,\xi)$} admits a unique minimal supersolution. Moreover, we have
    \begin{align}
        \widetilde{K}^\infty:=Y_0+\int_0^\cdot Z_s \ddd \widehat{W}_s^0-Y=X_0+\int_0^\cdot \theta_s \ddd \widehat{W}_s^0-X. \label{EquationEqualityForK}
    \end{align}
\end{proposition}

\begin{remark}\label{remark:ConsumptionSuperhedging}
    The process $\widetilde{K}^\infty$ is the cumulative consumption process associated with the MFE $(Y,Z,F^Z)$ of \hyperref[definition:MFESuperhedgingMFG]{SuperMFG$(\xi)$}, in a similar spirit to the consumption processes as they appear in the analysis of the classical superhedging problem  in \cite{el1995dynamic,kramkov1996optional}. Accordingly, $\widetilde{K}_t^\infty$ may be interpreted as the cumulative amount that can be withdrawn up to time $t$ while preserving the superhedge of the terminal claim $\xi+\rho F$ appearing in \Cref{definition:MFESuperhedgingMFG}.
\end{remark}

\begin{proof}[Proof of \Cref{prop:characterization.mfg.hedging}]
    Let $\mathcal{T}$ and $\mathcal{T}^{-1}$, $\eta^z,A^z,\Phi^z$ and $B^z$
    be defined as in \Cref{lemma:InverseShifting} for $\delta=0$, $\gamma=0$. 
    By \Cref{lemma:InverseShifting}, $\mathcal{T}$ is a bijection on $\mathbb{S}\times\mathbb{H}_{\bmo}^2$, with inverse $\mathcal{T}^{-1}$. 
    We will repeatedly use throughout the proof the identity $\mathbb{E}[\int_0^T z_s \ddd \widehat{W}_s^0\vert \mathcal{F}_T^0]=\int_0^T \Pi^0(z)_s \ddd \widehat{W}_s^0$ for $z\in \mathbb{H}_{\bmo}^2$, from \Cref{lemma:La}. Next, we prove the equivalences of the statements (1) to (3).
    
    \medskip
    $(1)\Longrightarrow (2)$:
        Let $(Y,Z,0)\in \mathbb{S}\times\mathbb{H}_{\bmo}^2\times\mathbb{H}_{\bmo}^2$ be a minimal supersolution of \hyperref[definition:MVBSDEgXi]{MVBSDE$(g,\xi)$}. Then $(X, \theta, 0)$ given by $(X,\theta):=\mathcal{T}(Y,Z)$ satisfies for all $t\in [0,T]$
        \begin{align*}
            X_t+ \int_t^T \theta_s \ddd\widehat{W}_s^0
            &= Y_t - A^Z_t + \int_t^T (Z_s-\eta^Z_s) \ddd \widehat{W}_s^0  \\
            &= Y_t+ \int_t^T Z_s \ddd \widehat{W}_s^0 - \int_0^T \eta^Z_s \ddd \widehat{W}_s^0 \\
            &\ge \xi.
        \end{align*}
        The dynamic inequality follows in the same way. In fact, from \eqref{eq:mv-dynamic-super}, for $0\le s\le t\le T$,
        \begin{equation*}
            X_s+\int_s^t \theta_r \ddd\widehat{W}_r^0
            = Y_s+ \int_s^t Z_r \ddd\widehat{W}_r^0 - A^Z_t
            \ge Y_t - A^Z_t 
            =X_t.
        \end{equation*}
        This shows that $(X, \theta, 0)$ is a supersolution of the  \hyperref[definition:minimalBSDEgXi]{BSDE$(g,\xi)$}.
        Let $(X', \theta', U')\in \mathbb{S}\times\mathbb{H}_{\bmo}^2\times \mathbb{H}_{\bmo}^2$ be another supersolution of the \hyperref[definition:minimalBSDEgXi]{BSDE$(g,\xi)$}. By definition of $g$, we must have $U'=0$. Put $(Y',Z'):=\mathcal{T}^{-1}((X',\theta'))$, i.e. $Y':=X'+B^{\theta'}$ and $Z':=\theta'+\Phi^{\theta'}$. By \Cref{eq:projection.theta=z1} in the proof of \Cref{lemma:InverseShifting}, $\Phi^{\theta'}=\eta^{Z'}$, and therefore, using the supersolution property of $(X', \theta', U')$,
        \begin{align*}
            Y'_t + \int_t^T Z'_s \ddd \widehat{W}_s^0
            &= X'_t + \int_t^T \theta'_s \ddd \widehat{W}_s^0 + \int_0^T \Phi^{\theta'}_s \ddd \widehat{W}_s^0 \\
            &\ge \xi+ \int_0^T \eta^{Z'}_s \ddd \widehat{W}_s^0 = \xi+ \int_0^T \rho \Pi^0(Z')_s \ddd \widehat{W}_s^0
        \end{align*}
        and for all $0\le s\le t \le T$
        \begin{align*}
            Y_s'+\int_s^t Z_r' \ddd \widehat{W}_r^0 = X_s' + \int_s^t \theta_r' \ddd \widehat{W}_r^0+  \int_0^t \Phi_r^{\theta'} \ddd \widehat{W}_r^0 \ge X_t' + \int_0^t \Phi_r^{\theta'} \ddd \widehat{W}_r^0 = Y_t'.
        \end{align*}
        Thus $(Y',Z',0)$ is a supersolution of \hyperref[definition:MVBSDEgXi]{MVBSDE$(g,\xi)$}. By minimality of $(Y,Z,0)$, we have $Y_t-A^Z_t \le Y'_t-A^{Z'}_t$. But $Y_t-A^Z_t=X_t$, and $Y'_t-A^{Z'}_t=X'_t$. Hence,
        \begin{equation*}
            X_t\le X'_t.
        \end{equation*}
        This shows that $(X,\theta,0)$ is a minimal supersolution of the  \hyperref[definition:minimalBSDEgXi]{BSDE$(g,\xi)$}. 
        
    \medskip
    $(2)\Longrightarrow(3)$: 
        Assume that $(X, \theta,0)\in \mathbb{S}\times\mathbb{H}_{\bmo}^2\times \mathbb{H}_{\bmo}^2$ is a minimal supersolution of the \hyperref[definition:minimalBSDEgXi]{BSDE$(g,\xi)$}. We define $(Y,Z)$ by $(Y,Z):=\mathcal{T}^{-1}((X,\theta))$ and $F^Z$ as in \eqref{eq:Fz}. By \Cref{lemma:La} we have
        \begin{equation*}
            \xi+ \rho F^Z
            =\xi+ \int_0^T \eta^Z_s \ddd \widehat{W}_s^0.
        \end{equation*}
        Using the definition of $\mathcal{T}$, \eqref{PhiZPrimeEqRhoPi0Z} and the supersolution property of $(X,\theta)$ we have 
        \begin{align*}
            Y_t + \int_t^T Z_s \ddd \widehat{W}_s^0
            &= X_t + \int_0^t\rho \Pi^0(Z)_s \ddd \widehat{W}_s^0+ \int_t^T\left( \theta_s + \frac{\rho}{1-\bar\rho}\Pi^0(\theta)_s \right)\ddd \widehat{W}_s^0\\
            &= X_t + \int_t^T\theta_s \ddd \widehat{W}_s^0 + \rho\int_0^T\Pi^0(Z)_s \ddd \widehat{W}_s^0\\
            &\ge \xi+ \rho\int_0^T \Pi^0(Z)_s \ddd \widehat{W}_s^0 
            =\xi + \rho F^Z.
        \end{align*}
        Thus $(Y,Z)$ superhedges the equilibrium payoff $\xi +\rho F^Z$. Now let for some $t\in [0,T]$ $(y_t,z)\in L^0(\mathcal{F}_t)\times \mathbb{H}_{\bmo}^2$ be any competitor for the same fixed payoff:
        \begin{equation*}
            y_t+\int_t^T z_s \ddd\widehat{W}_s^0
            \ge \xi+ \rho F^Z = \xi + \int_0^T \eta^Z_s \ddd\widehat{W}_s^0.
        \end{equation*}
        Define $x_t:=y_t-A^Z_t$ and $\nu:=z-\eta^Z$.
        Then
        \begin{equation*}
            x_t + \int_t^T \nu_s \ddd \widehat{W}_s^0 
            = y_t - \int_0^t \eta^Z_s \ddd \widehat{W}_s^0 + \int_t^T z_s \ddd \widehat{W}_s^0 - \int_t^T \eta^Z_s \ddd\widehat{W}_s^0
            \ge \xi.
        \end{equation*}

        Thus $(X^{x_{t},\nu},\theta^{x_{t},\nu},0)$ defined by
        \begin{align}
            \begin{cases}
                X^{x_{t},\nu}:=X \Indi_{[0,t)}+\left(x_{t}+\int_{t}^\cdot \nu_s \ddd \widehat{W}_s^0\right)\Indi_{[t,T]}\Indi_{\{x_{t}<X_{t}\}}  +X\Indi_{[t,T]}\Indi_{\{x_{t}\ge X_{t}\}},\\
                \theta^{x_{t},\nu}:=\theta \Indi_{[0,t]}+\nu\Indi_{(t,T]}\Indi_{\{x_{t}<X_{t}\}}  +\theta \Indi_{(t,T]}\Indi_{\{x_{t}\ge X_{t}\}}
            \end{cases} \label{DefYZUInProofOfRestrictedBSDE}
        \end{align}
        is in $\mathbb{S}\times \mathbb{H}_{\bmo}^2\times \mathbb{H}_{\bmo}^2$ and a supersolution to the  \hyperref[definition:minimalBSDEgXi]{BSDE$(g,\xi)$}. Hence, by the minimality condition of $(X,\theta,0)$ we obtain $X_{t}\le X_{t}^{x_{t},\nu}\le x_{t}$. Adding $A^Z_t$ gives
        \begin{equation*}
            Y_t\le y_t.
        \end{equation*}
        Hence $(Y,Z,F^Z)$ is a mean-field equilibrium. 

    \medskip
    $(3)\Longrightarrow (1)$: 
        Since $(Y,Z,F^Z)$ is a mean-field equilibrium, $(Y,Z)$ is a minimal superhedging pair for the payoff $\xi+\rho F^Z$. In particular, for every $t\in[0,T]$,
        \begin{equation}\label{eq:equilibrium-superhedge1}
            Y_t+\int_t^T Z_s \ddd\widehat{W}_s^0
            \ge \xi+\rho F^Z
            =\xi + \int_0^T \eta^Z_s \ddd\widehat{W}_s^0 .
        \end{equation}
        This gives the terminal inequality of the McKean-Vlasov BSDE. To prove the dynamic supersolution inequality, let $0\le s\le t\le T$. From \eqref{eq:equilibrium-superhedge1} at time $s$,
        \begin{equation*}
            Y_s+\int_s^t Z_r \ddd \widehat{W}_r^0 +\int_t^T Z_r \ddd\widehat{W}_r^0
            \ge \xi + \int_0^T \eta^Z_r \ddd \widehat{W}_r^0 .
        \end{equation*}
        Thus $Y_s+\int_s^t Z_r \ddd \widehat{W}_r^0$ is an admissible superhedging wealth at time $t$, with strategy $Z$ on $[t,T]$. By minimality of the equilibrium wealth $Y_t$ at time $t$, we get
        \begin{equation*}
            Y_t\le Y_s + \int_s^t Z_r \ddd \widehat{W}_r^0 .
        \end{equation*}
        Therefore $(Y,Z,0)$ is a supersolution of the McKean-Vlasov BSDE.

        It remains to prove the McKean-Vlasov minimality condition. Let $(Y',Z',0)\in \mathbb{S}\times \mathbb{H}_{\bmo}^2\times \mathbb{H}_{\bmo}^2$ be any other supersolution of \hyperref[definition:MVBSDEgXi]{MVBSDE$(g,\xi)$}. Since $(Y',Z',0)$ is a supersolution, we have for every $t\in[0,T]$ that
        \begin{equation}\label{eq:competitor-superhedge-own1}
            Y'_t+\int_t^T Z'_s \ddd\widehat{W}_s^0
            \ge \xi +\int_0^T \eta^{Z'}_s \ddd\widehat{W}_s^0 .
        \end{equation}
        We transform this McKean-Vlasov supersolution into an admissible pair for the superhedging problem faced by the equilibrium $(Y,Z,F^Z)$. Fix $t\in[0,T]$ and set
        \begin{equation}\label{eq:competitor-x1}
            x'_t
            := Y'_t-\int_0^t \eta^{Z'}_s \ddd\widehat{W}_s^0 +\int_0^t \eta^Z_s \ddd\widehat{W}_s^0\text{ and } \theta'_s := Z'_s-\eta^{Z'}_s+\eta^Z_s.
        \end{equation}
        Then we obtain
        \begin{align*}
            x'_t+\int_t^T \theta'_s \ddd\widehat{W}_s^0
            &=Y'_t-\int_0^t \eta^{Z'}_s \ddd\widehat{W}_s^0
            +\int_0^t \eta^Z_s \ddd\widehat{W}_s^0
            +\int_t^T \left(Z'_s-\eta^{Z'}_s+\eta^Z_s\right)\ddd\widehat{W}_s^0 \\
            &=Y'_t+\int_t^T Z'_s \ddd\widehat{W}_s^0 -\int_0^T \eta^{Z'}_s \ddd\widehat{W}_s^0 +\int_0^T \eta^Z_s \ddd\widehat{W}_s^0.
        \end{align*}
        Using \eqref{eq:competitor-superhedge-own1}, we obtain
        \begin{equation*}
            x'_t+\int_t^T \theta'_s \ddd\widehat{W}_s^0
            \ge \xi +\int_0^T \eta^Z_s \ddd\widehat{W}_s^0 = \xi+\rho F^Z.
        \end{equation*}
        Since $(Y,Z,F^Z)$ is a mean-field equilibrium, we have by \Cref{definition:MFESuperhedgingMFG}.(iii) $Y_t\le x'_t$. Using the definition of $x'_t$ in \eqref{eq:competitor-x1}, this gives 
        \begin{equation*}
            Y_t-\int_0^t \eta^Z_s \ddd\widehat{W}_s^0
            \le Y'_t-\int_0^t \eta^{Z'}_s \ddd\widehat{W}_s^0 .
        \end{equation*}
        Hence, $(Y,Z,0)$ is a minimal supersolution of the McKean-Vlasov BSDE. 

    We have thus proven the equivalences of the statements (1) to (3). Finally let us show the identity in  \eqref{EquationEqualityForK}. Note that, since $(X,\theta)=\mathcal{T}(Y,Z)$, we obtain by the definition of $\mathcal{T}$
    \begin{equation*}
        X_0+\int_0^t \theta_s \ddd \widehat{W}_s^0-X_t
        = Y_0+\int_0^t \left(Z_s-\eta_s^Z\right) \ddd \widehat{W}_s^0 -\left(Y_t-\int_0^t \eta_s^Z \ddd \widehat{W}_s^0\right) 
        = Y_0 + \int_0^t Z_s \ddd \widehat{W}_s^0-Y_t. 
    \end{equation*}
\end{proof}

\begin{proof}[Proof of \Cref{theorem:wellPosedSuperMFG}]
    First, by \Cref{prop:penalization} there is a unique minimal supersolution \\
    $(X^\infty, \theta^\infty,0)\in\mathbb{S}\times \mathbb{H}_{\bmo}^2\times \mathbb{H}_{\bmo}^2$ of the \hyperref[definition:minimalBSDEgXi]{BSDE$(g,\xi)$}. Hence, by \Cref{prop:characterization.mfg.hedging} there is a unique MFE to \hyperref[definition:MFESuperhedgingMFG]{SuperMFG$(\xi)$}.
\end{proof}

\begin{remark}[Single-agent superhedging problem SSP($\xi$)]
    For $\rho=0$ the MFG of superhedging type \hyperref[definition:MFESuperhedgingMFG]{SuperMFG$(\xi)$} reduces to the single-agent superhedging problem for the claim $\xi$, denoted by SSP($\xi$). The problem is to find a pair $(X, \theta)\in \mathbb{S}\times \mathbb{H}_{\bmo}^2$ satisfying conditions (ii) and (iii) of \Cref{definition:MFESuperhedgingMFG} with $\xi+\rho F$ replaced by $\xi$.
\end{remark}

\begin{proposition}[Representation of the MFE]\label{proposition:ReprMFESuperMFG}
    Let \Cref{ass:AinitialSigmaFieldIntro} hold. Then the unique MFE $(\widetilde{X}^\infty, \widetilde{\theta}^\infty,\widetilde{F}^\infty)\in \mathbb{S}\times \mathbb{H}_{\bmo}^2\times L^0(\mathcal{F}_T^0)$ to \hyperref[definition:MFESuperhedgingMFG]{SuperMFG$(\xi)$} is given by 
    \begin{align*}
        (\widetilde{X}^\infty,\widetilde{\theta}^\infty)
        =\mathcal{T}^{-1}(X^\infty,\theta^\infty)
        =\left(X^\infty + \int_0^\cdot \frac{\rho}{1-\mathbb{E}[\rho]} \Pi^0\left(\theta^\infty\right)_s \ddd \widehat{W}_s^0, \, \theta^\infty+\frac{\rho}{1-\mathbb{E}[\rho]}\Pi^0\left(\theta^\infty\right)\right)
   \end{align*}
   and $\widetilde{F}^\infty=\mathbb{E}[\int_0^T \widetilde{\theta}_s^\infty \ddd \widehat{W}_s^0 \vert \mathcal{F}_T^0]$, where $\mathcal{T}^{-1}$ is the mapping from  \Cref{lemma:InverseShifting} for $\delta=0, \gamma=0$, and $(X^\infty,\theta^\infty,0)\in \mathbb{S}^\infty\times \mathbb{H}_{\bmo}^2\times \mathbb{H}_{\bmo}^2$ the unique minimal supersolution of \hyperref[definition:minimalBSDEgXi]{BSDE$(g,\xi)$}. Moreover, $(X^\infty, \theta^\infty)\in \mathbb{S}\times \mathbb{H}_{\bmo}^2$ is the unique pair solving the single-agent problem SSP($\xi$) and $(\widetilde{X}^\infty,\widetilde{\theta}^\infty,0)\in \mathbb{S}\times \mathbb{H}_{\bmo}^2\times \mathbb{H}_{\bmo}^2$ is the unique minimal supersolution to \hyperref[definition:MVBSDEgXi]{MVBSDE$(g,\xi)$}. Finally, the MFE to \hyperref[definition:MFESuperhedgingMFG]{SuperMFG$(\xi)$} and the solution of SSP$(\xi)$ induce the same consumption process, i.e.,
    \begin{equation*}
        \widetilde{X}_0^\infty+\int_0^\cdot \widetilde{\theta}_s^\infty \ddd \widehat{W}_s^0-\widetilde{X}^\infty
        =X_0^\infty+\int_0^\cdot \theta_s^\infty \ddd \widehat{W}_s^0-X^\infty.
    \end{equation*}
\end{proposition}

\begin{proof}
    By \Cref{prop:penalization} there exists a unique minimal supersolution $(X^\infty,\theta^\infty,0)\in \mathbb{S}\times \mathbb{H}_{\bmo}^2\times \mathbb{H}_{\bmo}^2$ of \hyperref[definition:minimalBSDEgXi]{BSDE$(g,\xi)$}, and moreover $X^\infty\in \mathbb{S}^\infty$. The representation of the unique MFE, and the identity of the corresponding consumption processes follow directly from \Cref{prop:characterization.mfg.hedging}. Applying \Cref{prop:characterization.mfg.hedging} also for $\rho=0$ identifies $(X^\infty, \theta^\infty)$ as the unique solution of the single-agent problem SSP$(\xi)$. 
\end{proof}

\subsection{Mean-Field Game of Exponential Utility Maximization}\label{subsec:ExpMFG}

In this subsection we prove \Cref{theorem:wellPosedExpMFG} about the existence and uniqueness of the MFE to \hyperref[definition:ExpMFG]{ExpMFG$(\xi,\alpha)$}. Moreover, in \Cref{corollary:RepresentationMFEExpMFG} we provide three equivalent constructions of the MFE, namely via the solution of a McKean-Vlasov-BSDE, the solution of a BSDE, and the solution of some  single-agent exponential utility maximization problem. To this end, the mapping $\mathcal{T}^{-1}$ from the inverse shifting \Cref{lemma:InverseShifting} (with $\delta=\rho\mathbb{E}[x_0],\, \gamma=\frac{1}{\alpha}\varphi$) will be used.

Let us begin by considering the single-agent exponential utility maximization problem with terminal claim $\kappa \in L^0(\mathcal{F}_T)$, risk aversion $\alpha$, and initial wealth $x_0\in L^2(\mathcal{F}_0)$ 
\begin{equation}
    \text{maximize }\mathbb{E}\left[-\exp(-\alpha (X_T^{\theta}-\kappa))\vert \mathcal{F}_0\right] \text{ over } \theta \in \mathbb{H}_{\bmo}^2(\mathbb{P}), \label{SingleAgentProbForBOld}
\end{equation}  
where $X^\theta$ is given by  $X^\theta:=x_0+\int_0^\cdot \theta_t \ddd \widehat{W}_t^0$ and the associated value function $V^{\kappa,\alpha}$ is defined as
\begin{align}
    V_t^{\kappa, \alpha}(x_t): =\esssup_{\theta\in \mathbb{H}_{\bmo}^2}\mathbb{E}\left[-\exp\left(-\alpha \left(x_t+\int_t^T \theta_s \ddd \widehat{W}_s^0 - \kappa \right)\right)\bigg\vert \mathcal{F}_t \right], \label{DefValueFctV}
\end{align}
for an initial capital $x_t\in L^2(\mathbb{P},\mathcal{F}_t)$ at time $t$. 
    
The following result is classical and follows the martingale optimality approach developed in Hu et al. \cite{hu2005utility}. Because we compare with the terminal wealth of the mean-field average $F$ in  \hyperref[definition:ExpMFG]{ExpMFG$(\xi,\alpha)$}, the terminal liability $\kappa$ is a priori unbounded, a case not covered by \cite{hu2005utility}. We therefore give a proof based on BMO theory to allow unbounded terminal conditions.

\begin{proposition}[Optimal strategy in single-agent optimization problem]\label{proposition:BechUnique}~\\
    Let \Cref{ass:AinitialSigmaFieldExpIntro} hold and let $\alpha\in \mathcal{A}$, $\kappa\in L^0(\mathcal{F}_T)$ be given. If the BSDE 
    \begin{align}
        \left\{\arraycolsep=1pt \def\arraystretch{1.2}
        \begin{array}{ll}
            \ddd Y_t&= (Z_t \varphi_t + \frac{\abs{\varphi_t}^2}{2\alpha} - \frac{\alpha}{2}\abs{U_t}^2) \ddd t
            + Z_t \ddd W_t^0 + U_t \ddd W_t^\perp, \quad t\in [0,T],\\
            Y_T&= \kappa
        \end{array}\label{BSDEBech}\right.
    \end{align}
    has a solution $(Y^\kappa,Z^\kappa,U^\kappa)\in \mathbb{S}^2(\mathbb{P})\times \mathbb{H}_{\bmo}^2(\mathbb{P})\times \mathbb{H}_{\bmo}^2(\mathbb{P})$, then the process 
    \begin{align}
        \theta^\kappa =Z^\kappa+\frac{1}{\alpha}\varphi 
        \label{ThetaStar}
    \end{align}
    is the unique solution of the single-agent utility maximization problem \eqref {SingleAgentProbForBOld} and the value function satisfies
    \begin{align}
        V_t^{\kappa, \alpha}(x_t)= -\exp\left(-\alpha (x_t-Y_t^\kappa)\right), \quad \text{ for } x_t\in L^2(\mathbb{P},\mathcal{F}_t), t\in [0,T].\label{VKappaAlphaRepr}
    \end{align}
\end{proposition}

\begin{proof}
    We first prove existence. Let $(Y,Z,U)\in \mathbb{S}^2(\mathbb{P})\times \mathbb{H}_{\bmo}^2(\mathbb{P})\times \mathbb{H}_{\bmo}^2(\mathbb{P})$ be a solution to the BSDE \eqref{BSDEBech}. Since $\alpha$ is bounded and $x_0, Y_0$ are $\mathcal{F}_0$-measurable and $\mathbb{P}$-almost surely finite due to $x_0\in L^2(\mathcal{F}_0), Y\in \mathbb{S}^2(\mathbb{P})$, the random variable $\exp(-\alpha(Y_0-x_0))$ is strictly positive, finite and $\mathcal{F}_0$-measurable. Hence, this factor can be taken outside the conditional expectation in \eqref{SingleAgentProbForBOld} without changing the set of maximizers. Hence, using the notation of $\widehat{W}^0$ from \eqref{DefWHat}, it follows that any optimal strategy $\theta^\kappa\in \mathbb{H}_{\bmo}^2$ is optimal for \eqref{SingleAgentProbForBOld} if and only if 
    \begin{equation}
        \mathbb{E}\left[-\exp\bigg(-\alpha\Big(Y_0 + \int_0^T \theta_s^\kappa \ddd \widehat{W}_s^0-\kappa\Big)\bigg)\bigg\vert \mathcal{F}_0\right]
        =\esssup_{\theta \in \mathbb{H}_{\bmo}^2(\mathbb{P})}\mathbb{E}\left[-\exp\bigg(-\alpha\Big(Y_0 + \int_0^T \theta_s \ddd \widehat{W}_s^0-\kappa\Big)\bigg)\bigg\vert \mathcal{F}_0\right]. \label{auxiliaryOptimizationProblem}
    \end{equation}
    Furthermore, one obtains by inserting the BSDE representation of $Y_0$ that
    \begin{align}
        &-\exp\left(-\alpha \bigg(Y_0+\int_0^T \theta_s \ddd \widehat{W}_s^0 - \kappa\bigg)\right)\notag\\
        &=-\exp\left(-\alpha \bigg(\kappa+\int_0^T \left( -Z_s \varphi_s - \frac{\abs{\varphi_s}^2}{2\alpha}+\frac{\alpha}{2}\abs{U_s}^2\right) \ddd s - \int_0^T Z_s \ddd W_s^0 - \int_0^T U_s \ddd W_s^\perp+\int_0^T \theta_s \ddd \widehat{W}_s^0 - \kappa\bigg)\right)\notag\\
        &= -\exp\left(-\alpha \bigg(\int_0^T \left(- \frac{\abs{\varphi_s}^2}{2\alpha}+\frac{\alpha}{2}\abs{U_s}^2\right) \ddd s - \int_0^T U_s \ddd W_s^\perp+\int_0^T (\theta_s-Z_s) \ddd \widehat{W}_s^0\bigg)\right)\notag\\
        &=-\mathcal{E}\left(-\alpha \bigg(\int_0^\cdot (\theta_s - Z_s) \ddd W_s^0 -\int_0^\cdot U_s \ddd W_s^\perp  \bigg)\right)_T
        \exp\left(\int_0^T \frac{\alpha^2}{2}\abs{\theta_s-Z_s}^2+\frac{\abs{\varphi_s}^2}{2} - \alpha (\theta_s-Z_s)\varphi_s \ddd s\right)\notag\\
        &=-e^{(\alpha^2/2) \int_0^T \abs{\theta_s-Z_s-\varphi_s/\alpha}^2 \ddd s}\mathcal{E}\left(-\alpha \int_0^\cdot (\theta_s - Z_s) \ddd W_s^0+\int_0^\cdot \alpha U_s \ddd W_s^\perp \right)_T\label{StochasticExponentialSingleAgent}
    \end{align}
    for any $\theta \in \mathbb{H}_{\bmo}^2(\mathbb{P})$. Since $Z,\theta, U$ are in  $\mathbb{H}_{\bmo}^2(\mathbb{P})$ the martingale inside the stochastic exponential is a continuous $\bmo(\mathbb{P})$-martingale. Thus, according to \cite[Theorem~2.3]{kazamaki1994continuous} the stochastic exponential is a uniformly integrable $\mathbb{P}$-martingale. The exponent in the first factor in \eqref{StochasticExponentialSingleAgent} is non-negative. The essential supremum of the expected utility of \eqref{StochasticExponentialSingleAgent} conditioned on $\mathcal{F}_0$  and hence the essential supremum in \eqref{auxiliaryOptimizationProblem} is therefore  attained when the non-negative integrand in the exponent of the first factor equals $0$, i.e., for $\theta^\kappa:=Z+\varphi/{\alpha}$. Since $Z$ is in $ \mathbb{H}_{\bmo}^2(\mathbb{P})$, $\varphi$ is bounded and $\alpha$ bounded away from $0$, $\theta^\kappa\in \mathbb{H}_{\bmo}^2(\mathbb{P})$ follows by linearity of $\mathbb{H}_{\bmo}^2(\mathbb{P})$. 
      
    Moreover, by the martingale property of the stochastic exponential in \eqref{StochasticExponentialSingleAgent}, the essential supremum in \eqref{auxiliaryOptimizationProblem} equals $-1$. Returning to the original optimization problem therefore gives 
    \begin{align} 
        \esssup_{\theta \in \mathbb{H}_{\bmo}^2(\mathbb{P})} \mathbb{E}\left[ -\exp\left(-\alpha(X_T^\theta - \kappa)\right) \middle\vert \mathcal{F}_0 \right] = -\exp\left(-\alpha(x_0 - Y_0)\right). \label{ValueAtZero} 
    \end{align} 
    In particular, 
    \begin{align} 
        -\infty < \esssup_{\theta\in\mathbb{H}_{\bmo}^2(\mathbb{P})} \mathbb{E}\left[ -\exp\left(-\alpha(X_T^\theta-\kappa)\right) \middle\vert \mathcal{F}_0 \right] <0. \label{WellPosedSingleAgent} 
    \end{align}

    Next, we show uniqueness. Since by \eqref{WellPosedSingleAgent} the optimization problem \eqref{SingleAgentProbForBOld} is well-posed, the proof of uniqueness is straightforward. By strict concavity of the exponential utility function and convexity of the (linear) space of admissible strategies $\mathbb{H}_{\bmo}^2(\mathbb{P})$ over which the utility maximization problem is posed, one obtains uniqueness (a.s.) of the optimal terminal wealth. Since $\mathbb{H}_{\bmo}^2(\mathbb{P})=\mathbb{H}_{\bmo}^2(\mathbb{Q})$ by \hyperref[item:HBMOmuEqHBMOnu3]{\Cref*{proposition:ChangeOfMeasureMuNu}.3}, the optimal wealth process is a $\mathbb{Q}$-martingale, and thus uniqueness of the terminal wealth implies uniqueness of the  optimal wealth process up to indistinguishability. Since uniqueness of strategies is defined up to indistinguishability of the associated gains process, we thus obtain uniqueness of the strategy. 

    Finally, the claim \eqref{VKappaAlphaRepr} for the optimal value function of the single-agent problem follows by repeating the arguments up to \eqref{ValueAtZero} with $t$ in place of $0$, while keeping the solution $(Y,Z,U)$ of the BSDE \eqref{BSDEBech} defined on the full time interval $[0,T]$. 
\end{proof}

Next, we turn to the analysis of the exponential MFG, \hyperref[definition:ExpMFG]{ExpMFG$(\xi,\alpha)$}, of competitive investment and hedging. To this end, \Cref{lemma:SoluMKVbsdeOld} establishes the well-posedness of the characterizing McKean-Vlasov BSDE for the MFE, while \Cref{lemma:ExistenceUniquenessOfSingleBSDEOld} verifies the assumptions needed to apply \Cref{proposition:BechUnique} in the proof of \Cref{theorem:wellPosedExpMFG} about the existence and uniqueness of the MFE to \hyperref[definition:ExpMFG]{ExpMFG$(\xi,\alpha)$}. Finally, \Cref{corollary:RepresentationMFEExpMFG} provides a full characterization of this MFE.

\begin{lemma}\label{lemma:SoluMKVbsdeOld}
    Let $\alpha\in \mathcal{A}$, and let \Cref{ass:AinitialSigmaFieldIntro,ass:AinitialSigmaFieldExpIntro} hold.
    Then the McKean-Vlasov BSDE
    \begin{equation}
         \begin{cases}
            \ddd Y_t = \left(Z_t\varphi_t + \frac{\abs{\varphi_t}^2}{2\alpha} - \frac{\alpha}{2}\abs{U_t}^2 \right)d t + Z_t \ddd W_t^0 + U_t \ddd W_t^\perp, \quad t\in [0,T],\\
            Y_T =\xi + \rho \mathbb{E}[x_0+\int_0^T (Z_s+ \frac{1}{\alpha}\varphi_s)d\widehat{W}_s^0 \vert \mathcal{F}_T^{0}]
         \end{cases}\label{CharBSDEOld}
    \end{equation}
    has a unique solution $(Y,Z,U)$ in $\mathbb{S}^2(\mathbb{P})\times \mathbb{H}_{\bmo}^2(\mathbb{P}) \times \mathbb{H}_{\bmo}^2(\mathbb{P})$. It is given by 
    \begin{equation}
        (Y,Z)=\mathcal{T}^{-1}(Y^\xi, Z^\xi), \,  U=U^\xi,
    \label{MKVBSDEReprPiThetaBOld}
    \end{equation}
    where $(Y^{\xi},Z^{\xi},U^{\xi})\in \mathbb{S}^\infty(\mathbb{P})\times \mathbb{H}_{\bmo}^2(\mathbb{P}) \times \mathbb{H}_{\bmo}^2(\mathbb{P})$ is the unique solution of the BSDE \eqref{BSDEBech} with terminal condition $\kappa=\xi$ and $\mathcal{T}^{-1}$ is the mapping from  \Cref{lemma:InverseShifting} with $\delta=\rho\mathbb{E}[x_0], \gamma=\frac{1}{\alpha} \varphi$.
\end{lemma}

\begin{proof}
    Define $\mathcal{T},\mathcal{T}^{-1}:\mathbb{S}^2(\mathbb{P})\times \mathbb{H}_{\bmo}^2 \rightarrow \mathbb{S}^2(\mathbb{P})\times \mathbb{H}_{\bmo}^2$ as in \Cref{lemma:InverseShifting} with $\delta=\rho\mathbb{E}[x_0], \gamma=\frac{1}{\alpha} \varphi$. By \Cref{lemma:InverseShifting}, these maps are mutually inverse bijections on $\mathbb{S}^2(\mathbb{P})\times \mathbb{H}_{\bmo}^2$. We first show that they even establish a bijection between solutions of the McKean-Vlasov BSDE \eqref{CharBSDEOld} and solutions of the BSDE \eqref{BSDEBech} with terminal condition $\kappa=\xi$.

    Let $(Y,Z,U), (Y^\xi,Z^\xi,U^\xi) \in \mathbb{S}^2(\mathbb{P})\times\mathbb{H}_{\bmo}^2(\mathbb{P})\times\mathbb{H}_{\bmo}^2(\mathbb{P})$ be related by 
    \begin{equation}
        (Y^\xi, Z^\xi)=\mathcal{T}(Y,Z), \, U^\xi=U,  \label{TauShift}
    \end{equation}
    equivalently,    
    \begin{equation}
        (Y,Z)=\mathcal{T}^{-1}(Y^\xi, Z^\xi), \, U=U^\xi .\label{TauInverseShift}
    \end{equation} 
    We next show that the following equivalence holds.
    \begin{itemize}
        \item[(i)] The process $(Y,Z,U)$ is a solution of the McKean-Vlasov BSDE \eqref{CharBSDEOld}. \label{item:soluMcVBSDE}
        \item[(ii)] The process $(Y^\xi,Z^\xi,U^\xi)$ is a solution of the BSDE \eqref{BSDEBech} with terminal condition $\kappa=\xi$. \label{item:soluBSDE}
    \end{itemize}
    Suppose first that $(Y,Z,U)\in \mathbb{S}^2(\mathbb{P})\times \mathbb{H}_{\bmo}^2(\mathbb{P})\times \mathbb{H}_{\bmo}^2(\mathbb{P})$ is a solution of the McKean-Vlasov BSDE \eqref{CharBSDEOld}. By \eqref{TauShift} and the definition of $\mathcal{T}$ 
    \begin{equation}
        Y^\xi=Y-\rho\mathbb{E}[x_0]-\int_0^\cdot \rho\Pi^0\left(Z+\frac{1}{\alpha}\varphi\right)_s \ddd \widehat{W}_s^0, \quad Z^\xi=Z- \rho\Pi^0\left(Z+\frac{1}{\alpha}\varphi\right), \quad U^\xi=U. \label{ReprYXiZXiUXiFromMF}
    \end{equation}
    Moreover, applying \Cref{lemma:La}, we obtain
    \begin{equation}
        \mathbb{E}\left[\int_0^T \left(Z_s+\frac{1}{\alpha}\varphi_s\right) \ddd\widehat{W}_s^0\middle\vert\mathcal{F}_T^0\right]
        =\int_0^T \Pi^0\left(Z+\frac{1}{\alpha}\varphi\right)_s \ddd\widehat{W}_s^0.\label{FEquality}
    \end{equation}
    Substituting these identities \eqref{ReprYXiZXiUXiFromMF}, \eqref{FEquality} into the representation of the McKean-Vlasov BSDE \eqref{CharBSDEOld} and using that $x_0$ is $\mathcal{F}_0$-measurable and $\mathcal{F}_0$ is independent of $\mathcal{F}_T^0$ and $\ddd \widehat{W}_t^0=\ddd W_t^0+\varphi_t \ddd t$, we obtain that $(Y^\xi,Z^\xi,U^\xi)\in \mathbb{S}^2(\mathbb{P})\times \mathbb{H}_{\bmo}^2\times \mathbb{H}_{\bmo}^2$ is a solution of the BSDE \eqref{BSDEBech} with terminal condition $\kappa=\xi$.

    Conversely, suppose that $(Y^\xi,Z^\xi,U^\xi)\in \mathbb{S}^2(\mathbb{P})\times \mathbb{H}_{\bmo}^2\times \mathbb{H}_{\bmo}^2$ is a solution of the BSDE \eqref{BSDEBech} with terminal condition $\kappa=\xi$. By \eqref{TauInverseShift} and the definition of $\mathcal{T}^{-1}$ we obtain
    \begin{equation}
        Y=Y^\xi+\rho\mathbb{E}[x_0]+\int_0^\cdot \frac{\rho}{1-\mathbb{E}[\rho]} \Pi^0\left(Z^\xi+\frac{1}{\alpha}\varphi\right)_s \ddd \widehat{W}_s^0, \,
        Z=Z^\xi+\frac{\rho}{1-\mathbb{E}[\rho]} \Pi^0\left(Z^\xi+\frac{1}{\alpha}\varphi\right), \,
        U=U^\xi.
    \label{ReprMFYZUViaYXiZXIUXi}
    \end{equation}
    We first note that
    \begin{equation}
        \frac{1}{1-\mathbb{E}[\rho]} \Pi^0\left(Z^\xi+\frac{1}{\alpha}\varphi\right)= \Pi^0\left(Z+\frac{1}{\alpha}\varphi\right).
    \label{Pi0ZXiRelationPi0Z}
    \end{equation}
    Indeed, since $\rho$ is independent of $\mathcal{F}_T^0$ it follows by the relation between $Z$ and $Z^\xi$ from \eqref{ReprMFYZUViaYXiZXIUXi},
    \begin{align*}
        \Pi^0\left(Z+\frac{1}{\alpha}\varphi\right)
        =\Pi^0\left(Z^\xi+\frac{1}{\alpha}\varphi\right)
        +\Pi^0\left(\frac{\rho}{1-\mathbb{E}[\rho]} \Pi^0\left(Z^\xi+\frac{1}{\alpha}\varphi\right)\right)
        =\frac{1}{1-\mathbb{E}[\rho]}\Pi^0\left(Z^\xi+ \frac{1}{\alpha}\varphi\right).
    \end{align*}
    Moreover, \eqref{Pi0ZXiRelationPi0Z} and \Cref{lemma:La} imply
    \begin{align}
    \int_0^T\frac{1}{1-\mathbb{E}[\rho]} \Pi^0\left(Z^\xi+\frac{1}{\alpha}\varphi\right)_s \ddd \widehat{W}_s^0
    &= \mathbb{E}\left[ \int_0^T \left(Z_s+\frac{1}{\alpha}\varphi_s\right) \ddd\widehat{W}_s^0 \middle\vert \mathcal{F}_T^0 \right]. \label{eq:MVBSDEExpMFGLem}
    \end{align}
    Substituting the identities \eqref{ReprMFYZUViaYXiZXIUXi} into the representation of the BSDE \eqref{BSDEBech} with terminal condition $\kappa=\xi$, and using that $\ddd \widehat{W}_t^0=\ddd W_t^0 +\varphi_t \ddd t$, identity \eqref{eq:MVBSDEExpMFGLem} and that $x_0$ is $\mathcal{F}_0$-measurable and $\mathcal{F}_0$ is independent of $\mathcal{F}_T^0$, we obtain that $(Y,Z,U)\in \mathbb{S}^2(\mathbb{P})\times \mathbb{H}_{\bmo}^2\times \mathbb{H}_{\bmo}^2$ is a solution of the McKean-Vlasov BSDE \eqref{CharBSDEOld}, and the claimed equivalence follows. 

    Based on this, we next prove existence and uniqueness. First, by \Cref{lemma:ExistenceSoluBSDEsingleAgentProbForExponentialMFG} the BSDE \eqref{BSDEBech} with terminal condition $\kappa=\xi$ admits a unique solution $(Y^{\xi},Z^{\xi},U^{\xi})\in \mathbb{S}^2(\mathbb{P})\times \mathbb{H}_{\bmo}^2(\mathbb{P},\R^{d^0})\times \mathbb{H}_{\bmo}^2(\mathbb{P}, \R^{d^\perp})$, and $Y^{\xi}$ is even in $\mathbb{S}^\infty$. Define $(Y,Z):=\mathcal{T}^{-1}(Y^\xi,Z^\xi),\, U:=U^\xi$. By the first part of the present proof  \hyperref[item:soluBSDE]{(ii)} implies \hyperref[item:soluMcVBSDE]{(i)}, and we obtain that $(Y,Z,U)$ is a solution of the McKean-Vlasov BSDE \eqref{CharBSDEOld} and has the representation \eqref{MKVBSDEReprPiThetaBOld}. For uniqueness let $(\bar{Y},\bar{Z},\bar{U})\in \mathbb{S}^2(\mathbb{P})\times \mathbb{H}_{\bmo}^2\times \mathbb{H}_{\bmo}^2$ be another solution of the McKean-Vlasov BSDE \eqref{CharBSDEOld}. Define $(\bar{Y}^\xi, \bar{Z}^\xi):=\mathcal{T}(\bar{Y},\bar{Z}), \, \bar{U}^\xi:=\bar{U}$. Again, by the first part of the present proof \hyperref[item:soluMcVBSDE]{(i)} implies \hyperref[item:soluBSDE]{(ii)} and thus $(\bar{Y}^\xi,\bar{Z}^\xi,\bar{U}^\xi)$ is a solution of the BSDE \eqref{BSDEBech} with terminal condition $\kappa=\xi$. By uniqueness (\Cref{lemma:ExistenceSoluBSDEsingleAgentProbForExponentialMFG}) of the solution of the BSDE, $(\bar{Y}^\xi,\bar{Z}^\xi,\bar{U}^\xi)=(Y^\xi,Z^\xi,U^\xi)$ in $\mathbb{S}^2(\mathbb{P})\times \mathbb{H}_{\bmo}^2\times \mathbb{H}_{\bmo}^2$. Applying $\mathcal{T}^{-1}$ to the first two components yields $(\bar{Y},\bar{Z})=(Y,Z)$ in $\mathbb{S}^2(\mathbb{P})\times \mathbb{H}_{\bmo}^2$ and $\bar{U}=U$ in $\mathbb{H}_{\bmo}^2$ follows from $\bar{U}=\bar{U}^\xi=U^\xi=U$. 
\end{proof}

\begin{lemma}\label{lemma:ExistenceUniquenessOfSingleBSDEOld}
	Let $\alpha\in \mathcal{A}$, and let \Cref{ass:AinitialSigmaFieldIntro,ass:AinitialSigmaFieldExpIntro} hold. Then for any strategy $\bar{\theta}\in \mathbb{H}_{\bmo}^2(\mathbb{P})$, the BSDE \eqref{BSDEBech} with terminal condition $\kappa=\xi + \rho \mathbb{E}[x_0+\int_0^T \bar{\theta}_s \ddd \widehat{W}_s^0\vert \mathcal{F}_T^{0}]$ has a solution $(Y,Z,U)\in \mathbb{S}^2(\mathbb{P})\times \mathbb{H}_{\bmo}^2(\mathbb{P})\times \mathbb{H}_{\bmo}^2(\mathbb{P})$.
\end{lemma}

\begin{proof}
    Since $\xi$ is bounded, by \Cref{lemma:ExistenceSoluBSDEsingleAgentProbForExponentialMFG} the BSDE \eqref{BSDEBech} with terminal condition $\kappa=\xi$ admits a solution $(Y^{\xi},Z^{\xi},U^{\xi})\in \mathbb{S}^\infty(\mathbb{P})\times \mathbb{H}_{\bmo}^2(\mathbb{P},\R^{d^0})\times \mathbb{H}_{\bmo}^2(\mathbb{P}, \R^{d^\perp})$. 
    Define
    \begin{align*}
        (Y,Z,U):=\left(Y^\xi+\rho \mathbb{E}[x_0]+ \int_0^\cdot  \rho\Pi^0(\bar{\theta})_{s}  \ddd \widehat{W}_s^0,\,Z^\xi+\rho \, \Pi^0(\bar{\theta}),\,U^\xi\right).
    \end{align*}
    By the boundedness  and $\mathcal{F}_0$-measurability of $\rho$, \Cref{lemma:zBMOozBMOOld,lemma:BMOqMartAllMoments}, this triple belongs to $\mathbb{S}^2(\mathbb{P})\times \mathbb{H}_{\bmo}^2\times \mathbb{H}_{\bmo}^2$. Moreover, using \Cref{lemma:La} and that $x_0$ is $\mathcal{F}_0$-measurable and $\mathcal{F}_0$ is independent of $\mathcal{F}_T^0$, it is a solution of the BSDE \eqref{BSDEBech} with terminal condition $\kappa=\xi + \rho \mathbb{E}[x_0+\int_0^T \bar{\theta}_s \ddd \widehat{W}_s^0\vert \mathcal{F}_T^{0}]$. 
\end{proof}

\begin{proof}[Proof of \Cref{theorem:wellPosedExpMFG}]
    By \Cref{lemma:SoluMKVbsdeOld} the McKean-Vlasov BSDE \eqref{CharBSDEOld} admits a solution\\ 
    $(Y, Z, U) \in \mathbb{S}^2(\mathbb{P})\times \mathbb{H}_{\bmo}^2(\mathbb{P}) \times \mathbb{H}_{\bmo}^2(\mathbb{P})$. Define
    \begin{equation*}
        \widetilde{\theta}:=Z+\frac{1}{\alpha}\varphi, \quad \widetilde{F}:=\mathbb{E}\left[x_0+\int_0^T \widetilde{\theta}_s \ddd \widehat{W}_s^0 \middle \vert \mathcal{F}_T^0\right].
    \end{equation*}
    Then, $(Y,Z,U)$ also solves the BSDE \eqref{BSDEBech} with terminal condition $\kappa=\xi+\rho \widetilde{F}$. Hence, by \Cref{proposition:BechUnique},\\ 
    $\mathbb{E}[-\exp(-\alpha(x_0+\int_0^T \widetilde{\theta}_s \ddd \widehat{W}_s^0-(\xi+\rho \widetilde{F})))\vert \mathcal{F}_0]=\underset{\theta'\in \mathbb{H}_{\bmo}^2}{\esssup} \mathbb{E}[-\exp(-\alpha(x_0+\int_0^T \theta_s' \ddd \widehat{W}_s^0-(\xi+\rho \widetilde{F})))\vert \mathcal{F}_0]$ and thus $(\widetilde{\theta},\widetilde{F})$ is an MFE to  \hyperref[definition:ExpMFG]{ExpMFG$(\xi,\alpha)$}.

    For uniqueness, let $(\theta,F)\in \mathbb{H}_{\bmo}^2\times L^0(\mathcal{F}_T^0)$ be another MFE to \hyperref[definition:ExpMFG]{ExpMFG$(\xi,\alpha)$}. Then, by definition 
    \begin{equation}
        F=\mathbb{E}\left[x_0+\int_0^T \theta_s \ddd \widehat{W}_s^0 \middle \vert \mathcal{F}_T^0\right]\label{ReprFUniquenessProofExp}
    \end{equation}
    and \\
    $\mathbb{E}[-\exp(-\alpha(x_0+\int_0^T \theta_s \ddd \widehat{W}_s^0-(\xi+\rho F)))\vert \mathcal{F}_0]=\underset{\theta'\in \mathbb{H}_{\bmo}^2}{\esssup} \mathbb{E}[-\exp(-\alpha(x_0+\int_0^T \theta_s' \ddd \widehat{W}_s^0-(\xi+\rho F)))\vert \mathcal{F}_0]$. By \Cref{lemma:ExistenceUniquenessOfSingleBSDEOld} there exists a solution $(Y^{\xi+\rho F},Z^{\xi+\rho F},U^{\xi+\rho F})\in \mathbb{S}^2(\mathbb{P})\times \mathbb{H}_{\bmo}^2\times \mathbb{H}_{\bmo}^2$ of the BSDE \eqref{BSDEBech} with terminal condition $\kappa=\xi + \rho F$, and \Cref{proposition:BechUnique} yields $\theta=Z^{\xi+\rho F}+\frac{1}{\alpha}\varphi$. Together with the identity \eqref{ReprFUniquenessProofExp} this implies that $(Y^{\xi+\rho F},Z^{\xi+\rho F},U^{\xi+\rho F})$ is a solution of the McKean-Vlasov BSDE \eqref{CharBSDEOld}. But \Cref{lemma:SoluMKVbsdeOld} tells us that this equation has at most one solution. Therefore the mean-field equilibrium is unique.
\end{proof}

\begin{corollary}[Representation of the MFE]\label{corollary:RepresentationMFEExpMFG}
    Let $\alpha\in \mathcal{A}$ and let  \Cref{ass:AinitialSigmaFieldIntro,ass:AinitialSigmaFieldExpIntro} hold. Let $(\widetilde{\theta},\widetilde{F})$ denote the unique MFE of \hyperref[definition:ExpMFG]{ExpMFG$(\xi,\alpha)$}. Then 
    \begin{equation}
        \widetilde{\theta}=\theta^\xi + \frac{\rho}{1-\mathbb{E}[\rho]}\Pi^0(\theta^\xi), \label{CharMFEExpMFGViaSingleAgent}
    \end{equation} 
    where $\theta^\xi$ is the unique optimal strategy to the single-agent problem \eqref{SingleAgentProbForBOld} with liability $\kappa=\xi$ and given by
    $\theta^\xi=Z^\xi+\frac{1}{\alpha}\varphi$, where $(Y^\xi,Z^\xi,U^\xi)\in \mathbb{S}^2(\mathbb{P})\times \mathbb{H}_{\bmo}^2(\mathbb{P})\times \mathbb{H}_{\bmo}^2(\mathbb{P})$ is a solution of the BSDE \eqref{BSDEBech} with terminal condition $\kappa=\xi$.

    The equilibrium strategy $\widetilde{\theta}$ also satisfies the representation
    \begin{align}
        \widetilde{\theta}=\frac{1}{\alpha}\varphi + Z \label{CharMFEExpMFGViaMFBSDE}
    \end{align}
    where $(Y,Z,U)\in \mathbb{S}^2(\mathbb{P})\times \mathbb{H}_{\bmo}^2(\mathbb{P})\times\mathbb{H}_{\bmo}^2(\mathbb{P})$ is the unique solution of the McKean-Vlasov BSDE \eqref{CharBSDEOld}.
\end{corollary}

\begin{proof}
    The representation \eqref{CharMFEExpMFGViaMFBSDE} of the MFE strategy directly follows from the proof of \Cref{theorem:wellPosedExpMFG}. For the other representation \eqref{CharMFEExpMFGViaSingleAgent} of the MFE strategy, first note that by \Cref{lemma:ExistenceSoluBSDEsingleAgentProbForExponentialMFG} the BSDE \eqref{BSDEBech} with terminal condition $\kappa=\xi$ admits a solution $(Y^{\xi},Z^{\xi},U^{\xi})\in \mathbb{S}^\infty(\mathbb{P})\times \mathbb{H}_{\bmo}^2(\mathbb{P},\R^{d^0})\times \mathbb{H}_{\bmo}^2(\mathbb{P}, \R^{d^\perp})$. Hence, by \Cref{proposition:BechUnique} the strategy $\theta^{\xi} := \frac{1}{\alpha}\varphi+Z^\xi$ is the unique solution of the utility maximization problem \eqref{SingleAgentProbForBOld} with terminal endowment $\kappa=\xi$. Hence, the representation \eqref{CharMFEExpMFGViaSingleAgent} of the MFE strategy follows from the representation \eqref{CharMFEExpMFGViaMFBSDE} and the construction \eqref{MKVBSDEReprPiThetaBOld} of the solution of the McKean-Vlasov BSDE \eqref{CharBSDEOld} in \Cref{lemma:SoluMKVbsdeOld}.
\end{proof}

\subsection{Mean-Field Game of Quadratic Hedging}\label{subsec:QuadraticMFG} 

In this section we prove \Cref{theorem:wellPosedMVMFG} about the existence and uniqueness of the MFE to \hyperref[definition:MFEmvMFG]{QH-MFG$(\xi)$}. Moreover, in \Cref{corollary:RepresentationMFEmvMFG} we show that the MFE can be constructed in three different ways, namely from the solution of a McKean-Vlasov BSDE, or via the mapping $\mathcal{T}^{-1}$ from the inverse shifting \Cref{lemma:InverseShifting} (with $\delta=0,\, \gamma=0$) from the solution of a BSDE, or the solution of some single-agent problem of quadratic hedging type.

Recall the measure $\mathbb{Q}$ from \eqref{DefGeneralMeasureQ} and let us begin by considering the single-agent problem of quadratic hedging type with terminal claim $\kappa \in L^2(\mathcal{F}_T, \mathbb{Q})$. We seek
\begin{equation}
    \begin{cases}
        \text{$(X^*, \theta^*)\in \mathbb{S}^2(\mathbb{Q})\times \mathbb{H}^2(\mathbb{Q})$ such that for all $t\in [0,T]$}\\
        (X_t^*, \theta^*) \text{ minimizes }\mathbb{E}^{\mathbb{Q}}\left[\abs{x_t+\int_t^T \theta \ddd \widehat{W}_s^0-\kappa}^2\middle \vert \mathcal{F}_t\right] \text{ over } (x_t,\theta) \in L^2(\mathcal{F}_t, \mathbb{Q})\times \mathbb{H}^2(\mathbb{Q}). \label{SingleAgentMeanVarianceProbAllt}
    \end{cases}
\end{equation} 
The following result shows that this single-agent problem has a unique solution, and that it is given by the solution of some BSDE with trivial generator. 

\begin{proposition}[Solution of single-agent $L^2(\mathbb{Q})$-loss problem]\label{proposition:SingleAgentMeanVarianceAllt}
    Let $\kappa\in L^2(\mathcal{F}_T, \mathbb{Q})$ be given. Then there exists a unique solution $(X^*,\theta^*)\in \mathbb{S}^2(\mathbb{Q})\times \mathbb{H}^2(\mathbb{Q})$ to the quadratic hedging problem \eqref{SingleAgentMeanVarianceProbAllt}. It is given by 
    \begin{equation*}
        (X^*,\theta^*)=(Y^\kappa,\, Z^\kappa),
    \end{equation*}
    where $(Y^\kappa,Z^\kappa, U^\kappa)\in \mathbb{S}^2(\mathbb{Q})\times \mathbb{H}^2(\mathbb{Q})\times \mathbb{H}^2(\mathbb{Q})$ is the unique solution to the BSDE
    \begin{align}
        \left\{\arraycolsep=1pt \def\arraystretch{1.2}
		\begin{array}{ll}
    		\ddd Y_t^\kappa&= Z_t^\kappa\ddd \widehat{W}_t^0 + U_t^\kappa \ddd \widehat{W}_t^\perp,\qquad t\in [0,T],\\
			Y_T^\kappa&=\kappa. 
            \label{KappaBSDEAlpha0}
        \end{array}\right.
    \end{align}
    Moreover, if $\kappa$ is of the form $\kappa=\kappa_b+\int_0^T \Gamma_s \ddd \widehat{W}_s^0$ for $\kappa_b\in L^\infty(\mathcal{F}_T)$,  $\Gamma \in \mathbb{H}_{\bmo}^2$, then $Z^\kappa$, $U^\kappa$ and thus also $\theta^*$ are even in $\mathbb{H}_{\bmo}^2$. 
\end{proposition}

\begin{proof}
    The existence and uniqueness of the solution to the quadratic hedging problem follow by adapting \cite[Theorem~1]{foellmer1986hedging} to our setting. In particular, Itô's representation theorem yields a unique $(Y^\kappa,Z^\kappa,U^\kappa)\in\mathbb{S}^2(\mathbb{Q})\times\mathbb{H}^2(\mathbb{Q})\times\mathbb{H}^2(\mathbb{Q})$ solving the BSDE \eqref{KappaBSDEAlpha0}, with $Y_t^\kappa=\mathbb{E}^{\mathbb{Q}}[\kappa\mid\mathcal{F}_t]$, and an adaptation of \cite[Theorem~1]{foellmer1986hedging} identifies the unique optimizer to the quadratic hedging problem \eqref{SingleAgentMeanVarianceProbAllt} as $(X^*,\theta^*)=(Y^\kappa,Z^\kappa)$.
    
    It remains only to verify that for $\kappa=\kappa_b+\int_0^T\Gamma_s\,\ddd\widehat{W}_s^0$ with $\kappa_b\in L^\infty(\mathcal{F}_T), \Gamma\in\mathbb{H}_{\bmo}^2$ the processes $Z^\kappa,U^\kappa$ belong to $\mathbb{H}_{\bmo}^2$. To this end, note that the martingale representation of $\mathbb{E}^{\mathbb{Q}}[\kappa_b\mid\mathcal{F}_\cdot]$ has integrands in $\mathbb{H}_{\bmo}^2$. Hence, by uniqueness of the martingale representation, $(Z^\kappa,U^\kappa)=(Z^{\kappa_b}+\Gamma,U^{\kappa_b})$ and thus by linearity of $\mathbb{H}_{\bmo}^2$ we obtain the desired statement.
\end{proof}

\begin{remark}
    The problem \eqref{SingleAgentMeanVarianceProbAllt} is closely related to the classical quadratic hedging problems of mean-variance hedging and risk-minimization; see \cite{schweizer2001a}. In the present martingale setting, the corresponding solutions are characterized by the same orthogonal decomposition of the claim $\kappa$, namely by its Galtchouk-Kunita-Watanabe decomposition with respect to $\widehat{W}^0$. This decomposition is equivalently represented by the BSDE \eqref{KappaBSDEAlpha0}, which characterizes the solution of \eqref{SingleAgentMeanVarianceProbAllt} in \Cref{proposition:SingleAgentMeanVarianceAllt}.
\end{remark}

Next, we turn to the analysis of \hyperref[definition:MFEmvMFG]{QH-MFG$(\xi)$}. We first establish in \Cref{lemma:Alpha0SoluMKVbsde} the well-posedness of the McKean-Vlasov BSDE characterizing the MFE, which is crucial for the proof of \Cref{theorem:wellPosedMVMFG} about existence and uniqueness of the MFE to \hyperref[definition:MFEmvMFG]{QH-MFG$(\xi)$}. Finally, \Cref{corollary:RepresentationMFEmvMFG} provides a full characterization of the MFE. 

\begin{lemma}\label{lemma:Alpha0SoluMKVbsde}
    Let \Cref{ass:AinitialSigmaFieldIntro} hold. Then there exists a unique solution $(Y,Z,U)\in \mathbb{S}^2(\mathbb{Q})\times \mathbb{H}_{\bmo}^2\times \mathbb{H}_{\bmo}^2$ to the McKean-Vlasov BSDE 
     \begin{align}
        \left\{\arraycolsep=1pt \def\arraystretch{1.2}
		\begin{array}{ll}
    		\ddd Y_t&= Z_t\ddd \widehat{W}_t^0 + U_t \ddd \widehat{W}_t^\perp,\qquad t\in [0,T],\\
			Y_T&=\xi + \rho \mathbb{E}\left[\int_0^T Z_s \ddd \widehat{W}_s^0\bigg \vert \mathcal{F}_T^0\right]. 
            \label{BSDEAlpha0MFG}
        \end{array}\right.
    \end{align}
    Moreover, it is given by
    \begin{equation*}
        (Y,Z)=\mathcal{T}^{-1}(Y^{L^2},Z^{L^2}), \, U=U^{L^2},
    \end{equation*}
    where $\mathcal{T}^{-1}$ is the mapping defined in \Cref{lemma:InverseShifting} for $\delta=0,\gamma=0$ and  $(Y^{L^2}, Z^{L^2}, U^{L^2}) \in \mathbb{S}^\infty\times \mathbb{H}_{\bmo}^2\times \mathbb{H}_{\bmo}^2$  is the solution to the BSDE \eqref{KappaBSDEAlpha0} with terminal condition $\kappa=\xi$.
\end{lemma}

\begin{proof}
    In analogy to the well-posedness proof of the McKean-Vlasov BSDE \eqref{CharBSDEOld} in \Cref{lemma:SoluMKVbsdeOld}, we first establish a bijection between solutions $(Y,Z,U)\in \mathbb{S}^2(\mathbb{Q})\times \mathbb{H}_{\bmo}^2\times \mathbb{H}_{\bmo}^2$ to the McKean-Vlasov BSDE \eqref{BSDEAlpha0MFG} and solutions $(Y^{L^2},Z^{L^2},U^{L^2})\in \mathbb{S}^2(\mathbb{Q})\times \mathbb{H}_{\bmo}^2\times \mathbb{H}_{\bmo}^2$ of the BSDE \eqref{KappaBSDEAlpha0} with terminal condition $\kappa=\xi$ via the mutually inverse mappings
    \begin{align*}
        (Y^{L^2},Z^{L^2}):=\mathcal{T}(Y,Z), \, U^{L^2}:=U \quad \text{and} \quad  (Y,Z):=\mathcal{T}^{-1}(Y^{L^2},Z^{L^2}),\, U:=U^{L^2}
    \end{align*}
    for $\mathcal{T}$ and $\mathcal{T}^{-1}$ being defined as in \Cref{lemma:InverseShifting} for $\delta=0,\gamma=0$.
   
   Since $\xi$ is bounded, we obtain by Itô's representation theorem existence and uniqueness of the solution $(Y^{L^2},Z^{L^2},U^{L^2})\in \mathbb{S}^2(\mathbb{Q})\times \mathbb{H}_{\bmo}^2\times \mathbb{H}_{\bmo}^2$ of the BSDE \eqref{KappaBSDEAlpha0} with terminal condition $\kappa=\xi$ and that $Y^{L^2}$ is even in $\mathbb{S}^\infty$. Thus, we obtain existence and uniqueness of the solution $(Y,Z,U)\in \mathbb{S}^2(\mathbb{Q})\times \mathbb{H}_{\bmo}^2\times \mathbb{H}_{\bmo}^2$ of the McKean-Vlasov BSDE \eqref{BSDEAlpha0MFG} and the desired representation.
\end{proof}

\begin{proof}[Proof of \Cref{theorem:wellPosedMVMFG}]
    By \Cref{lemma:Alpha0SoluMKVbsde} the McKean-Vlasov BSDE \eqref{BSDEAlpha0MFG} admits a solution\\ 
    $(Y,Z,U)\in \mathbb{S}^2(\mathbb{Q})\times \mathbb{H}_{\bmo}^2\times \mathbb{H}_{\bmo}^2$. Define 
    \begin{equation*}
        \widetilde{X}:=Y, \quad \widetilde{\theta}:=Z, \quad \widetilde{F}:=\mathbb{E}\left[\int_0^T \widetilde{\theta}_s \ddd \widehat{W}_s^0 \middle \vert \mathcal{F}_T^0\right].
    \end{equation*}
    Then, $(Y,Z,U)$ is also a solution of the BSDE \eqref{KappaBSDEAlpha0} with terminal condition $\kappa=\xi + \rho \widetilde{F}$. By \Cref{corollary:Alpha0FInL2AndRepr} $\kappa$ is in $L^2(\mathcal{F}_T,\mathbb{Q})$. Hence, by \Cref{proposition:SingleAgentMeanVarianceAllt} we obtain for every time $t\in [0,T]$ that \\
    \begin{equation*}
        \mathbb{E}^{\mathbb{Q}}\left[\abs{\widetilde{X}_t+\int_t^T \widetilde{\theta}_s \ddd \widehat{W}_s^0-(\xi+\rho \widetilde{F})}^2\middle \vert \mathcal{F}_t\right]=\underset{(x_t,\theta')\in L^2(\mathcal{F}_t, \mathbb{Q})\times\mathbb{H}_{\bmo}^2}{\essinf} \mathbb{E}^{\mathbb{Q}}\left[\abs{x_t+\int_t^T \theta_s' \ddd \widehat{W}_s^0-(\xi+\rho \widetilde{F})}^2\middle \vert \mathcal{F}_t\right]
    \end{equation*}
    and thus $(\widetilde{X},\widetilde{\theta},\widetilde{F})$ is an MFE to \hyperref[definition:MFEmvMFG]{QH-MFG$(\xi)$}.

    For uniqueness, let $(X,\theta,F)\in \mathbb{S}^2(\mathbb{Q})\times \mathbb{H}_{\bmo}^2\times L^0(\mathcal{F}_T^0)$ be another mean-field equilibrium to \hyperref[definition:MFEmvMFG]{QH-MFG$(\xi)$}. Then, by definition 
    \begin{align}
        F=\mathbb{E}\left[\int_0^T \theta_s \ddd \widehat{W}_s^0\middle \vert \mathcal{F}_T^0\right] \label{RepresFUniquenessMVMFG}
    \end{align}
    and
    \begin{equation*}
        \mathbb{E}^{\mathbb{Q}}\left[\abs{X_t+\int_t^T \theta_s \ddd \widehat{W}_s^0-(\xi+\rho F)}^2\middle\vert \mathcal{F}_t\right]=\underset{(x_t,\theta')\in L^2(\mathcal{F}_t, \mathbb{Q})\times\mathbb{H}_{\bmo}^2}{\essinf} \mathbb{E}^{\mathbb{Q}}\left[\abs{x_t+\int_t^T \theta_s' \ddd \widehat{W}_s^0-(\xi+\rho F)}^2\middle \vert \mathcal{F}_t\right]
    \end{equation*}
    for every time $t\in [0,T]$.  By \Cref{corollary:Alpha0FInL2AndRepr} $\kappa:=\xi+\rho F$ is in $L^2(\mathcal{F}_T, \mathbb{Q})$ and has the representation $\kappa=\xi+\int_0^T \rho \Pi^0(\theta)_s \ddd \widehat{W}_s^0$ with $\rho\Pi^0(\theta)\in \mathbb{H}_{\bmo}^2$. Hence, by \Cref{proposition:SingleAgentMeanVarianceAllt} there exists a unique solution $(Y^{\xi+\rho F},Z^{\xi+\rho F},U^{\xi+\rho F})\in \mathbb{S}^2(\mathbb{Q})\times \mathbb{H}_{\bmo}^2\times \mathbb{H}_{\bmo}^2$  of the BSDE \eqref{KappaBSDEAlpha0} with $\kappa=\xi + \rho F$ and we have the identities $X=Y^{\xi+\rho F}$ and $\theta=Z^{\xi+\rho F}$. Together with the identity \eqref{RepresFUniquenessMVMFG} of $F$ this implies that $(Y^{\xi+\rho F},Z^{\xi+\rho F},U^{\xi+\rho F})$ is a solution of the McKean-Vlasov BSDE \eqref{BSDEAlpha0MFG}. But \Cref{lemma:Alpha0SoluMKVbsde} tells us that this equation has at most one solution. Therefore the MFE is unique.
\end{proof}

\begin{corollary}\label{corollary:RepresentationMFEmvMFG}
    Let \Cref{ass:AinitialSigmaFieldIntro} hold and let $(Y^{L^2}, Z^{L^2},U^{L^2})\in \mathbb{S}^\infty\times \mathbb{H}_{\bmo}^2\times \mathbb{H}_{\bmo}^2$ be the unique solution of the BSDE \eqref{KappaBSDEAlpha0} with terminal condition $\kappa=\xi$. Then the unique MFE $(\widetilde{X}^{L^2},\widetilde{\theta}^{L^2}, \widetilde{F}^{L^2})\in \mathbb{S}^2(\mathbb{Q})\times \mathbb{H}_{\bmo}^2\times L^0(\mathcal{F}_T^0)$ to  \hyperref[definition:MFEmvMFG]{QH-MFG$(\xi)$} is given by $(\widetilde{X}^{L^2},\widetilde{\theta}^{L^2})=(Y,Z)$ and $\widetilde{F}^{L^2}=\mathbb{E}[\int_0^T \widetilde{\theta}_s^{L^2} \ddd \widehat{W}_s^0 \vert \mathcal{F}_T^0]$, where $(Y,Z,U)\in \mathbb{S}^2(\mathbb{Q})\times \mathbb{H}_{\bmo}^2\times \mathbb{H}_{\bmo}^2$ is the unique solution of the McKean-Vlasov BSDE \eqref{BSDEAlpha0MFG}, or equivalently, by
    \begin{align}
        (\widetilde{X}^{L^2},
        \widetilde{\theta}^{L^2})
        &=\mathcal{T}^{-1}(Y^{L^2},Z^{L^2})
        =\left(
         Y^{L^2} + \int_0^\cdot \frac{\rho}{1-\mathbb{E}[\rho]} \Pi^0(Z^{L^2})_s \ddd \widehat{W}_s^0,\  Z^{L^2} +  \frac{\rho}{1-\mathbb{E}[\rho]} \Pi^0\left(Z^{L^2}\right)\right)\label{ReprMFEL2HedgingMFG}
    \end{align}
    where $\mathcal{T}^{-1}$ is the mapping from \Cref{lemma:InverseShifting} for $\delta=0,\gamma=0$. Moreover, $(Y^{L^2}, Z^{L^2})$ is the unique solution of the single-agent quadratic hedging problem \eqref{SingleAgentMeanVarianceProbAllt} with terminal liability $\kappa=\xi$.
\end{corollary}

\begin{proof}
    Since $\xi$ is bounded,  \Cref{proposition:SingleAgentMeanVarianceAllt} gives a unique solution $(Y^{L^2}, Z^{L^2},U^{L^2})\in \mathbb{S}^2(\mathbb{Q})\times \mathbb{H}_{\bmo}^2\times \mathbb{H}_{\bmo}^2$ of the BSDE \eqref{KappaBSDEAlpha0} with $\kappa=\xi$ and $Y^{L^2}$ is even in $\mathbb{S}^\infty$. Moreover, by \Cref{proposition:SingleAgentMeanVarianceAllt} the unique solution to the single-agent quadratic hedging problem \eqref{SingleAgentMeanVarianceProbAllt} with terminal liability $\kappa=\xi$ is given by $(Y^{L^2}, Z^{L^2})$.

    Next we prove the representation \eqref{ReprMFEL2HedgingMFG} of the MFE. To this end, let $(\widetilde{X}^{L^2},\widetilde{\theta}^{L^2}, \widetilde{F}^{L^2})$ denote the unique MFE of \hyperref[definition:MFEmvMFG]{QH-MFG$(\xi)$}. First, the representation 
    \begin{equation*}
        (\widetilde{X}^{L^2},\widetilde{\theta}^{L^2})=(Y,Z), \quad \widetilde{F}^{L^2}=\mathbb{E}\left[\int_0^T \widetilde{\theta}_s^{L^2} \ddd \widehat{W}_s^0 \middle \vert \mathcal{F}_T^0\right] 
    \end{equation*}
    where $(Y,Z,U)\in \mathbb{S}^2(\mathbb{Q})\times \mathbb{H}_{\bmo}^2\times \mathbb{H}_{\bmo}^2$ is the unique solution of the McKean-Vlasov BSDE \eqref{BSDEAlpha0MFG} directly follows from the proof of  \Cref{theorem:wellPosedMVMFG}. By the explicit construction of the solution of the McKean-Vlasov BSDE \eqref{BSDEAlpha0MFG} in \Cref{lemma:Alpha0SoluMKVbsde} we thus obtain the desired statement. 
\end{proof}

\section{Asymptotic Analysis and Limiting Mean-Field Games}\label{sec:asymptoticAnalysis}

In this section we prove \Cref{theorem:SuperConvergenceIntro,theorem:L2QConvergence} about the convergence of the relevant mean-field quantities of  \hyperref[definition:ExpMFG]{ExpMFG$(\xi,\alpha)$} to those of \hyperref[definition:MFESuperhedgingMFG]{SuperMFG$(\xi)$} and \hyperref[definition:MFEmvMFG]{QH-MFG$(\xi)$} for risk aversion $\alpha\rightarrow \infty$ and $\alpha\rightarrow 0$. To this end, we first establish in \Cref{subsec:ConvBSDEs} convergence results for the BSDE \eqref{DiffBSDEunderQAsDifferential} as $\alpha\rightarrow \infty$ and $\alpha\rightarrow 0$. In \Cref{subsec:convergenceExpMFG}, we then show that the compensating capital process and optimal strategy adjustment for \hyperref[definition:ExpMFG]{ExpMFG$(\xi,\alpha)$} are obtained by applying the mapping $\mathcal{T}^{-1}$ from \Cref{lemma:InverseShifting} with $\delta=0$ and $\gamma=0$ to the solution of the BSDE \eqref{DiffBSDEunderQAsDifferential}. Together with the characterizations of the MFE to \hyperref[definition:MFESuperhedgingMFG]{SuperMFG$(\xi)$} and \hyperref[definition:MFEmvMFG]{QH-MFG$(\xi)$} from \Cref{proposition:ReprMFESuperMFG} and \Cref{corollary:RepresentationMFEmvMFG} this shows that the same mapping, applied to the respective associated BSDEs, yields the relevant mean-field quantities of all three games. Based on this, we then lift in \Cref{subsec:convergenceExpMFG} the convergence results of the BSDEs from \Cref{subsec:ConvBSDEs} to the convergence results \Cref{theorem:SuperConvergenceIntro,theorem:L2QConvergence} of the relevant mean-field quantities.

\subsection{Quadratic BSDEs of Type \eqref{DiffBSDEunderQAsDifferential}}\label{subsec:ConvBSDEs}

In this section we will study the convergence of the BSDE 
\begin{align}
        \begin{cases}
            \ddd Y_t^{\alpha}&= -\frac{\alpha}{2}\abs{U_t^{\alpha}}^2 \ddd t + Z_t^{\alpha} \ddd \widehat{W}_t^0+ U_t^{\alpha} \ddd \widehat{W}_t^\perp, \quad t\in [0,T], \\
        Y_T^{\alpha}&=\xi
        \end{cases}\label{DiffBSDEunderQAsDifferential}
\end{align}
as $\alpha\rightarrow\infty$ and $\alpha \rightarrow 0$. 

The following 
\Cref{proposition:BSDEEqualMinimalSupersoluPlusExAndUniqueness} establishes the well-posedness of the BSDE \eqref{DiffBSDEunderQAsDifferential} and provides important bounds that are used in the subsequent convergence results.

\begin{proposition}\label{proposition:BSDEEqualMinimalSupersoluPlusExAndUniqueness} 
    Let $\xi$ be in $L^\infty(\mathcal{F}_T)$ and let $\alpha>0$ be deterministic. Then the BSDE \eqref{DiffBSDEunderQAsDifferential} has a unique solution $(Y^{\alpha},Z^{\alpha},U^{\alpha})\in \mathbb{S}\times \mathbb{H}_{\bmo}^2\times \mathbb{H}_{\bmo}^2$ and $Y^\alpha$ is even in $\mathbb{S}^\infty$. Moreover, we have
    \begin{equation}
        \norm{Y^{\alpha}}_{\mathbb{S}^\infty} \le \norm{\xi}_{L^\infty} 
    \label{uniformYnInftyBound}
    \end{equation}
    and there is some constant $C$, such that for all deterministic $\alpha>0$
    \begin{align}
        &\norm{Z^{\alpha}}_{\mathbb{H}_\bmo^2(\mathbb{Q})}^2\le C \quad \text{and} \label{ZnBound}\\
        &\norm{U^{\alpha}}_{\mathbb{H}_\bmo^2(\mathbb{Q})}^2\le C \min\left\{\frac{1}{\alpha}, 1\right\}. \label{UnBound}
    \end{align}
\end{proposition}

\begin{proof}
    Let $\alpha>0$ be deterministic. We first prove existence and the required bounds, and then turn to uniqueness. Since $\xi$ is bounded and $T<\infty$ we obtain for $\alpha>0$ by \cite[Theorem~2.3.(i)\& Corollary~2.2]{kobylanski2000backward} that there is a solution $(Y^{\alpha},Z^{\alpha},U^{\alpha})\in\mathbb{S}^\infty(\mathbb{Q})\times \mathbb{H}^2(\mathbb{Q})\times \mathbb{H}^2(\mathbb{Q})$ of the BSDE \eqref{DiffBSDEunderQAsDifferential} with bound \eqref{uniformYnInftyBound}. By \cite[Lemma~9]{mania2005dynamic} and recalling the BMO-identity \eqref{H2BMOEqualBMO2Mu}, we obtain moreover the bounds \eqref{ZnBound} and \eqref{UnBound}. Hence, in particular, $(Y^{\alpha},Z^{\alpha},U^{\alpha})\in\mathbb{S}^\infty(\mathbb{Q})\times \mathbb{H}_{\bmo}^2(\mathbb{Q})\times \mathbb{H}_{\bmo}^2(\mathbb{Q})$. 

    Next, we prove the uniqueness. To this end, fix $\alpha>0$ and write $(Y,Z,U):=(Y^\alpha,Z^\alpha,U^\alpha)$. Let  $(Y',Z',U')\in \mathbb{S}\times \mathbb{H}_{\bmo}^2(\R^{d^0})\times \mathbb{H}_{\bmo}^2(\R^{d^\perp})$ be a further solution to the BSDE \eqref{DiffBSDEunderQAsDifferential}. Then we define $\Delta Y:=Y - Y', \Delta Z:=Z-Z', \Delta U:= U-U'$.  Since $U$ and $U'$ are in $\mathbb{H}_{\bmo}^2$ we obtain by the linearity of $\mathbb{H}_{\bmo}^2$, that $\frac{\alpha}{2}(U+U')$ is in $\mathbb{H}_{\bmo}^2$. Thus, by \Cref{proposition:ChangeOfMeasureMuNu}, 
    \begin{align*}
        \frac{\ddd \mathbb{Q}'}{\ddd \mathbb{Q}}:=\mathcal{E}\left(\frac{\alpha}{2}\int_0^\cdot \left(U_s+ U_s'\right)\ddd \widehat{W}_s^\perp \right)_T
    \end{align*}
    defines an equivalent martingale measure $\mathbb{Q}'$ with independent $\mathbb{Q}'$-Brownian motions $\widehat{W}^0$ (defined as in \eqref{DefWHat}) and $\widehat{W}^{\perp,'}:=\widehat{W}^{\perp}-\int_0^\cdot \frac{\alpha}{2}\left(U_s+ U_s'\right)\ddd s$. Hence, by the representation of the BSDE \eqref{DiffBSDEunderQAsDifferential}
    \begin{align}
        \Delta Y_t&=\int_t^T \frac{\alpha}{2}\left(\abs{U_s}^2- \abs{U_s'}^2\right)\ddd s -\int_t^T \Delta Z_s \ddd \widehat{W}_s^0 - \int_t^T \Delta U_s \ddd \widehat{W}_s^\perp\notag\\
        &=\int_t^T \frac{\alpha}{2}\Delta U_s\left(U_s+U_s'\right)\ddd s -\int_t^T \Delta Z_s \ddd \widehat{W}_s^0 - \int_t^T \Delta U_s \ddd \widehat{W}_s^\perp\notag\\
        &=-\int_t^T \Delta Z_s \ddd \widehat{W}_s^0-\int_t^T \Delta U_s \ddd \widehat{W}_s^{\perp,'}.\label{DeltaYAlphaBSDE}
    \end{align}
    Since by \hyperref[item:HBMOmuEqHBMOnu3]{\Cref*{proposition:ChangeOfMeasureMuNu}.3}, $\Delta Z$ and $\Delta U$ are in $\mathbb{H}_{\bmo}^2(\mathbb{Q}')$, it follows by taking $\mathcal{F}_t$-conditional expectations w.r.t. the measure ${\mathbb{Q}'}$  in \eqref{DeltaYAlphaBSDE} and using that $\Delta Y$ is càdlàg that $\Delta Y \equiv 0$ almost surely and thus by again using \eqref{DeltaYAlphaBSDE} we conclude $(Y,Z,U)=(Y',Z',U')$ in $\mathbb{S}\times \mathbb{H}_{\bmo}^2\times \mathbb{H}_{\bmo}^2$.
\end{proof}

In the following part, we establish existence and uniqueness of the minimal supersolution of the  \hyperref[definition:minimalBSDEgXi]{BSDE$(g,\xi)$} and identify it as the limit of quadratic BSDEs of the form \eqref{DiffBSDEunderQAsDifferential} under the measure $\mathbb{Q}$ (see \Cref{prop:penalization}) when letting $\alpha\rightarrow \infty$. In \Cref{corollary:singleConvergenceBSDEunderP}, we then derive the corresponding convergence results under the measure $\mathbb{P}$. In \Cref{prop:penalizationAlpha0} we treat the opposite limit $\alpha\rightarrow 0$, where the solution of the BSDE of type \eqref{DiffBSDEunderQAsDifferential} converges to the solution of the zero-generator BSDE \eqref{KappaBSDEAlpha0} with terminal condition $\kappa=\xi$. These results will be used in \Cref{subsec:convergenceExpMFG} to establish the convergence of the exponential MFG to the superhedging MFG and quadratic hedging MFG. We begin with the limit $\alpha\rightarrow \infty$.

While the results of Drapeau et al. \cite{drapeau2013minimal} establish well-posedness of minimal supersolutions in a general framework, and show that the $Y$-component arises as a limit of minimal supersolutions, the $Z$-component is constructed through compactness arguments and convex combinations, rather than obtained as the limit of the original sequence of supersolutions. Our proof of strategy convergence in \Cref{theorem:SuperConvergenceIntro}.(i), however, relies on the convergence of the $Z$-components along the original sequence of BSDE solutions to the $Z$-component of the minimal supersolution.

Peng's approach \cite{peng1999monotonic}, by contrast, yields convergence of all components of the solutions of a sequence of BSDEs, under stronger assumptions (see \cite[Theorem~2.4]{peng1999monotonic}). Moreover, \cite[Theorem~4.2]{peng1999monotonic} identifies the limit as the minimal supersolution of the limiting BSDE under global Lipschitz assumptions. This result is not directly applicable in our setting, since our approximating BSDEs are quadratic.

A closely related limit for these BSDEs is studied by Mania and Schweizer \cite[Theorem~19]{mania2005dynamic} in a general semimartingale setting. They also establish convergence of the individual components of BSDE solutions. While their result could in principle be adapted to our framework, the two settings differ substantially in the characterization of the limit. In our setting, the relevant limit object is a minimal supersolution of a BSDE, in line with our characterization of MFE, whereas in \cite{mania2005dynamic} the limit is described through the optional decomposition of the superreplication price. We therefore give a direct proof adapted to our setting, combining ideas from \cite[Theorem~4.2]{peng1999monotonic} and \cite[Theorem~19]{mania2005dynamic}. The proof of uniqueness of the minimal supersolution is based on ideas of the proof of \cite[Lemma~3.2]{drapeau2013minimal}.

To this end, we first establish a comparison result between solutions of the quadratic BSDE \eqref{DiffBSDEunderQAsDifferential} and supersolutions of \hyperref[definition:minimalBSDEgXi]{BSDE$(g,\xi)$}, which will be crucial for identifying the limit of the approximating solutions of BSDEs as the minimal supersolution of the \hyperref[definition:minimalBSDEgXi]{BSDE$(g,\xi)$} in the proof of \Cref{prop:penalization}.

\begin{lemma}[Comparison between solutions and supersolutions]\label{lemma:ComparSoluMinimalSupersolu}
    Let $\xi\in L^\infty(\mathcal{F}_T)$ and $\alpha>0$ deterministic. Then we have for the solution $(Y^{\alpha},Z^{\alpha},U^{\alpha})\in \mathbb{S}^\infty(\mathbb{Q})\times \mathbb{H}_{\bmo}^2(\mathbb{Q},\R^{d^0})\times \mathbb{H}_{\bmo}^2(\mathbb{Q}, \R^{d^\perp})$ of the BSDE \eqref{DiffBSDEunderQAsDifferential} and for any supersolution $(Y,Z,U)\in \mathbb{S}\times \mathbb{H}_{\bmo}^2\times \mathbb{H}_{\bmo}^2$ of the \hyperref[definition:minimalBSDEgXi]{BSDE$(g,\xi)$} for every $t\in [0,T]$ (almost surely)
    \begin{equation*}
        Y_t^\alpha\le Y_t.
    \end{equation*}
\end{lemma}

\begin{proof}
    Let $(Y,Z,U)\in \mathbb{S}\times \mathbb{H}_{\bmo}^2\times \mathbb{H}_{\bmo}^2$ be a supersolution of the \hyperref[definition:minimalBSDEgXi]{BSDE$(g,\xi)$}. Since $g(U)$ is finite only when $U=0$, we must have $U=0$ in $\mathbb{H}_\bmo^2$. Therefore $(Y,Z,0)$ is a supersolution of the BSDE \eqref{DiffBSDEunderQAsDifferential}, i.e. of \hyperref[definition:minimalBSDEgXi]{BSDE$(g_\alpha,\xi)$} with $g_\alpha(u):=\frac{\alpha}{2}\tabs{u}^2$. Let w.l.o.g. $Y_T=\xi$ and $A$ be its corresponding adapted increasing process (cf.\ \Cref{definition:minimalBSDEgXi},  \Cref{DefSupersoluByProcessK}). Define $\Delta Y:= Y^\alpha-Y$, $\Delta Z:= Z^\alpha-Z$ and $\Delta U:= U^\alpha-U$. Analogously to the proof of uniqueness in \Cref{proposition:BSDEEqualMinimalSupersoluPlusExAndUniqueness}, we first note that since $U$, $U^\alpha$ are in $\mathbb{H}_{\bmo}^2(\mathbb{Q})$, we obtain by  \Cref{proposition:ChangeOfMeasureMuNu} that
    \begin{align}
         \frac{\ddd \mathbb{Q}'}{\ddd \mathbb{Q}}:=\mathcal{E}\left(\frac{\alpha}{2}\int_0^\cdot \left(U_s^\alpha+ U_s\right)\ddd \widehat{W}_s^\perp \right)_T=\mathcal{E}\left(\frac{\alpha}{2}\int_0^\cdot U_s^\alpha\ddd \widehat{W}_s^\perp \right)_T
    \end{align}
    defines an equivalent martingale measure $\mathbb{Q}'$ with independent $\mathbb{Q}'$-Brownian motions $\widehat{W}^0$ and $\widehat{W}^{\perp,'}:=\widehat{W}^{\perp}-\int_0^\cdot \frac{\alpha}{2}\left(U_s^\alpha+ U_s\right)\ddd s=\widehat{W}^{\perp}-\int_0^\cdot \frac{\alpha}{2} U_s^\alpha\ddd s$. We thus obtain by the representation of the BSDE \eqref{DiffBSDEunderQAsDifferential} and the representation of the supersolution of \hyperref[definition:minimalBSDEgXi]{BSDE$(g,\xi)$} 
    \begin{align*}
        \Delta Y_t&=\int_t^T \frac{\alpha}{2}\left(\abs{U_s^\alpha}^2- \abs{U_s}^2\right)\ddd s -\int_t^T \Delta Z_s \ddd \widehat{W}_s^0 - \int_t^T \Delta U_s \ddd \widehat{W}_s^\perp-(A_T-A_t)\\
        &=-\int_t^T \Delta Z_s \ddd \widehat{W}_s^0-\int_t^T \Delta U_s \ddd \widehat{W}_s^{\perp,'}-(A_T-A_t).
    \end{align*}
    Hence, 
    \begin{equation}
        \Delta Y_t+(A_T-A_t)
        =-\int_t^T \Delta Z_s \ddd \widehat{W}_s^0-\int_t^T \Delta U_s \ddd \widehat{W}_s^{\perp,'}. \label{DeltaYA}
    \end{equation}
    Define $B:=\{\Delta Y_t > 0\}$, since $A$ is increasing $ \Indi_{B}\left(\Delta Y_t+(A_T-A_t)\right)\ge 0$, so its expectation is well-defined (possibly taking the value $+\infty$). Since, moreover $\Delta Z, \Delta U$ are in $\mathbb{H}_{\bmo}^2$ the stochastic integrals in \eqref{DeltaYA} are true $\mathbb{Q}'$-martingale increments and we obtain 
    \begin{align*}
        \mathbb{E}^{\mathbb{Q}'}\left[\Indi_{B}\left(\Delta Y_t+(A_T-A_t)\right)\right]
        =\mathbb{E}^{\mathbb{Q}'}\left[\Indi_{B}\left(-\int_t^T \Delta Z_s \ddd \widehat{W}_s^0-\int_t^T \Delta U_s \ddd \widehat{W}_s^{\perp,'}\right)\right]=0.
    \end{align*}
    Therefore, $\mathbb{Q}'(B)=0$ and thus the desired statement holds.
\end{proof}

\begin{proposition}\label{prop:penalization}
    Let $\xi\in L^\infty(\mathcal{F}_T)$. Then there is a unique minimal supersolution $(Y,Z,U)\in \mathbb{S}\times \mathbb{H}_{\bmo}^2\times \mathbb{H}_{\bmo}^2$ of the \hyperref[definition:minimalBSDEgXi]{BSDE$(g,\xi)$}. Moreover, $Y$ is in $\mathbb{S}^\infty$ with $\tnorm{Y}_{\mathbb{S}^\infty}\le \tnorm{\xi}_{L^\infty}$, and $U=0$ in $\mathbb{H}_\bmo^2$. Let $(\alpha_n)_{n\ge1}$ be an increasing sequence of strictly positive real numbers. For each $n$, let $(Y^n,Z^n,U^n)\in \mathbb{S}^\infty \times \mathbb{H}_{\bmo}^2(\mathbb{Q},\R^{d^0})\times \mathbb{H}_{\bmo}^2(\mathbb{Q}, \R^{d^\perp})$ be the unique solution of the BSDE \eqref{DiffBSDEunderQAsDifferential} with  $\alpha=\alpha_n$. Set
    \begin{equation*}
        A_t^n:=\frac{\alpha_n}{2}\int_0^t \abs{U_s^n}^2 \ddd s.
    \end{equation*}
    Then, as $\alpha_n\uparrow \infty$, the following convergence statements hold:
    \begin{enumerate}
        \item[(i)]For every stopping time $\tau\le T$, $Y_\tau^n\longrightarrow Y_\tau$ $\mathbb{Q}$-a.s. and in $L^p(\mathbb{Q})$, for all $ p\in(0,\infty)$.
        \item [(ii)] $Z^n\longrightarrow Z$ in $L^p(\mathbb{Q}\otimes dt)$ for all $ p\in(0,2)$ and weakly in $L^2(\mathbb{Q}\otimes dt)$.
        \item[(iii)] The stochastic integrals converge:
            \begin{equation*}
                \int_0^\tau Z_s^n \ddd \widehat{W}_s^0
                \longrightarrow
                \int_0^\tau Z_s \ddd \widehat{W}_s^0
                \quad\text{weakly in }L^p(\mathbb{Q}),\qquad p\in[1,\infty).
            \end{equation*}
        \item[(iv)] $U^n\longrightarrow 0$ in $\mathbb{H}_{\bmo}^2(\mathbb{Q})$.
        \item[(v)] For every stopping time $\tau \le T$, $A_\tau^n\longrightarrow A_\tau$ weakly in $L^p(\mathbb{Q})$, for all $ p\in[1,\infty)$, where $A$ with $A_0=0$ is the unique adapted increasing process in the decomposition
            \begin{equation}
                Y_t = \xi + A_T - A_t - \int_t^T Z_s \ddd \widehat{W}_s^0.
            \label{eq:Doob-meyer-supersolu}
            \end{equation}
    \end{enumerate}
\end{proposition}

\begin{proof}
    For each $\alpha>0$, define the function
    \begin{equation*}
        g_\alpha(u):=\frac{\alpha}{2}\abs{u}^2.
    \end{equation*}
    By \Cref{proposition:BSDEEqualMinimalSupersoluPlusExAndUniqueness}, the quadratic BSDE \eqref{DiffBSDEunderQAsDifferential} with $\alpha=\alpha_n$ admits a unique solution $(Y^n,Z^n,U^n)\in\mathbb{S}^\infty\times \mathbb{H}_{\bmo}^2(\mathbb{Q},\R^{d^0}) \times \mathbb{H}_{\bmo}^2(\mathbb{Q},\R^{d^\perp})$. Moreover, by \Cref{proposition:BSDEEqualMinimalSupersoluPlusExAndUniqueness} it holds
    \begin{equation*}
        \norm{U^n}_{\mathbb{H}_{\bmo}^2(\mathbb{Q})}\le \frac{C}{\sqrt{\alpha_n}}\longrightarrow 0,
    \end{equation*}
    which proves (iv).

    Since $g_{\alpha_n}\le g_{\alpha_{n+1}}$, the  comparison theorem for quadratic BSDEs (see \cite[Theorem~5]{briand2008quadratic}) yields, for every $n\in \N$, $\mathbb{Q}$-almost surely for every $t\in [0,T]$
    \begin{equation}
        Y_t^n\le Y_t^{n+1}.
    \label{YnLeYnP1}
    \end{equation}
    Since $\N$ is countable, the above inequality  \eqref{YnLeYnP1} holds $\mathbb{Q}$ almost surely for every  $n\in \N$ and $t\in [0,T]$. By \Cref{proposition:BSDEEqualMinimalSupersoluPlusExAndUniqueness} the sequence $(Y^n)$ is bounded in $\mathbb{S}^\infty$ by $\tnorm{\xi}_{L^\infty}$, hence the limit
    \begin{equation}
        Y_t:=\lim_{n\to\infty}Y_t^n \label{YYn}
    \end{equation}
    is well-defined $\mathbb{Q}$-almost surely for every $t\in [0,T]$ and satisfies 
    \begin{equation}
        \sup_{t\in [0,T]} \tabs{Y_t}\le \tnorm{\xi}_{L^\infty} \quad \mathbb{Q}\text{-almost surely.} \label{BdY}
    \end{equation}
    Since moreover, the $Y^n$ are uniformly bounded and using the uniform $\mathbb{H}_{\bmo}^2$ bound \eqref{UnBound} of $U^n$ and that the $\mathbb{H}_{\bmo}^2$-norms w.r.t.\ $\mathbb{P}$ and $\mathbb{Q}$ are equivalent by \Cref{proposition:ChangeOfMeasureMuNu}, it follows by \cite[Theorem~2.4]{peng1999monotonic}, applied with $g=0$ that there are $\mathbb{Q}\otimes dt$-square-integrable progressively measurable processes $Z$ and $U$, as well as an adapted càdlàg increasing process $A$ with $A_0=0$ and $\mathbb{E}^{\mathbb{Q}}[A_T^2]<\infty$, such that $(A,Y,Z,U)$ satisfies 
    \begin{equation}
        Y_t = \xi + A_T - A_t - \int_t^T Z_s \ddd \widehat{W}_s^0 - \int_t^T U_s \ddd \widehat{W}_s^\perp, \quad t\in [0,T]
    \label{eq:Doob-meyer-supersoluWithU}
    \end{equation}
    and the processes $A,(Z,U)$ are such that $(Z,U)$ is the weak (resp. strong) limit of $(Z^n,U^n)_{n\ge1}$ in $L^2(\mathbb{Q}\otimes dt)$ (resp. in $L^p(\mathbb{Q}\otimes dt)$ for $p\in(0,2)$) and for each $t$, $A_t$ is the weak limit of $(A_t^n)_{n\ge1}$ in $L^2(\mathbb{Q})$. Moreover, by the proof of \cite[Theorem~2.4]{peng1999monotonic} via the argument following Eq.(2.6) in the proof of \cite[Theorem~2.1]{peng1999monotonic}, $Y$ itself is càdlàg (there is not just a càdlàg modification). Together with the bound \eqref{BdY}, it follows that $Y$ is in $\mathbb{S}^\infty$. Using the uniform boundedness of $(Z^n)_{n\in \N}$ in $\mathbb{H}_{\bmo}^2$ from \Cref{proposition:BSDEEqualMinimalSupersoluPlusExAndUniqueness} as well as Fatou's Lemma, we conclude $Z\in \mathbb{H}_{\bmo}^2$. Since $U^n\to0$ in $\mathbb{H}_{\bmo}^2(\mathbb{Q})$, the limiting $U$-component is $0$. 
    Thus $(Y,Z,0)\in\mathbb{S}^\infty\times \mathbb{H}_{\bmo}^2\times \mathbb{H}_{\bmo}^2$ is a supersolution of the limiting \hyperref[definition:minimalBSDEgXi]{BSDE$(g,\xi)$} (because $g(0)=0$) and \Cref{eq:Doob-meyer-supersoluWithU} reduces to \Cref{eq:Doob-meyer-supersolu}. 

    It remains to prove minimality. Let $(\bar{Y},\bar{Z},\bar{U})\in \mathbb{S}\times \mathbb{H}_{\bmo}^2\times \mathbb{H}_{\bmo}^2$ be any supersolution of the limiting \hyperref[definition:minimalBSDEgXi]{BSDE$(g,\xi)$}. By comparison (\Cref{lemma:ComparSoluMinimalSupersolu}) with the solution $(Y^n,Z^n,U^n)$ of the penalized BSDE, we have $Y_t^n\le \bar{Y}_t$ for every $0\le t\le T$. By almost sure convergence, letting $n\to\infty$ yields $Y_t\le \bar{Y}_t$, for every $0\le t\le T$. Thus, $(Y,Z,0)$ is minimal.

    Before showing uniqueness, we show the remaining convergences. Let $\mathcal{\tau}\le T$ be a stopping time. By the construction of $Y$ in  \eqref{YYn},  $Y_t^n\rightarrow Y_t$ $\mathbb{Q}$-almost surely for all $t\in [0,T]$. Hence,  $Y_\tau^n \rightarrow Y_\tau$ $\mathbb{Q}$-almost surely. As the $Y^n$ are uniformly bounded in $\mathbb{S}^\infty$, dominated convergence yields  $Y^n_\tau\rightarrow Y_\tau$ in $L^p(\mathbb{Q})$ for every $p>0$. 

    Now, building on the previous analysis, the convergences (iii) and (v) can be shown along the lines of the proof of \cite[Theorem~19]{mania2005dynamic} with $C(B;\alpha_n):=Y^n, C^*(B):=Y, \mathcal{Q}^E:=\mathbb{Q}, L^0(\alpha_n):=\int_0^\cdot U_s^n \ddd \widehat{W}_s^\perp$, $\psi^{(n)}:=Z^n$, $\psi^*:=Z$, $S:=\widehat{W}^0$, $K^*:=A$.

    Finally, we prove uniqueness. To this end, suppose there is another minimal supersolution $(Y',Z',U')\in \mathbb{S}\times \mathbb{H}_\bmo^2 \times \mathbb{H}_\bmo^2$ to the \hyperref[definition:minimalBSDEgXi]{BSDE$(g,\xi)$}. Again $U'=0$ $\mathbb{Q}\otimes dt$-almost everywhere and because by minimality $Y_t'\le Y_t$ and $Y_t\le Y_t'$ for all $t\in [0,T]$, and as $Y$ and $Y'$ are càdlàg, $Y'=Y$. Since $Y$ is in $\mathbb{S}^\infty$, $Y$ and $Y'$ are in particular in class $D(\mathbb{Q})$.  
    Comparing the two decompositions
    \begin{equation*}
        Y_t = \xi + A_T - A_t - \int_t^T Z_s \ddd \widehat{W}_s^0 \quad \text{and} \quad  
        Y_t = \xi + A'_T - A'_t - \int_t^T Z'_s \ddd \widehat{W}_s^0,
    \end{equation*}
    and using that every $\mathbb{F}$-martingale is continuous, and thus optional processes are also predictable \cite[Corollary~IV.5.7]{revuz2005continuous} and thus $A$ and $A'$ are  predictable increasing processes starting at $0$, the uniqueness of the Doob-Meyer decomposition \cite[Theorem~III.3.11]{protter2003stochastic} and the martingale representation property imply $Z=Z'$ up to $\mathbb{Q}\otimes dt$-null sets, and $A=A'$ up to indistinguishability. Hence the minimal supersolution is unique.
\end{proof}

\begin{corollary}\label{corollary:singleConvergenceBSDEunderP}
    For the same processes and assumptions as in \Cref{prop:penalization} we obtain also the following modes of convergences under the measure $\mathbb{P}$ instead of $\mathbb{Q}$.
    \begin{enumerate}
    \item[(i)] For every stopping time $\tau\le T$,
        $Y_\tau^n\longrightarrow Y_\tau$ $\mathbb{P}$-almost surely and in $L^p(\mathbb{P})$, for all $ p\in(0,\infty)$.
    \item [(ii)] $Z^n\longrightarrow Z$ in $L^p(\mathbb{P}\otimes dt)$ for all $ p\in(0,2)$.
    \item[(iii)] The stochastic integrals converge:
        \begin{equation*}
            \int_0^\tau Z_s^n \ddd \widehat{W}_s^0
            \longrightarrow
            \int_0^\tau Z_s \ddd \widehat{W}_s^0
            \quad\text{weakly in }L^p(\mathbb{P}),\qquad p\in[1,\infty).
        \end{equation*}
    \item[(iv)] $U^n\longrightarrow 0$ in $\mathbb{H}_{\bmo}^2(\mathbb{P})$.
    \item[(v)] For every stopping time $\tau \le T$, 
    $A_\tau^n\longrightarrow A_\tau$
    weakly in $L^p(\mathbb{P})$, for all $ p\in[1,\infty)$.
\end{enumerate}
\end{corollary}

\begin{proof}
    Let $\tau\le T$ be a stopping time. From \Cref{prop:penalization}.(i) we obtain  $Y_\tau^n\longrightarrow Y_\tau$ $\mathbb{Q}$-a.s. Since $Y^n$ is uniformly bounded by \Cref{proposition:BSDEEqualMinimalSupersoluPlusExAndUniqueness}, we thus obtain by Vitali (i). From \Cref{prop:penalization}.(ii) we obtain $Z^n\rightarrow Z$ in measure w.r.t. the measure $\mathbb{P}\otimes dt$. Using the uniform boundedness of $(Z^n)_{n\in \N}$ in $\mathbb{H}_{\bmo}^2$ from \Cref{proposition:BSDEEqualMinimalSupersoluPlusExAndUniqueness} as well as the equivalence of the norms $\tnorm{\cdot}_{\mathbb{H}_{\bmo}^2(\mathbb{P})}$ and $\tnorm{\cdot}_{\mathbb{H}_{\bmo}^2(\mathbb{Q})}$ by \hyperref[item:HBMOmuEqHBMOnu3]{\Cref*{proposition:ChangeOfMeasureMuNu}.3}, we obtain by Vitali (ii).  The statement (iv) follows from \Cref{prop:penalization}.(iv) and again by the equivalence of the norms $\tnorm{\cdot}_{\mathbb{H}_{\bmo}^2(\mathbb{P})}$ and $\tnorm{\cdot}_{\mathbb{H}_{\bmo}^2(\mathbb{Q})}$. Statements (iii) and (v) follow from \Cref{prop:penalization}.(iii) and (v) as well as \Cref{lemma:weakinP1EquivWeakinP2ForAllp}.
\end{proof}

\begin{remark}\label{remark:AasConsumptionProcess}
    Recall that the process $A$ appearing in \Cref{corollary:singleConvergenceBSDEunderP}.(v) is the unique adapted increasing càdlàg process with $A_0=0$ in the decomposition \eqref{eq:Doob-meyer-supersolu}. In particular,
    \begin{align*}
         A=Y_0+\int_0^\cdot Z_s \ddd \widehat{W}_s^0-Y.
    \end{align*}
    This representation will be used later in the proof of \Cref{proposition:ConsumptionConvergence} to identify the limit in \Cref{corollary:singleConvergenceBSDEunderP}.(v) with the consumption process of the superhedging problem.
\end{remark}

We next turn to the case $\alpha\rightarrow 0$. The following proposition establishes convergence of the solution of the quadratic BSDE of type \eqref{DiffBSDEunderQAsDifferential} to the solution of the zero-generator BSDE \eqref{KappaBSDEAlpha0} with terminal condition $\kappa=\xi$.

\begin{proposition}\label{prop:penalizationAlpha0}
    Let $\xi\in L^\infty(\mathcal{F}_T)$ and let $\alpha>0$ be deterministic. Let us denote by $(Y^{\alpha},Z^{\alpha},U^{\alpha})\in \mathbb{S}^\infty\times \mathbb{H}_{\bmo}^2\times \mathbb{H}_{\bmo}^2$ the unique solution of the BSDE \eqref{DiffBSDEunderQAsDifferential} and by $(Y^{L^2},Z^{L^2},U^{L^2})\in \mathbb{S}^\infty\times \mathbb{H}_{\bmo}^2\times \mathbb{H}_{\bmo}^2$ the unique solution of the BSDE \eqref{KappaBSDEAlpha0} with terminal condition $\kappa=\xi$. Then there is some constant $C>0$ independent of $\alpha$ such that
    \begin{itemize}
        \item[(i)] $\tnorm{U^{\alpha}-U^{L^2}}_{\mathbb{H}_{\bmo}^2(\mathbb{P})}+\tnorm{Z^{\alpha}-Z^{L^2}}_{\mathbb{H}_{\bmo}^2(\mathbb{P})}\le C \alpha$, and
        \item[(ii)] $\tnorm{
        Y^\alpha
        -Y^{L^2}}_{\mathbb{S}^\infty(\mathbb{P})}\le C \alpha$.
    \end{itemize}
\end{proposition}

\begin{proof}
    The proof follows closely the BSDE arguments of Mania and Schweizer \cite{mania2005dynamic}, using the a priori estimates from \Cref{proposition:BSDEEqualMinimalSupersoluPlusExAndUniqueness} and the equivalence of the $\mathbb{H}_{\bmo}^2$-norms under the measure $\mathbb{P}$ and $\mathbb{Q}$ from \hyperref[item:HBMOmuEqHBMOnu3]{\Cref*{proposition:ChangeOfMeasureMuNu}.3}. Part (i) follows the argument in the proof of \cite[Theorem~18]{mania2005dynamic}, whereas part (ii) follows the alternative BSDE proof of \cite[Theorem~17]{mania2005dynamic} given immediately before \cite[Theorem~18]{mania2005dynamic}. For completeness, we give the details in \Cref{subsec:appendixAuxBSDEResults}.
\end{proof}

\subsection{Limiting MFGs for Exponential MFGs}\label{subsec:convergenceExpMFG}

In this section, building on the BSDE convergence results of \Cref{subsec:ConvBSDEs}, we prove the two convergence results \Cref{theorem:SuperConvergenceIntro} and \Cref{theorem:L2QConvergence}, which relate the exponential MFG to the superhedging MFG and the quadratic hedging MFG. In addition, \Cref{proposition:ConsumptionConvergence} shows that, as $\alpha\to\infty$, the variance penalization term associated with the compensating capital process of \hyperref[definition:ExpMFG]{ExpMFG$(\xi,\alpha)$} converges to the cumulative consumption process associated with the MFE of \hyperref[definition:MFESuperhedgingMFG]{SuperMFG$(\xi)$}.

To this end, let \Cref{ass:AinitialSigmaFieldIntro,ass:AinitialSigmaFieldExpIntro} hold and let the risk aversion $\alpha$ be in $\mathcal{A}$. For $\beta\in\{0,\xi\}$, let $(Y^{\beta, \alpha, \MF },Z^{\beta, \alpha, \MF }, U^{\beta, \alpha, \MF })\in \mathbb{S}^2(\mathbb{P}) \times \mathbb{H}_{\bmo}^2\times \mathbb{H}_{\bmo}^2$ be the solution of the McKean-Vlasov BSDE \eqref{CharBSDEOld}, with $\xi$ replaced by $\beta$ in the terminal condition. 

Define the difference processes
\begin{align}
    \mathcal{Y}^{\alpha,\MF }:= Y^{\xi,\alpha, \MF } - Y^{0,\alpha, \MF },
    \quad
    \mathcal{Z}^{\alpha,\MF }:=Z^{\xi,\alpha, \MF } - Z^{0,\alpha, \MF },
    \quad
    \mathcal{U}^{\alpha,\MF }:=U^{\xi,\alpha, \MF }-U^{0,\alpha, \MF }. \label{DefDifferneceProcesses}
\end{align}
Moreover, let $(\widetilde{\theta}^{\beta,\alpha},\widetilde{F}^{\beta,\alpha})$ denote the mean-field equilibrium of \hyperref[definition:ExpMFG]{ExpMFG$(\beta,\alpha)$} with contingent claim $\beta$ under risk aversion $\alpha$ and define the mean-field-adjusted claim
\begin{align}
    \kappa^{\beta, \alpha}:=\beta + \rho \widetilde{F}^{\beta, \alpha}, \label{DefKappaBeta}
\end{align} 
which is the claim the representative player in the exponential MFG has to hedge in the mean-field. Moreover, 
recall the (single-agent) exponential utility maximization problem \eqref{SingleAgentProbForBOld} and from \eqref{DefValueFctV} the corresponding optimal value function $V_t^{\kappa, \alpha}(x)$. 

\begin{proposition}\label{proposition:WellPosedMFIndifference}
    Let \Cref{ass:AinitialSigmaFieldIntro,ass:AinitialSigmaFieldExpIntro} hold and let $\alpha\in \mathcal{A}$. Then, for every $t\in[0,T]$, there exists a unique random variable $\widetilde{\pi}_t^\alpha$ in  $L^2(\mathbb{P}, \mathcal{F}_t)$ satisfying
    \begin{equation}
        V_t^{\kappa^{0, \alpha}, \alpha}(x)=V_t^{\kappa^{\xi, \alpha}, \alpha}(x + \widetilde{\pi}_t^\alpha), \qquad x\in\R.
    \label{DefMFIndifferentValue}
    \end{equation}
    Moreover, $\widetilde{\pi}^\alpha$ has a continuous version given by
    \begin{equation*}
        \widetilde{\pi}^{\alpha}=\mathcal{Y}^{\alpha, \MF }.
    \end{equation*}
    We will use this continuous version throughout. Hence, the compensating capital process $\widetilde{\pi}^{\alpha}$ for \hyperref[definition:ExpMFG]{ExpMFG$(\xi,\alpha)$} is well-defined. Moreover, the associated optimal strategy adjustment
    \begin{equation}
        \widetilde{\psi}^{\alpha}:=\widetilde{\theta}^{\xi, \alpha}-\widetilde{\theta}^{0, \alpha}
    \end{equation}
    is well-defined and satisfies
    \begin{equation*}
        \widetilde{\psi}^{\alpha}=\mathcal{Z}^{\alpha, \MF }.
    \end{equation*}
\end{proposition}

\begin{proof}
    By \Cref{lemma:SoluMKVbsdeOld} there exists for $\beta\in \{0,\xi\}$ a unique solution $(Y^{\beta, \alpha, \MF }, Z^{\beta, \alpha, \MF }, U^{\beta, \alpha, \MF })\in \mathbb{S}^2(\mathbb{P}) \times \mathbb{H}_{\bmo}^2 \times \mathbb{H}_{\bmo}^2$ of the McKean-Vlasov BSDE \eqref{CharBSDEOld}. Since $(Y^{\beta, \alpha, \MF }, Z^{\beta, \alpha, \MF }, U^{\beta, \alpha, \MF })$ is also a solution of the single-agent BSDE \eqref{BSDEBech} with terminal claim $\kappa^{\beta,\alpha}$, by the representation of the exponential value function in \Cref{proposition:BechUnique}, the compensating capital relation \eqref{DefMFIndifferentValue} admits a unique solution and this solution is given by $\widetilde{\pi}_t^\alpha = Y_t^{\xi, \alpha, \MF }-Y_t^{0, \alpha, \MF } = \mathcal{Y}_t^{\alpha, \MF }$, $t\in[0,T]$. Furthermore, by \Cref{corollary:RepresentationMFEExpMFG}, the MFE strategy $\widetilde{\theta}^{\beta, \alpha}$ to \hyperref[definition:ExpMFG]{ExpMFG$(\beta, \alpha)$}  for $\beta \in \{0,\xi\}$ is given by $\widetilde{\theta}^{\beta, \alpha}=Z^{\beta, \alpha, \MF }+\frac{1}{\alpha} \varphi$. Consequently, $\widetilde{\psi}^{\alpha} = \widetilde{\theta}^{\xi, \alpha}-\widetilde{\theta}^{0, \alpha} = Z^{\xi, \alpha, \MF } - Z^{0, \alpha, \MF } = \mathcal{Z}^{\alpha, \MF }$.
\end{proof}

To prove the convergences of the compensating capital process and optimal strategy adjustment for \hyperref[definition:ExpMFG]{ExpMFG$(\xi,\alpha)$} in \Cref{theorem:SuperConvergenceIntro} and \Cref{theorem:L2QConvergence} the probability measure $\mathbb{Q}$ from \Cref{subsec:PreliminariesCharMFGs} (see definition \eqref{DefGeneralMeasureQ}) naturally appears. Hence, the reader should recall the definition of the measure  $\mathbb{Q}$. The following remark will also be central for the proof of convergence.

\begin{remark}\label{remark:BSDEchangeOfmeasureQAlphaU0AlphaEqU01}
    Let the competition weight $\rho\in L^\infty(\mathcal{F}_0)$ satisfy $\mathbb{E}[\rho]\neq 1$ and let \Cref{ass:AinitialSigmaFieldExpIntro} hold. Note that then for every deterministic $\alpha>0$ we have the identity 
    \begin{align*}
        \alpha U^{0, \alpha, \MF } = U^0 \quad \text{in $\mathbb{H}_{\bmo}^2$},
    \end{align*}
    where $(Y^{0, \alpha, \MF }, Z^{0, \alpha, \MF }, U^{0, \alpha, \MF })\in \mathbb{S}^2(\mathbb{P})\times \mathbb{H}_{\bmo}^2\times \mathbb{H}_{\bmo}^2$ is the solution of the McKean-Vlasov BSDE \eqref{CharBSDEOld} with $\xi=0$, and $(Y^0,Z^0,U^0)\in \mathbb{S}^\infty\times \mathbb{H}_{\bmo}^2\times \mathbb{H}_{\bmo}^2$ is the solution of the BSDE \eqref{BSDEforChangeOfMeasureQ} defining the measure $\mathbb{Q}$ in \Cref{DefGeneralMeasureQ}. To see this, first observe that by \Cref{lemma:SoluMKVbsdeOld} the $U$ component of the solution $(Y^{0, \alpha, \MF },Z^{0, \alpha, \MF },U^{0, \alpha, \MF })$ of the McKean-Vlasov BSDE \eqref{CharBSDEOld} with $\xi=0$ coincides with the $U$-component of the solution $(Y^{0, \alpha},Z^{0, \alpha}, U^{0, \alpha})$ of the BSDE \eqref{BSDEBech} with terminal condition $\kappa=0$. I.e.\ $U^{0, \alpha, \MF }=U^{0, \alpha}$. Next, note that for the terminal condition $\kappa=0$, the BSDE \eqref{BSDEBech} takes the form
   \begin{align}
    &\left\{\arraycolsep=1pt \def\arraystretch{1.2}
        \begin{array}{ll}
    		\ddd Y_t^{0, \alpha}&= \left(Z_t^{0, \alpha}\varphi_t + \frac{\abs{\varphi_t}^2}{2 \alpha} - \frac{\alpha}{2}\abs{U_t^{0,\alpha}}^2 \right)\ddd t
            + Z_t^{0,\alpha} \ddd W_t^0 + U_t^{0,\alpha} \ddd W_t^\perp, \quad t\in [0,T],\\
			Y_T^{0, \alpha}&=0.
        \end{array} \right. \label{BSDEforChangeOfMeasureQAlpha}
    \end{align}
    Multiplying \eqref{BSDEforChangeOfMeasureQAlpha} by $\alpha$, we see that $(\alpha Y^{0,\alpha},\alpha Z^{0,\alpha},\alpha U^{0,\alpha})$ solves the BSDE \eqref{BSDEforChangeOfMeasureQ}. Hence, by uniqueness (cf. \Cref{lemma:ExistenceSoluBSDEsingleAgentProbForExponentialMFG}) of its solution, $(\alpha Y^{0,\alpha},\alpha Z^{0,\alpha},\alpha U^{0,\alpha})=(Y^0,Z^0,U^0)$ in $\mathbb{S}^\infty\times \mathbb{H}_{\bmo}^2\times \mathbb{H}_{\bmo}^2$. 
\end{remark}

\begin{lemma}\label{lemma:DffProcessSOluMFBSDEAndTauConstruction}
    Let \Cref{ass:AinitialSigmaFieldIntro,ass:AinitialSigmaFieldExpIntro} hold and let $\alpha\in \mathcal{A}$ be deterministic and let the difference processes 
    $(\mathcal{Y}^{\alpha, \MF },
    \mathcal{Z}^{\alpha, \MF },
    \mathcal{U}^{\alpha, \MF })$ 
    be defined as in \Cref{DefDifferneceProcesses}. Then  $(\mathcal{Y}^{\alpha, \MF }, \mathcal{Z}^{\alpha, \MF }, \mathcal{U}^{\alpha, \MF })$ belongs to $\mathbb{S}^2(\mathbb{Q})\times \mathbb{H}_{\bmo}^2\times \mathbb{H}_{\bmo}^2$, is the unique solution of the McKean-Vlasov BSDE
    \begin{equation}
         \begin{cases}
            \ddd \mathcal{Y}_t= - \frac{\alpha}{2}\abs{\mathcal{U}_t}^2d t + \mathcal{Z}_t \ddd \widehat{W}_t^0 + \mathcal{U}_t \ddd \widehat{W}_t^\perp, \quad t\in [0,T],\\
            \mathcal{Y}_T=\xi + \rho \mathbb{E}^{\mathbb{P}}[\int_0^T \mathcal{Z}_s \ddd \widehat{W}_s^0 \vert \mathcal{F}_T^{0}]
         \end{cases}
    \label{CharMFBSDEUnderQ}
    \end{equation}
    and is given by 
    \begin{equation} 
        (\mathcal{Y}^{\alpha, \MF }, \mathcal{Z}^{\alpha, \MF })= \mathcal{T}^{-1}(Y,Z), \quad \mathcal{U}^{\alpha, \MF }=U
    \end{equation}
    for the mapping $\mathcal{T}^{-1}$ defined as in \Cref{lemma:InverseShifting} for $\delta=0,\gamma=0$ and $(Y,Z,U)\in \mathbb{S}^\infty\times \mathbb{H}_{\bmo}^2\times \mathbb{H}_{\bmo}^2$ being the unique solution of the BSDE \eqref{DiffBSDEunderQAsDifferential}.
\end{lemma}

\begin{remark}\label{remark:InterpretationVariancePenalization}
    By \Cref{lemma:DffProcessSOluMFBSDEAndTauConstruction} and \Cref{proposition:WellPosedMFIndifference}, the solution $(\mathcal{Y}^{\alpha,\MF },\mathcal{Z}^{\alpha,\MF },\mathcal{U}^{\alpha,\MF })\in \mathbb{S}^2(\mathbb{Q})\times \mathbb{H}_{\bmo}^2\times\mathbb{H}_{\bmo}^2$ of the McKean-Vlasov BSDE \eqref{CharMFBSDEUnderQ} characterizes the compensating capital process and optimal strategy adjustment for \hyperref[definition:ExpMFG]{ExpMFG$(\xi,\alpha)$} through $\widetilde{\pi}^\alpha = \mathcal{Y}^{\alpha,\MF }$ and $\widetilde{\psi}^\alpha = \mathcal{Z}^{\alpha, \MF }$. \\
    1. While the process $\mathcal{Z}^{\alpha, \MF }$, through the stochastic integral w.r.t. $\widehat{W}^0$,  represents the tradeable component of the risk, the process $\mathcal{U}^{\alpha, \MF }$ captures the non-tradeable risk, and $\frac{\alpha}{2}\int_0^\cdot \tabs{\mathcal{U}_s^{\alpha,\MF }}^2\ddd s$ may be interpreted as the associated variance penalization process, in a similar spirit to the variance penalization appearing in the classical  utility indifference hedging; see, for instance, \cite[Sec.~5.1]{rouge2000pricing}.\\
    2. By slightly adapting the proofs in \Cref{subsec:ExpMFG} we obtain that the pair $(\widetilde{\psi}^\alpha, \widetilde{F}^\alpha)$ consisting of the optimal strategy adjustment $\widetilde{\psi}^\alpha$ for \hyperref[definition:ExpMFG]{ExpMFG$(\xi,\alpha)$} and $\widetilde{F}^\alpha:=\mathbb{E}[\int_0^T \widetilde{\psi}_s^\alpha \ddd \widehat{W}_s^0 \vert \mathcal{F}_T^0]$ can also be interpreted as the MFE of a variant of \hyperref[definition:ExpMFG]{ExpMFG$(\xi,\alpha)$}. The modified game has $x_0=0$ and retains condition (i) of \Cref{definition:ExpMFG} under the measure $\mathbb{P}$, while condition (ii) is formulated under the measure $\mathbb{Q}$. Hence, the two equilibrium conditions are, in general, formulated under different probability measures. They coincide if $\mathbb{P}$ is itself a martingale measure.
\end{remark}

\begin{proof}[Proof of \Cref{lemma:DffProcessSOluMFBSDEAndTauConstruction}]
    For $\beta\in\{0,\xi\}$, let $(Y^{\beta, \alpha, \MF },Z^{\beta, \alpha,  \MF },U^{\beta, \alpha, \MF })\in \mathbb{S}^2(\mathbb{P})\times \mathbb{H}_{\bmo}^2\times \mathbb{H}_{\bmo}^2$ be the solution of the McKean-Vlasov BSDE \eqref{CharBSDEOld}, where we replace $\xi$ by $\beta$ in the terminal condition. By \Cref{DefDifferneceProcesses} the process $(\mathcal{Y}^{\alpha, \MF },\mathcal{Z}^{\alpha, \MF },\mathcal{U}^{\alpha, \MF })$ is given by
    \begin{equation}
        (\mathcal{Y}^{\alpha,\MF }, \mathcal{Z}^{\alpha,\MF }, \mathcal{U}^{\alpha,\MF })
        =(Y^{\xi,\alpha,\MF }-Y^{0,\alpha,\MF }, 
        Z^{\xi,\alpha,\MF }-Z^{0,\alpha,\MF }, 
        U^{\xi,\alpha,\MF }-U^{0,\alpha,\MF }). \label{ShortReprDiffProcesses}
    \end{equation}
    First, note that by \Cref{lemma:SoluMKVbsdeOld} each process $Y^{\xi, \alpha,\MF }$ and $Y^{0, \alpha,\MF }$ is a sum of a bounded process and a $\bmo(\mathbb{Q})$-martingale of the form $\int_0^\cdot z_s \ddd \widehat{W}_s^0$ with $z\in \mathbb{H}_{\bmo}^2$. Thus, by \Cref{lemma:BMOqMartAllMoments}.(i) both processes lie in $\mathbb{S}^2(\mathbb{Q})$, hence, $\mathcal{Y}^{\alpha,\MF }\in \mathbb{S}^2(\mathbb{Q})$. Hence, $(\mathcal{Y}^{\alpha,\MF },\mathcal{Z}^{\alpha,\MF },\mathcal{U}^{\alpha,\MF })$ belongs to $\mathbb{S}^2(\mathbb{Q})\times \mathbb{H}_{\bmo}^2\times \mathbb{H}_{\bmo}^2$. 
    
    By \eqref{ShortReprDiffProcesses} we obtain $\mathcal{Y}_T^{\alpha, \MF } = \xi + \rho\, \mathbb{E}^{\mathbb{P}}[\int_0^T \mathcal{Z}_s^{\alpha, \MF } \ddd\widehat{W}_s^0 \vert \mathcal{F}_T^0]$ and for $t\in [0,T]$
    \begin{align*}
        \ddd\mathcal{Y}_t^{\alpha,\MF }
        &= -\frac{\alpha}{2}\left(\abs{ U_t^{\xi, \alpha, \MF }}^2-\abs{ U_t^{0, \alpha, \MF }}^2 \right)\ddd t
        +\mathcal{Z}_t^{\alpha, \MF } \ddd \widehat{W}_t^0
        +\mathcal{U}_t^{\alpha, \MF } \ddd W_t^\perp\\
        &= \left(-\frac{\alpha}{2}\abs{\mathcal{U}_t^{\alpha,\MF }}^2 - \alpha\mathcal{U}^{\alpha, \MF }_t\cdot U^{0, \alpha, \MF }_t\right) \ddd t
        + \mathcal{Z}_t^{\alpha, \MF } \ddd \widehat{W}_t^0
        + \mathcal{U}_t^{\alpha, \MF } \ddd W_t^\perp\\
        &= -\frac{\alpha}{2}\abs{\mathcal{U}_t^{\alpha,\MF }}^2 \ddd t
        + \mathcal{Z}_t^{\alpha, \MF } \ddd \widehat{W}_t^0
        + \mathcal{U}_t^{\alpha, \MF } \ddd \widehat{W}_t^{\perp},
    \end{align*}
    where the last equality uses that $\alpha U^{0, \alpha,\MF }=U^{0}$ in $\mathbb{H}_{\bmo}^2$ by \Cref{remark:BSDEchangeOfmeasureQAlphaU0AlphaEqU01}, where $(Y^0,Z^0,U^0)\in \mathbb{S}^\infty(\mathbb{P})\times \mathbb{H}_{\bmo}^2(\mathbb{P}) \times \mathbb{H}_{\bmo}^2(\mathbb{P})$ is the unique solution of the BSDE \eqref{BSDEforChangeOfMeasureQ} defining the change of measure from $\mathbb{P}$ to $\mathbb{Q}$ in \eqref{DefGeneralMeasureQ} and $\widehat{W}^0$ and $\widehat{W}^{\perp}$ are then the independent $\mathbb{Q}$-Brownian motions defined as in \eqref{DefQBMsWidehatWWidehatWPerp}. Hence, $(\mathcal{Y}^{\alpha,\MF }, \mathcal{Z}^{\alpha,\MF },\mathcal{U}^{\alpha,\MF })\in \mathbb{S}^2(\mathbb{Q})\times \mathbb{H}_{\bmo}^2\times \mathbb{H}_{\bmo}^2$ is a solution of the McKean-Vlasov BSDE \eqref{CharMFBSDEUnderQ}. 

    With similar arguments as in the well-posedness proof of \Cref{lemma:SoluMKVbsdeOld} we obtain well-posedness of the McKean-Vlasov BSDE \eqref{CharMFBSDEUnderQ} and thus in particular uniqueness in $\mathbb{S}^2(\mathbb{Q})\times \mathbb{H}_{\bmo}^2\times \mathbb{H}_{\bmo}^2$. Moreover, this proof also yields that for $\mathcal{T}^{-1}$ defined as in \Cref{lemma:InverseShifting} for $\delta=0,\gamma=0$ we have
    \begin{align*}
        (\mathcal{Y}^{\alpha, \MF }, \mathcal{Z}^{\alpha, \MF })
        &=\mathcal{T}^{-1}(Y^\alpha, Z^\alpha), \, \mathcal{U}^{\alpha,\MF }=U^\alpha,
    \end{align*}
    where $(Y^{\alpha},Z^{\alpha},U^{\alpha})\in \mathbb{S}^\infty\times \mathbb{H}_{\bmo}^2\times \mathbb{H}_{\bmo}^2$ is the unique solution of the BSDE \eqref{DiffBSDEunderQAsDifferential}.
\end{proof}

The main idea for proving convergence of the compensating capital process and optimal strategy adjustment for \hyperref[definition:ExpMFG]{ExpMFG$(\xi,\alpha)$} in the following is not to work directly at the mean-field level, but instead to exploit their explicit construction. By \Cref{proposition:WellPosedMFIndifference} and \Cref{lemma:DffProcessSOluMFBSDEAndTauConstruction} as well as by \Cref{proposition:ReprMFESuperMFG} and \Cref{corollary:RepresentationMFEmvMFG}, the relevant quantities are obtained by applying the same mapping ($\mathcal{T}^{-1}$ from \Cref{lemma:InverseShifting} with $\delta=0$ and $\gamma=0$) to the solution, or in the superhedging case to the minimal supersolution, of the respective associated BSDE. The convergence results for these BSDEs from \Cref{subsec:ConvBSDEs} can then be transferred through this mapping to obtain convergence of the compensating capital process and optimal strategy adjustment for \hyperref[definition:ExpMFG]{ExpMFG$(\xi,\alpha)$}  to the mean-field price process and strategy for \hyperref[definition:MFESuperhedgingMFG]{SuperMFG$(\xi)$} and \hyperref[definition:MFEmvMFG]{QH-MFG$(\xi)$}.

\subsubsection{Limit for Infinite Risk Aversion: MFG of Superhedging}\label{sec:LimitingMFGs}

In the following we prove \Cref{theorem:SuperConvergenceIntro}, which establishes the convergence of the compensating capital process and optimal strategy adjustment for \hyperref[definition:ExpMFG]{ExpMFG$(\xi,\alpha)$} to the corresponding mean-field superhedging price and strategy as the risk aversion parameter $\alpha$ tends to infinity. We also prove \Cref{proposition:ConsumptionConvergence}, which shows that the associated variance penalization process converges to the cumulative consumption process of the MFE of \hyperref[definition:MFESuperhedgingMFG]{SuperMFG$(\xi)$}.

\begin{proof}[Proof of \Cref{theorem:SuperConvergenceIntro}] 
    Let $0<\alpha_n \le \alpha_{n+1} \uparrow\infty$ be an increasing deterministic sequence of risk aversions. Let $\widetilde{\pi}^{\alpha_n}$ and $\widetilde{\psi}^{\alpha_n}$ be the compensating capital process and optimal strategy adjustment for \hyperref[definition:ExpMFG]{ExpMFG$(\xi,\alpha_n)$}. Furthermore, let  $(\widetilde{X}^\infty, \widetilde{\theta}^\infty, \widetilde{F}^\infty)\in \mathbb{S}\times \mathbb{H}_{\bmo}^2\times L^0(\mathcal{F}_T^0)$ be the unique MFE to \hyperref[definition:MFESuperhedgingMFG]{SuperMFG$(\xi)$}. Moreover, let the difference processes $(\mathcal{Y}^{\alpha_n,\MF }, \mathcal{Z}^{\alpha_n,\MF }, \mathcal{U}^{\alpha_n, \MF })$ be defined as in \Cref{DefDifferneceProcesses} for risk aversion $\alpha=\alpha_n$ and note that by \Cref{proposition:WellPosedMFIndifference} the compensating capital process $\widetilde{\pi}^{\alpha_n}$ and optimal strategy adjustment $\widetilde{\psi}^{\alpha_n}$ for \hyperref[definition:ExpMFG]{ExpMFG$(\xi,\alpha_n)$} satisfy
    \begin{align*}
        (\widetilde{\pi}^{\alpha_n}, \widetilde{\psi}^{\alpha_n})=(\mathcal{Y}^{\alpha_n,\MF },\mathcal{Z}^{\alpha_n,\MF }). 
    \end{align*}
    Let $\mathcal{T}^{-1}$ be defined as in \Cref{lemma:InverseShifting} for $\delta=0,\gamma=0$. Then, by \Cref{lemma:DffProcessSOluMFBSDEAndTauConstruction} we obtain 
    \begin{align}
        (\mathcal{Y}^{\alpha_n,\MF },\mathcal{Z}^{\alpha_n,\MF })
        =\mathcal{T}^{-1}(Y^{n},Z^{n}), \, 
        \mathcal{U}^{\alpha_n, \MF }=U^{n},
    \end{align}
    where $(Y^{n},Z^{n},U^{n})\in \mathbb{S}^\infty\times \mathbb{H}_{\bmo}^2\times \mathbb{H}_{\bmo}^2$ is the unique solution of the BSDE \eqref{DiffBSDEunderQAsDifferential} with parameter $\alpha=\alpha_n$. Similarly, by \Cref{proposition:ReprMFESuperMFG} the mean-field superhedging price process and strategy are given by
    \begin{equation*}
        (\widetilde{X}^\infty, \widetilde{\theta}^\infty)=\mathcal{T}^{-1}(Y^\infty, Z^\infty),
    \end{equation*}
    where $(Y^\infty,Z^\infty,0)\in \mathbb{S}^\infty\times \mathbb{H}_{\bmo}^2\times \mathbb{H}_{\bmo}^2$ is the minimal supersolution of the limiting  \hyperref[definition:minimalBSDEgXi]{BSDE$(g,\xi)$}.

    Hence, by the definition of $\mathcal{T}^{-1}$ as well as linearity of $\mathcal{T}^{-1}$, we obtain 
    \begin{align*}
        &\left(\widetilde{\pi}^{\alpha_n}-\widetilde{X}^\infty, \, \widetilde{\psi}^{\alpha_n}-\widetilde{\theta}^\infty \right)\\
        &=\mathcal{T}^{-1}(Y^n-Y^\infty, \, Z^n-Z^\infty)\\
        &=\left( (Y^n-Y^\infty)+ \int_0^\cdot \frac{\rho}{1-\mathbb{E}[\rho]}\Pi^0(Z^n-Z^\infty)_s \ddd \widehat{W}_s^0, \, 
        (Z^n-Z^\infty)+\frac{\rho}{1-\mathbb{E}[\rho]}\Pi^0(Z^n-Z^\infty)\right).
    \end{align*}
    The strategy convergence (i) follows from  \Cref{corollary:singleConvergenceBSDEunderP}.(ii). In fact, we have
    \begin{equation*}
        \widetilde{\psi}^{\alpha_n}-\widetilde{\theta}^{\infty}
        =(\mathcal{T}^{-1})_2(Z^n-Z^\infty),
    \end{equation*}
    where $(\mathcal{T}^{-1})_2$ denotes the map determining the second component of $\mathcal{T}^{-1}$ and is given by $(\mathcal{T}^{-1})_2(z) = z+\frac{\rho}{1-\mathbb{E}[\rho]}\Pi^0(z)$. For $p\ge1$, $\Pi^0$ is a contraction on $L^p(\mathbb{P}\otimes dt)$ and since $\rho$ is additionally  bounded $(\mathcal{T}^{-1})_2$ is a bounded, linear mapping on $L^p(\mathbb{P}\otimes dt)$. Therefore, \Cref{corollary:singleConvergenceBSDEunderP}.(ii) implies $\widetilde{\psi}^{\alpha_n}\to\widetilde{\theta}^{\infty}$ in $L^p(\mathbb{P}\otimes dt)$, for $p\in[1,2)$. For $0<p<1$, choose $q\in[1,2)$ with $p<q$; convergence in $L^q$ implies convergence in $L^p$ on the finite measure space $\Omega\times[0,T]$. Hence, $\widetilde{\psi}^{\alpha_n}\to\widetilde{\theta}^\infty$ in $L^p(\mathbb{P}\otimes dt)$ for all $p\in(0,2)$.

    For the weak convergence of stochastic integrals let $p\in [1, \infty)$ and write
    \begin{equation}
        \int_0^t (\widetilde{\psi}_s^{\alpha_n} - \widetilde{\theta}_s^\infty)\ddd \widehat{W}_s^0
        = \int_0^t (Z_s^n - Z_s^\infty) \ddd \widehat{W}_s^0 + \frac{\rho}{1-\mathbb{E}[\rho]} \int_0^t \Pi^0(Z^n-Z^\infty)_s \ddd \widehat{W}_s^0.
        \label{weakConvGains}
    \end{equation}
    The first term converges weakly to zero in $L^p(\mathbb{P})$ by \Cref{corollary:singleConvergenceBSDEunderP}.(iii). For the second term, use the predictable projection identity $\int_0^t \Pi^0(z)_s \ddd \widehat{W}_s^0=\mathbb{E}[\int_0^t z_s \, \ddd \widehat{W}_s^0 \vert \mathcal{F}_t^0]$ valid for square-integrable integrands (\Cref{lemma:La}). Conditional expectation is a bounded linear map on $L^p(\mathbb{P})$, hence it preserves weak convergence. Multiplication by the bounded random variable $\rho/(1-\mathbb{E}[\rho])$ also preserves weak convergence. Thus the second term in \eqref{weakConvGains} converges weakly to zero in $L^p(\mathbb{P})$. This proves (i).

    Moreover, we have 
    \begin{equation*}
        \widetilde{\pi}_t^{\alpha_n} - \widetilde{X}_t^\infty
        =(Y_t^n - Y_t^\infty) + \frac{\rho}{1-\mathbb{E}[\rho]} \int_0^t \Pi^0(Z^n-Z^\infty)_s \ddd \widehat{W}_s^0.
    \end{equation*}
    By \Cref{corollary:singleConvergenceBSDEunderP} for all $p\in [1,\infty)$, the first term converges strongly in $L^p(\mathbb{P})$, hence weakly. The second term converges weakly to zero by the argument above. Therefore
    \begin{equation*}
         \widetilde{\pi}_t^{\alpha_n}\to \widetilde{X}_t^\infty \quad\text{weakly in }L^p(\mathbb{P}),\qquad p\in[1,\infty).
    \end{equation*}
\end{proof}

\begin{proposition}\label{proposition:ConsumptionConvergence}
    Let \Cref{ass:AinitialSigmaFieldIntro,ass:AinitialSigmaFieldExpIntro} hold, and let $0<\alpha_n \le \alpha_{n+1} \uparrow\infty$ be an increasing deterministic sequence of risk aversions. For each $n\in \N$, let $(\mathcal{Y}^{\alpha_n,\MF },\mathcal{Z}^{\alpha_n,\MF },\mathcal{U}^{\alpha_n,\MF })$ be defined as in \Cref{DefDifferneceProcesses}, and let $(\widetilde{X}^\infty,\widetilde{\theta}^\infty, \widetilde{F}^\infty)$ be the unique MFE to \hyperref[definition:MFESuperhedgingMFG]{SuperMFG$(\xi)$}. Define 
    \begin{align*}
        A^n:=\int_0^\cdot \frac{\alpha_n}{2}\tabs{\mathcal{U}_s^{\alpha_n,\MF }}^2 \ddd s \quad \text{and }\quad \widetilde{K}^\infty:=\widetilde{X}_0^\infty+\int_0^\cdot \widetilde{\theta}_s^\infty\ddd \widehat{W}_s^0-\widetilde{X}^\infty.
    \end{align*}
    Then for every stopping time $\tau\le T$ and every $p\in [1,\infty)$ we have $A_{\tau}^n:=\int_0^\tau \frac{\alpha_n}{2}\tabs{\mathcal{U}_s^{\alpha_n,\MF }}^2 \ddd s \rightarrow \widetilde{K}_\tau^\infty$ weakly in $L^p(\mathbb{P})$. 
\end{proposition}

By \Cref{remark:InterpretationVariancePenalization}.1, $A^n$ may be interpreted as the variance penalization process associated with the compensating capital process and optimal strategy adjustment for \hyperref[definition:ExpMFG]{ExpMFG$(\xi,\alpha)$}, while by \Cref{remark:ConsumptionSuperhedging}, $\widetilde{K}^\infty$ is the cumulative consumption process associated with the MFE of \hyperref[definition:MFESuperhedgingMFG]{SuperMFG$(\xi)$}. Thus, \Cref{proposition:ConsumptionConvergence} shows that, in the limit of infinite risk aversion, the variance penalization process converges to the cumulative consumption process associated with the MFE of \hyperref[definition:MFESuperhedgingMFG]{SuperMFG$(\xi)$}.

\begin{proof}[Proof of \Cref{proposition:ConsumptionConvergence}]
   By \Cref{lemma:DffProcessSOluMFBSDEAndTauConstruction} $\mathcal{U}^{\alpha_n,\MF }=U^{n}$, where $(Y^{n},Z^{n},U^{n})\in \mathbb{S}^\infty\times \mathbb{H}_{\bmo}^2\times \mathbb{H}_{\bmo}^2$ is the unique solution of the BSDE \eqref{DiffBSDEunderQAsDifferential} with $\alpha=\alpha_n$. Hence, \Cref{corollary:singleConvergenceBSDEunderP}.(v) yields, for every stopping time $\tau\le T$ and every $p\in[1,\infty)$, $A_{\tau}^n \rightarrow A_{\tau}$ weakly in $L^p(\mathbb{P})$, where $A$ is the increasing process with $A_0=0$ appearing in \eqref{eq:Doob-meyer-supersolu}. By \Cref{remark:AasConsumptionProcess} and \Cref{proposition:ReprMFESuperMFG}, $A=\widetilde{K}^\infty$. 
\end{proof}

\subsubsection{Limit for Vanishing Risk Aversion: MFG of Quadratic Hedging}\label{subsec:LimitQH}

In this subsection we prove \Cref{theorem:L2QConvergence} which shows how the mean-field game \hyperref[definition:MFEmvMFG]{QH-MFG$(\xi)$} arises as the limit of the exponential MFG for vanishing risk aversion $\alpha$. 

\begin{proof}[Proof of \Cref{theorem:L2QConvergence}]
    Let $\alpha>0$ be deterministic and let the difference processes $(\mathcal{Y}^{\alpha,\MF }, \mathcal{Z}^{\alpha,\MF }, \mathcal{U}^{\alpha, \MF })$ be defined as in \Cref{DefDifferneceProcesses} and note that by \Cref{proposition:WellPosedMFIndifference} the compensating capital process $\widetilde{\pi}^{\alpha}$ and corresponding optimal strategy adjustment  $\widetilde{\psi}^{\alpha}$ for \hyperref[definition:ExpMFG]{ExpMFG$(\xi,\alpha)$} satisfy 
    \begin{equation*}
        (\widetilde{\pi}^{\alpha}, \widetilde{\psi}^{\alpha})=(\mathcal{Y}^{\alpha,\MF },\mathcal{Z}^{\alpha,\MF }). 
    \end{equation*}
    Let the mapping $\mathcal{T}^{-1}$ be defined as in \Cref{lemma:InverseShifting} for $\delta=0, \gamma=0$. Then, by \Cref{lemma:DffProcessSOluMFBSDEAndTauConstruction} we obtain 
    \begin{equation*}
        (\widetilde{\pi}^\alpha,\widetilde{\psi}^{\alpha})=\mathcal{T}^{-1}(Y^{\alpha},Z^{\alpha}),
    \end{equation*}
    where $(Y^{\alpha},Z^{\alpha},U^{\alpha})\in \mathbb{S}^\infty\times \mathbb{H}_{\bmo}^2\times \mathbb{H}_{\bmo}^2$ is the unique solution of the BSDE \eqref{DiffBSDEunderQAsDifferential}. 

    Let $(\widetilde{X}^{L^2},\widetilde{\theta}^{L^2}, \widetilde{F}^{L^2})\in \mathbb{S}^2(\mathbb{Q})\times \mathbb{H}_{\bmo}^2\times L^0(\mathcal{F}_T^0)$ be the unique MFE to \hyperref[definition:MFEmvMFG]{QH-MFG$(\xi)$}. Then by \Cref{corollary:RepresentationMFEmvMFG}  the mean-field quadratic hedging price and strategy are given by
    \begin{equation*}
        (\widetilde{X}^{L^2},
        \widetilde{\theta}^{L^2})
        =\mathcal{T}^{-1}(Y^{L^2},Z^{L^2}),
    \end{equation*}
    where $(Y^{L^2}, Z^{L^2},U^{L^2})\in \mathbb{S}^\infty\times \mathbb{H}_{\bmo}^2\times \mathbb{H}_{\bmo}^2$ is the unique solution of the BSDE \eqref{KappaBSDEAlpha0} with terminal condition $\kappa=\xi$.

    Since $\mathcal{T}^{-1}$ is linear, we obtain 
    \begin{align}
        &(\widetilde{\pi}^\alpha-\widetilde{X}^{L^2}, \widetilde{\psi}^\alpha-
        \widetilde{\theta}^{L^2})\notag\\
        &=\mathcal{T}^{-1}(Y^\alpha-Y^{L^2},Z^\alpha-Z^{L^2})\notag\\
        &=\left(
        (Y^\alpha-Y^{L^2}) + \int_0^\cdot \frac{\rho}{1-\mathbb{E}[\rho]} \Pi^0(Z^\alpha - Z^{L^2})_s \ddd \widehat{W}_s^0,\,  (Z^\alpha - Z^{L^2}) +  \frac{\rho}{1-\mathbb{E}[\rho]} \Pi^0\left(Z^\alpha - Z^{L^2}\right)\right).\label{ReprL2ConvergenceMF}
    \end{align}

    Based on this identity, we next prove statement (i). By \Cref{prop:penalizationAlpha0}.(i) there is some constant $C>0$ such that for all deterministic $\alpha>0$ we have the bound $\tnorm{Z^{\alpha}-Z^{L^2}}_{\mathbb{H}_{\bmo}^2(\mathbb{P})}<C\alpha$. Since $\rho$ is bounded, $\mathcal{F}_0$-measurable, $\mathbb{E}[\rho]\neq 1$, and $\tnorm{\Pi^0(z)}_{\mathbb{H}_{\bmo}^2(\mathbb{P})}\le \tnorm{z}_{\mathbb{H}_{\bmo}^2(\mathbb{P})}$ according to \Cref{lemma:zBMOozBMOOld}, we thus obtain together with \Cref{ReprL2ConvergenceMF} and Young's inequality that there is some constant $C>0$ such that for all deterministic $\alpha>0$:  $\tnorm{\widetilde{\psi}^{\alpha}-\widetilde{\theta}^{L^2}}_{\mathbb{H}_{\bmo}^2}\le C \alpha$.

     Next, we prove based on this that for every $p>0$ there is some constant $C>0$ such that for all deterministic $\alpha>0$: $\tnorm{\int \widetilde{\psi}_s^{\alpha} \ddd \widehat{W}_s^0-\int \widetilde{\theta}_s^{L^2} \ddd \widehat{W}_s^0}_{\mathbb{S}^p(\mathbb{P})}\le C\alpha$. To this end, we first show such a statement under the measure $\mathbb{Q}$ before turning to the statement under the measure $\mathbb{P}$.

    By the first part of the proof and the equivalence of the norms $\tnorm{\cdot}_{\mathbb{H}_{\bmo}^2(\mathbb{P})}$ and $\tnorm{\cdot}_{\mathbb{H}_{\bmo}^2(\mathbb{Q})}$ (\hyperref[item:HBMOmuEqHBMOnu3]{\Cref*{proposition:ChangeOfMeasureMuNu}.3}), there is some constant $C>0$ such that for all deterministic $\alpha>0$ $\tnorm{\widetilde{\psi}^{\alpha}-\widetilde{\theta}^{L^2}}_{\mathbb{H}_{\bmo}^2(\mathbb{Q})}\le C \alpha$. By \eqref{H2BMOEqualBMO2Mu} and by the energy inequality \cite[Sec.~2.1]{kazamaki1994continuous}, we thus obtain for every $n\in \N$
    \begin{align*}
        \mathbb{E}^{\mathbb{Q}}\left[\left\langle\int_0^\cdot \left(\widetilde{\psi}_s^\alpha-\widetilde{\theta}_s^{L^2}\right)\ddd \widehat{W}_s^0 \right\rangle_T^n\right]\le n! C^{2n}\alpha^{2n}.
    \end{align*}
    Since $\tnorm{\cdot}_{L^p(\mathbb{Q})}\le \tnorm{\cdot}_{L^q(\mathbb{Q})}$ for $0< p\le q$, we obtain for every $p>0$ that there is some constant $C>0$ such that for all deterministic $\alpha>0$
    \begin{align*}
        \norm{\left\langle\int_0^\cdot \left(\widetilde{\psi}_s^\alpha-\widetilde{\theta}_s^{L^2}\right)\ddd \widehat{W}_s^0 \right\rangle_T}_{L^p(\mathbb{Q})}\le C\alpha^2.
    \end{align*}
    Thus, by the Burkholder-Davis-Gundy inequality \cite[Theorem~IV.4.1]{revuz2005continuous}, we obtain that for every $p>0$ there is some constant $C>0$ such that for all deterministic $\alpha>0$ 
    $\tnorm{\int \widetilde{\psi}_s^{\alpha} \ddd \widehat{W}_s^0-\int \widetilde{\theta}_s^{L^2} \ddd \widehat{W}_s^0}_{\mathbb{S}^p(\mathbb{Q})}\le C\alpha$. Finally, the desired statement (i) follows by Hölder's inequality and that by \hyperref[item:RadonNikodymDensMuNuMoments4]{\Cref*{proposition:ChangeOfMeasureMuNu}.4} the Radon-Nikodym density $\frac{\ddd \mathbb{P}}{\ddd \mathbb{Q}}$ is in $L^q(\mathbb{Q})$ for some $q>1$.

    Next, we prove statement (ii). First by \Cref{prop:penalizationAlpha0}.(ii) there is some constant $C>0$ such that for all deterministic $\alpha>0$ $\tnorm{Y^{\alpha}-Y^{L^2}}_{\mathbb{S}^\infty}\le C\alpha$. Hence, also for all $p\in [1,\infty)$
    \begin{equation}
        \norm{Y^{\alpha}-Y^{L^2}}_{\mathbb{S}^p(\mathbb{P})}
        \le C \alpha. \label{DeltaYAlphaSpEstimateL2}
    \end{equation}
    Since by \Cref{lemma:zBMOozBMOOld} $\tnorm{\Pi^0(z)}_{\mathbb{H}_{\bmo}^2(\mathbb{P})}\le \tnorm{z}_{\mathbb{H}_{\bmo}^2(\mathbb{P})}$, by \hyperref[item:HBMOmuEqHBMOnu3]{\Cref*{proposition:ChangeOfMeasureMuNu}.3} $\tnorm{\cdot}_{\mathbb{H}_{\bmo}^2(\mathbb{P})}$ is equivalent to $\tnorm{\cdot}_{\mathbb{H}_{\bmo}^2(\mathbb{Q})}$, $\rho$ is bounded and $\mathcal{F}_0$-measurable with $\mathbb{E}[\rho]\neq 1$, and by \Cref{prop:penalizationAlpha0}.(i) there is some constant $C>0$ such that for all deterministic $\alpha>0$ it holds $\tnorm{Z^{\alpha}-Z^{L^2}}_{\mathbb{H}_{\bmo}^2(\mathbb{P})}\le C \alpha$, we obtain that there is some constant $C>0$ such that for all deterministic $\alpha>0$ we have $\tnorm{\frac{\rho}{1-\mathbb{E}[\rho]} (\Pi^0(Z^\alpha)-\Pi^0(Z^{L^2}))}_{\mathbb{H}_{\text{BMO}}^2(\mathbb{Q})}\le C \alpha$. In analogy to the proof of $(i)$, one gets  that for every $p>0$ there is some constant $C>0$ such that  
    \begin{equation}
        \norm{\int_0^\cdot  \frac{\rho}{1-\mathbb{E}[\rho]} \Pi^0\left(Z^\alpha\right)_s \ddd \widehat{W}_s^0 - \int_0^\cdot \frac{\rho}{1-\mathbb{E}[\rho]} \Pi^0\left(Z^{L^2}\right)_s \ddd \widehat{W}_s^0}_{\mathbb{S}^p(\mathbb{P})}
        \le C\alpha \label{EstPi0EstimateDeltaZSP}
    \end{equation}
    holds for all deterministic $\alpha>0$. By the representation \eqref{ReprL2ConvergenceMF} of the difference $\widetilde{\pi}^{\alpha}-\widetilde{X}^{L^2}$ together with the estimate $\tabs{a+b}^p\le 2^{p-1}(\tabs{a}^p + \tabs{b}^p)$ for $a,b\in\R,p\in [1,\infty)$ and $\tabs{a+b}^p\le \tabs{a}^p + \tabs{b}^p$ for $a,b\in\R,p\in (0,1)$ and the bounds \eqref{DeltaYAlphaSpEstimateL2} and \eqref{EstPi0EstimateDeltaZSP}, we thus obtain the desired statement.
\end{proof}

\section{Sensitivities and Comparative Statics for MFE Strategies} \label{sec:ComparativeStatics}

In this section we study how the MFE strategies in the three games respond to perturbations of the liability profile, represented by the contingent claim $\xi$ of the representative agent. For the exponential game, \Cref{proposition:ExpStatTerminal} gives an analytic expansion of the MFE strategy in the perturbation size. The first-order coefficient is the MFE strategy of a corresponding quadratic hedging game. In the quadratic hedging game, the strategy adjustment is exactly linear in the liability perturbation (\Cref{proposition:L2StatTerminal}). In the superhedging game, we obtain a local $1/2$-Hölder stability estimate for the MFE strategy (\Cref{proposition:SuperStatTerminal}). Let us note that the dependence of the MFE strategy on a deterministic competition weight $\rho$ is already explicit by the MFE representations (see \Cref{proposition:ReprMFESuperMFG} and \Cref{corollary:RepresentationMFEExpMFG,corollary:RepresentationMFEmvMFG}). It enters through the factor $\rho/(1-\rho)$, whose local power series expansion around any reference weight $\rho_0\neq 1$ follows from the geometric series in $(\rho -\rho_0 )/(1-\rho_0)$.

\textbf{Standing assumption for \Cref{sec:ComparativeStatics}.}
For simplicity of exposition, throughout this section we assume that the initial $\sigma$-field $\mathcal{F}_0$ is trivial. Thus the agent's initial capital $x_0\in\R$, competition weight $\rho \in\R \setminus \{1\}$, and risk aversion $\alpha >0$ are deterministic parameters.

We start with the exponential game. To this end let $\xi\in L^\infty(\mathcal{F}_T)$. Then by \Cref{lemma:ExistenceSoluBSDEsingleAgentProbForExponentialMFG} there is a unique solution $(Y^\xi,Z^\xi,U^\xi)\in \mathbb{S}^\infty(\mathbb{P})\times \mathbb{H}_{\bmo}^2(\mathbb{P})\times \mathbb{H}_{\bmo}^2(\mathbb{P})$ to the BSDE \eqref{BSDEBech} with terminal condition $\kappa=\xi$. Define the measure $\mathbb{Q}^{\xi}$ via 
\begin{align}
    \frac{\ddd \mathbb{Q}^\xi}{\ddd \mathbb{P}}\bigg\vert_{\mathcal{F}_t}:=\mathscr{E}\left(- \int_0^\cdot \varphi_s \ddd W_s^0 + \alpha \int_0^\cdot  U_s^\xi \ddd W_s^\perp \right)_t, \quad t\in [0,T]. \label{DefQXi}
\end{align}
Since the market price of risk $\varphi$ is bounded and hence in $\mathbb{H}_{\bmo}^2$ and $\alpha U^\xi$ is in $\mathbb{H}_\bmo^2$, this defines an equivalent martingale measure by \Cref{proposition:ChangeOfMeasureMuNu}. Moreover, all statements from \Cref{proposition:ChangeOfMeasureMuNu} with $\mu=\mathbb{P}$ and $\nu=\mathbb{Q}^\xi$ hold. In particular, $\widehat{W}^0=W^0+\int_0^\cdot \varphi_s \ddd s$ and $\widehat{W}^{\perp,\xi}:=W^\perp-\int_0^\cdot \alpha U_s^\xi \ddd s$ are independent $\mathbb{Q}^\xi$-Brownian motions. 

Recall from the end of \Cref{subsec:StochBasis} that the norms $\bmo_2(\mathbb{Q}^\xi)$ and $\bmo_1(\mathbb{Q}^\xi)$ are equivalent. Let $C_\bmo(\mathbb{Q}^\xi)$ denote a corresponding constant such that 
\begin{equation*}
    \frac{1}{C_\bmo(\mathbb{Q}^\xi)} \norm{\cdot }_{\bmo_2(\mathbb{Q}^\xi)}\le \norm{\cdot }_{\bmo_1(\mathbb{Q}^\xi)}. 
\end{equation*}

We study how the equilibrium strategy changes when the terminal liability $\xi$ is perturbed to $\xi+\varepsilon B$, with $B\in L^\infty(\mathcal{F}_T)$. \Cref{corollary:RepresentationMFEExpMFG} yields for the MFE strategy $\widetilde{\theta}^\xi$ to \hyperref[definition:ExpMFG]{ExpMFG$(\xi,\alpha)$} and the optimal strategy $\theta^\xi$ to the exponential single agent problem \eqref{SingleAgentProbForBOld} with contingent claim $\kappa=\xi$ the identities
\begin{equation}
    \theta^\xi = Z^\xi + \frac{1}{\alpha} \varphi \quad \text{and} \quad 
    \widetilde{\theta}^\xi = \theta^\xi + \frac{\rho}{1-\rho}\Pi^0(\theta^\xi). \label{ReprThetaXiMFEThetaXiExp}
\end{equation}
Thus a perturbation expansion of the single-agent strategy $\theta^\xi$ determines the corresponding expansion of the MFE strategy $\widetilde{\theta}^\xi$ through the same bounded linear map. The next lemma applies the analytic expansion of Kramkov and Pulido \cite[Theorem~3.2]{kramkov2016stability} for some BSDE connected to the single-agent strategy $\theta^\xi$. \Cref{proposition:ExpStatTerminal} then transfers this expansion to an expansion for the MFE strategy.

\begin{lemma}\label{lemma:ExpStatBSDETerminal}
    Let  $\xi,B\in L^\infty(\mathcal{F}_T)$, and let $(Y^{\xi + \varepsilon B}, Z^{\xi + \varepsilon B},U^{\xi + \varepsilon B}) \text{ and }(Y^\xi, Z^\xi, U^\xi)\in \mathbb{S}^\infty(\mathbb{P})\times \mathbb{H}_{\bmo}^2(\mathbb{P})\times \mathbb{H}_{\bmo}^2(\mathbb{P})$ denote the unique solutions to the BSDE \eqref{BSDEBech} with terminal conditions $\kappa= \xi+ \varepsilon B$ for $\varepsilon \in \R \setminus \{0\}$ and, respectively, $\kappa=\xi$ (for $\varepsilon= 0$). Then we have the analytic expansion
    \begin{equation}
        Z^{\xi + \varepsilon B}- Z^{\xi}=\sum_{k=1}^\infty Z^{(k)}\varepsilon^k \qquad \text{ for all $\varepsilon \in (-C_B,+C_B)$},  \label{ZXiVarepsBDiff}
    \end{equation}
    with  the power series converging in $\mathbb{H}_\bmo^2$ for $\tabs{\varepsilon} < C_B$, where $C_B:= \frac{1}{8\alpha C_{\bmo}(\mathbb{Q}^\xi)\tnorm{B}_{L^\infty}}$ for $\tnorm{B}_{L^\infty}\neq 0$ and $C_B:=+\infty$ otherwise. Here $(Y^{(1)}, Z^{(1)}, U^{(1)})\in \mathbb{S}^\infty(\mathbb{Q}^\xi) \times \mathbb{H}_\bmo^2(\mathbb{Q}^\xi)\times \mathbb{H}_\bmo^2(\mathbb{Q}^\xi)$ denotes the unique solution to the linear BSDE
    \begin{align}
        \begin{cases}
        \ddd Y_t^{(1)}&= Z_t^{(1)} \ddd \widehat{W}_t^0+ U_t^{(1)} \ddd \widehat{W}_t^{\perp, \xi}, \quad t\in [0,T],\\
        Y_T^{(1)}&= B
        \end{cases}\label{Y1Varepsilon}
    \end{align}
    and for each $k\ge2$, $(Y^{(k)}, Z^{(k)}, U^{(k)})\in \mathbb{S}^\infty(\mathbb{Q}^\xi) \times \mathbb{H}_\bmo^2(\mathbb{Q}^\xi)\times \mathbb{H}_\bmo^2(\mathbb{Q}^\xi)$ is the unique solution to
    \begin{align}
        \begin{cases}
        \ddd Y_t^{(k)}= -q_t^{(k)} \ddd t + Z_t^{(k)} \ddd \widehat{W}_t^0 + U_t^{(k)} \ddd \widehat{W}_t^{\perp,\xi},\, t\in [0,T],\\
        Y_T^{(k)}= 0,
        \end{cases}
        \quad
        q^{(k)}:= \frac{\alpha}{2} \sum_{\ell, m\ge 1: \ell+m=k}U^{(\ell)}\cdot U^{(m)}. \label{YkDefVarepsilon}
    \end{align}
\end{lemma}

\begin{proof}
    Let $(Y^{\xi+\varepsilon B},Z^{\xi+\varepsilon B},U^{\xi+\varepsilon B}),(Y^\xi,Z^\xi,U^\xi)\in \mathbb{S}^\infty(\mathbb{P})\times \mathbb{H}_{\bmo}^2(\mathbb{P})\times \mathbb{H}_{\bmo}^2(\mathbb{P})$ be the solutions to the BSDE \eqref{BSDEBech} with terminal conditions $\kappa=\xi+\varepsilon B$ and $\kappa=\xi$, respectively. We define $\Delta Y^\varepsilon:= Y^{\xi+\varepsilon B} - Y^{\xi}, \Delta Z^\varepsilon:= Z^{\xi+\varepsilon B} - Z^{\xi}$ and $\Delta U^\varepsilon:= U^{\xi+\varepsilon B} - U^{\xi}$. Then, $(\Delta Y^\varepsilon, \Delta Z^\varepsilon, \Delta U^\varepsilon)\in \mathbb{S}^\infty \times \mathbb{H}_{\bmo}^2\times \mathbb{H}_{\bmo}^2$ is given by 
    \begin{equation}
        \begin{cases}
            \ddd \Delta Y_t^\varepsilon &= \left(\Delta Z_t^\varepsilon \varphi_t - \frac{\alpha}{2}\left(\abs{U_t^{\xi+\varepsilon B}}^2- \abs{U_t^{\xi}}^2\right)\right) \ddd t + \Delta Z_t^\varepsilon \ddd W_t^0 + \Delta U_t^\varepsilon \ddd W_t^\perp, \quad t\in [0,T], \\
            \Delta Y_T^\varepsilon &= \varepsilon B.
        \end{cases} \label{BSDEYVareps}
    \end{equation} 
    Under the measure $\mathbb{Q}^{\xi}$ from \eqref{DefQXi} the BSDE \eqref{BSDEYVareps} is given by 
    \begin{equation*}
        \begin{cases}
            \ddd \Delta Y_t^\varepsilon &= -\frac{\alpha}{2}\abs{\Delta U_t^{\varepsilon}}^2 \ddd t + \Delta Z_t^\varepsilon \ddd \widehat{W}_t^0 + \Delta U_t^\varepsilon \ddd \widehat{W}_t^{\perp,\xi}, \quad t\in [0,T], \\
            \Delta Y_T^\varepsilon &= \varepsilon B.
        \end{cases} 
    \end{equation*} 
    The statement then follows from \cite[Theorem~3.2]{kramkov2016stability}, where $Y^{(k)}$ is in $\mathbb{S}^\infty$ for $k\ge 2$ as 
    \begin{equation*}
        Y_t^{(k)} = \mathbb{E}^{\mathbb{Q}^\xi}\left[ \int_t^T q_s^{(k)} \ddd s \middle \vert \mathcal{F}_t\right]
    \end{equation*}
    and thus applying Jensen's inequality and afterwards Cauchy-Schwarz inequality as well as conditional Cauchy-Schwarz inequality, we obtain
    \begin{equation*}
        \abs{Y_t^{(k)}} \le \mathbb{E}^{\mathbb{Q}^\xi}\left[ \int_t^T \abs{q_s^{(k)}} \ddd s \middle \vert \mathcal{F}_t\right]\le \frac{\alpha}{2}\sum_{\ell + m =k} \norm{U^{(\ell)}}_{\mathbb{H}_\bmo^2(\mathbb{Q}^\xi)}\norm{U^{(m)}}_{\mathbb{H}_\bmo^2(\mathbb{Q}^\xi)}.
    \end{equation*}
\end{proof}

\begin{proposition}\label{proposition:ExpStatTerminal}
    Let the assumptions and notations of \Cref{lemma:ExpStatBSDETerminal} hold. 
    Let $\widetilde{\theta}^{\xi+\varepsilon B}$ and $\widetilde{\theta}^\xi$ denote the unique MFE strategies for \hyperref[definition:ExpMFG]{ExpMFG$(\xi+ \varepsilon B,\alpha)$} and \hyperref[definition:ExpMFG]{ExpMFG$(\xi,\alpha)$}, respectively. Then, we have the analytic expansion
    \begin{equation}
        \widetilde{\theta}^{\xi + \varepsilon B}-\widetilde{\theta}^\xi=\sum_{k=1}^\infty \left(Z^{(k)}+ \frac{\rho}{1-\rho}\Pi^0\left(Z^{(k)}\right)\right)\varepsilon^k
        \qquad \text{ for $\varepsilon \in(-C_B,+C_B)$}
        \label{DiffWidetildeThetaxivareps}
    \end{equation}
    with the power series converging in $\mathbb{H}_\bmo^2$ for $\tabs{\varepsilon}<C_B$ as given in \Cref{lemma:ExpStatBSDETerminal}.
\end{proposition}

\begin{proof}
    This follows directly from the construction of the MFE strategy in \Cref{corollary:RepresentationMFEExpMFG} from the solution of a corresponding BSDE, together with the linearity of $\Pi^0$, the equivalence of the norms $\tnorm{\cdot}_{\mathbb{H}_{\bmo}^2(\mathbb{P})}$ and $\tnorm{\cdot}_{\mathbb{H}_{\bmo}^2(\mathbb{Q}^\xi)}$ by \hyperref[item:HBMOmuEqHBMOnu3]{\Cref*{proposition:ChangeOfMeasureMuNu}.3}, the estimate $\tnorm{\Pi^0(z)}_{\mathbb{H}_{\bmo}^2(\mathbb{P})}\le \tnorm{z}_{\mathbb{H}_{\bmo}^2(\mathbb{P})}$ for $z\in \mathbb{H}_\bmo^2$ by \Cref{lemma:zBMOozBMOOld} as well as the expansion in \Cref{lemma:ExpStatBSDETerminal}.
\end{proof}

Let us fix $\xi,B\in L^\infty(\mathcal{F}_T)$ as well as $\rho\in \R \setminus \{1\}$ and $\alpha>0$. Define for $k\ge 1$  $\widetilde{Z}^{(k)}:=Z^{(k)}+\frac{\rho}{1-\rho}\Pi^0(Z^{(k)})$ with $Z^{(k)}$ as in  \Cref{lemma:ExpStatBSDETerminal}. Then, the identities in \Cref{ReprThetaXiMFEThetaXiExp} in addition to the series convergence in $\mathbb{H}_\bmo^2$ in  \Cref{lemma:ExpStatBSDETerminal} and \Cref{proposition:ExpStatTerminal} yield for $\tabs{\varepsilon}<C_B$ the $m$-th order approximations,
\begin{align}
    &\theta^{\xi+\varepsilon B}-\theta^\xi = \varepsilon Z^{(1)}+ \varepsilon^2 Z^{(2)}+ \dotsc + \varepsilon^m Z^{(m)}+ O_{\mathbb{H}_\bmo^2}(\abs{\varepsilon}^{m+1}),  \text{ and} \label{ExpSingleStratMthOrder}\\
    &\widetilde{\theta}^{\xi+\varepsilon B}-\widetilde{\theta}^\xi = \varepsilon \widetilde{Z}^{(1)}+ \varepsilon^2 \widetilde{Z}^{(2)}+ \dotsc + \varepsilon^m \widetilde{Z}^{(m)}+ O_{\mathbb{H}_\bmo^2}(\abs{\varepsilon}^{m+1})\label{ExpMFEStratMthOrder}
\end{align}
in $\mathbb{H}_{\bmo}^2$. In particular, the directional derivatives of the single-agent and MFE strategies at $\xi$ in any direction $B\in L^\infty(\mathcal{F}_T)$ are, in $\mathbb{H}_{\bmo}^2$,
\begin{equation*}
    \lim_{\varepsilon \rightarrow 0} \frac{\theta^{\xi+\varepsilon B} - \theta^\xi}{\varepsilon}=Z^{(1)}
        \quad\text{and}\quad
    \lim_{\varepsilon \rightarrow 0}\frac{\widetilde{\theta}^{\xi + \varepsilon B} - \widetilde{\theta}^\xi}{\varepsilon} =\widetilde{Z}^{(1)}.
\end{equation*}
Moreover, as the solution to the BSDE \eqref{Y1Varepsilon} is linear in the terminal condition, we obtain that the single-agent strategy is Gâteaux differentiable at $\xi$ and by the linearity of $\Pi^0$, we thus also obtain, that the MFE strategy is Gâteaux differentiable at $\xi$ with 
\begin{align*}
    D\theta^\xi[B]=Z^{(1)}, \qquad D\widetilde{\theta}^\xi[B]=\widetilde{Z}^{(1)}=Z^{(1)}+ \frac{\rho}{1-\rho}\Pi^0(Z^{(1)}).
\end{align*}
By adapting the proofs in \Cref{subsec:QuadraticMFG}, we identify $Z^{(1)}$ as the quadratic hedging strategy for $B$ under $\mathbb{Q}^\xi$ in the sense of \eqref{SingleAgentMeanVarianceProbAllt} with $\kappa=B$ and $\mathbb{Q}^\xi$ replacing $\mathbb{Q}$, and $\widetilde{Z}^{(1)}$ as the MFE strategy of a corresponding quadratic hedging game. This game is similar to \hyperref[definition:MFEmvMFG]{QH-MFG$(\xi)$}, but the quadratic hedging criterion in \Cref{definition:MFEmvMFG}.(ii)  is taken under $\mathbb{Q}^\xi$ instead of $\mathbb{Q}$, while the conditional expectation defining the mean-field term in \Cref{definition:MFEmvMFG}.(i) remains under $\mathbb{P}$. The measure $\mathbb{Q}^\xi$ is the marginal utility-based pricing measure associated with exponential utility maximization for a reference liability $\xi$, at which point the derivative is taken. To see this, define $u_\alpha(x):=-e^{-\alpha x}$ and let $X_T^{\theta^\xi}$ denote the optimal terminal wealth in the single-agent problem \eqref{SingleAgentProbForBOld} with terminal contingent claim $\kappa=\xi$. By \eqref{StochasticExponentialSingleAgent}, the density of $\mathbb{Q}^\xi$ with respect to $\mathbb{P}$ on $\mathcal{F}_T$ is then given by the normalized marginal utility of the optimal terminal wealth net of the liability $\xi$:
\begin{align*}
    \left.\frac{\ddd \mathbb{Q}^\xi}{\ddd\mathbb{P}}\right\vert_{\mathcal{F}_T}
    =\frac{u_\alpha' (X_T^{\theta^\xi}-\xi)}{\mathbb{E}^{\mathbb{P}}[u_\alpha'(X_T^{\theta^\xi} - \xi)]}.
\end{align*}
For related results on marginal utility-based hedging strategies under perturbations of contingent claims, see Kramkov and Sîrbu \cite{kramkov2007asymptotic}. In particular, since $\mathbb{Q}^0=\mathbb{Q}$ by the definitions in \eqref{DefQXi}, \eqref{DefGeneralMeasureQ} and \Cref{remark:BSDEchangeOfmeasureQAlphaU0AlphaEqU01}, the Gâteaux derivative of the MFE strategy at zero liability in direction $B$ coincides with the MFE strategy of \hyperref[definition:MFEmvMFG]{QH-MFG$(B)$}.
    
By the $m$-th order approximations 
\eqref{ExpSingleStratMthOrder} and \eqref{ExpMFEStratMthOrder}, higher order derivatives of the strategies at $\xi$ in any direction $B\in L^\infty(\mathcal{F}_T)$ are given by $\left.\partial_\varepsilon^k \theta^{\xi + \varepsilon B} \right \vert_{\varepsilon = 0} = k! Z^{(k)}$ and $\left.\partial_\varepsilon^k \widetilde{\theta}^{\xi + \varepsilon B} \right \vert_{\varepsilon = 0} = k!\widetilde{Z}^{(k)}$, $k\ge1$. Again, these $Z^{(k)}$ are optimal strategies of some quadratic hedging problem under the measure $\mathbb{Q}^\xi$. To see this, first note that for $k\ge 2$ the generator $q^{(k)}$ of the BSDE \eqref{YkDefVarepsilon} depends only on lower-order coefficients but does not depend on $(Z^{(k)},U^{(k)})$. Hence, by identifying for $k\ge 2$ $(\bar{Y}^{(k)},Z^{(k)},U^{(k)})\in \mathbb{S}^2(\mathbb{Q}^\xi) \times \mathbb{H}_\bmo^2(\mathbb{Q}^\xi)\times \mathbb{H}_\bmo^2(\mathbb{Q}^\xi)$ with $\bar{Y}^{(k)}:=Y^{(k)} + \int_0^\cdot q_s^{(k)} \ddd s$ as the solution of the BSDE \eqref{Y1Varepsilon} with terminal condition $\int_0^T q_s^{(k)} \ddd s$ instead of $B$, we obtain that $Z^{(k)}$ for $k\ge 2$ is again the optimal hedging strategy to the quadratic hedging problem \eqref{SingleAgentMeanVarianceProbAllt} with corresponding terminal claim $\kappa=\int_0^T q_s^{(k)} \ddd s$, with $\mathbb{Q}$ replaced by $\mathbb{Q}^\xi$. The required integrability $\int_0^T q_s^{(k)} \ddd s\in L^2(\mathbb{Q}^\xi)$ follows from the energy inequality \cite[Sec.~2.1]{kazamaki1994continuous} and Hölder's inequality. 

Finally, going back to the $m$-th order approximations \eqref{ExpSingleStratMthOrder} and \eqref{ExpMFEStratMthOrder} we note that if the claim $B$ is replicable, then $U^{(1)}$ equals $0$, and thus all higher order BSDE solutions $(Y^{(k)},Z^{(k)},U^{(k)})$ equal zero, as expected. If $B$ is non-replicable, then the unhedgeable component $U^{(1)}$ is nonzero and the higher-order coefficients in the expansion \eqref{ZXiVarepsBDiff} and thus in \eqref{ExpSingleStratMthOrder} and \eqref{ExpMFEStratMthOrder} are obtained recursively by dynamically hedging under the measure $\mathbb{Q}^\xi$ the risks generated by the unhedgeable components of the lower-order terms. For instance, for order 2, $Y_t^{(2)}=\mathbb{E}^{\mathbb{Q}^\xi}[\int_t^T \frac{\alpha}{2}\tabs{U_s^{(1)}}^2 \ddd s \vert \mathcal{F}_t]$ or equivalently, $\bar{Y}_t^{(2)}=\mathbb{E}^{\mathbb{Q}^\xi}[\int_0^T \frac{\alpha}{2}\tabs{U_s^{(1)}}^2 \ddd s \vert \mathcal{F}_t]$ and $Z^{(2)},U^{(2)}$ are the corresponding hedgeable and unhedgeable components.

The next proposition shows how perturbations of the liability profile $\xi$ influence the MFE strategy $\widetilde{\theta}^{L^2}$ to the quadratic hedging MFG.

\begin{proposition}\label{proposition:L2StatTerminal}
    Let \Cref{ass:AinitialSigmaFieldIntro} hold. Moreover, let $\varepsilon\in\R$, $B\in L^\infty(\mathcal{F}_T)$, and let \\
    $(\widetilde{X}^{L^2,\xi + \varepsilon B}, \widetilde{\theta}^{L^2,\xi + \varepsilon B}, \widetilde{F}^{L^2,\xi + \varepsilon B}),  (\widetilde{X}^{L^2,\xi}, \widetilde{\theta}^{L^2,\xi}, \widetilde{F}^{L^2,\xi}), (\widetilde{X}^{L^2,B}, \widetilde{\theta}^{L^2,B}, \widetilde{F}^{L^2,B}) \in\mathbb{S}^2(\mathbb{Q})\times \mathbb{H}_{\bmo}^2\times L^0(\mathcal{F}_T^0)$ denote the unique MFEs of \hyperref[definition:MFEmvMFG]{QH-MFG$(\xi+\varepsilon B)$}, \hyperref[definition:MFEmvMFG]{QH-MFG$(\xi)$} and \hyperref[definition:MFEmvMFG]{QH-MFG$(B)$}, respectively. Then
    \begin{align*}
        \widetilde{\theta}^{L^2, \xi + \varepsilon B}-\widetilde{\theta}^{L^2, \xi}=\varepsilon\widetilde{\theta}^{L^2,B} \quad \text{in $\mathbb{H}_\bmo^2$.}
    \end{align*}
\end{proposition}

\begin{proof}
    This follows from the construction of the MFE strategy in \Cref{corollary:RepresentationMFEmvMFG} by the solution of a corresponding BSDE \eqref{KappaBSDEAlpha0} with zero generator together with the linearity of the BSDE solution in the terminal condition.
\end{proof}

\Cref{proposition:L2StatTerminal} shows that the MFE strategy $\widetilde{\theta}^{L^2}$ to \hyperref[definition:MFEmvMFG]{QH-MFG$(\xi)$} is even linear in the terminal claim $\xi$. In particular, the response to an additional liability $\varepsilon B$ is exactly $\varepsilon\widetilde{\theta}^{L^2,B}$, independently of the baseline $\xi$. 

For the superhedging game, the stability estimate of the next lemma transfers to MFE strategies through the construction in \Cref{proposition:ReprMFESuperMFG}.

\begin{lemma}\label{lemma:BSDEVarepsBSuperConv}
    Let $\xi, B\in L^\infty(\mathcal{F}_T)$, $\varepsilon\in[-1,1]$, and let $(Y^{\infty, \xi +\varepsilon B}, Z^{\infty, \xi +\varepsilon B},U^{\infty, \xi +\varepsilon B})\in \mathbb{S}^\infty\times \mathbb{H}_\bmo^2\times \mathbb{H}_\bmo^2$ be the unique minimal supersolution to \hyperref[definition:minimalBSDEgXi]{BSDE$(g,\xi+ \varepsilon B)$} and let $(Y^{\infty, \xi}, Z^{\infty,\xi},U^{\infty, \xi})\in \mathbb{S}^\infty\times \mathbb{H}_\bmo^2\times \mathbb{H}_\bmo^2$ be the unique minimal supersolution to  \hyperref[definition:minimalBSDEgXi]{BSDE$(g,\xi)$}. Then, 
    \begin{align*}
        \norm{Y^{\infty, \xi +\varepsilon B}-Y^{\infty, \xi}}_{\mathbb{S}^\infty}\le \abs{\varepsilon}\norm{B}_{L^\infty}
     \end{align*}
     and there is a constant $C>0$ depending only on $\tnorm{\xi}_{L^\infty}$ and $\tnorm{B}_{L^\infty}$ such that for all $\varepsilon\in [-1,1]$
     \begin{equation}
     \norm{Z^{\infty, \xi+\varepsilon B}-Z^{\infty, \xi}}_{\mathbb{H}_{\bmo}^2}\le C\sqrt{\abs{\varepsilon}}.\label{ZinftyXIplusvareps}
    \end{equation}
\end{lemma}

The proof of \Cref{lemma:BSDEVarepsBSuperConv} can be found in \Cref{subsec:appendixAuxBSDEResults}.

\begin{proposition}\label{proposition:SuperStatTerminal}
    Let \Cref{ass:AinitialSigmaFieldIntro} hold. Moreover, let $\varepsilon\in [-1,1]$, $B\in L^\infty(\mathcal{F}_T)$, and let $(\widetilde{X}^{\infty,\xi + \varepsilon B}, \widetilde{\theta}^{\infty,\xi + \varepsilon B}, \widetilde{F}^{\infty,\xi + \varepsilon B}),  (\widetilde{X}^{\infty,\xi}, \widetilde{\theta}^{\infty,\xi}, \widetilde{F}^{\infty,\xi}) \in \mathbb{S}\times \mathbb{H}_{\bmo}^2\times L^0(\mathcal{F}_T^0)$ be the unique MFEs of \hyperref[definition:MFESuperhedgingMFG]{SuperMFG$(\xi+ \varepsilon B)$} and \hyperref[definition:MFESuperhedgingMFG]{SuperMFG$(\xi)$}, respectively. Then there exists a constant $C>0$ depending only on  $\tnorm{\xi}_{L^\infty}$, $\tnorm{B}_{L^\infty}$, and $\rho$ such that for all $\varepsilon\in [-1,1]$
    \begin{equation*}
        \norm{\widetilde{\theta}^{\infty,\xi + \varepsilon B}-\widetilde{\theta}^{\infty,\xi}}_{\mathbb{H}_\bmo^2(\mathbb{P})}\le C \sqrt{\abs{\varepsilon}}.
    \end{equation*}
\end{proposition}

\begin{proof}
    This follows from the construction of the MFE strategy in \Cref{proposition:ReprMFESuperMFG} by the minimal supersolution of a corresponding BSDE combined with the linearity of $\Pi^0$, the equivalence of the norms $\tnorm{\cdot}_{\mathbb{H}_{\bmo}^2(\mathbb{P})}$ and $\tnorm{\cdot}_{\mathbb{H}_{\bmo}^2(\mathbb{Q})}$ by \hyperref[item:HBMOmuEqHBMOnu3]{\Cref*{proposition:ChangeOfMeasureMuNu}.3}, the estimate $\tnorm{\Pi^0(z)}_{\mathbb{H}_{\bmo}^2(\mathbb{P})}\le \tnorm{z}_{\mathbb{H}_{\bmo}^2(\mathbb{P})}$ for $z\in \mathbb{H}_\bmo^2$ by \Cref{lemma:zBMOozBMOOld} as well as  
    \Cref{lemma:BSDEVarepsBSuperConv}.
\end{proof}

From \Cref{proposition:SuperStatTerminal} it follows that the map $\xi \mapsto \widetilde{\theta}^{\xi}$, where $\widetilde{\theta}^{\xi}$ is the MFE strategy to \hyperref[definition:MFESuperhedgingMFG]{SuperMFG$(\xi)$}, is locally $1/2$-Hölder continuous as a map from $L^\infty(\mathcal{F}_T)$ to $\mathbb{H}_\bmo^2$. In particular, \Cref{proposition:SuperStatTerminal} gives for each liability profile $\xi$ an $O(\sqrt{\tabs{\varepsilon}})$ bound on the MFE strategy change under bounded liability profile perturbations $\varepsilon B$.

Finally, we note that similar results as \Cref{proposition:ExpStatTerminal,proposition:L2StatTerminal,proposition:SuperStatTerminal} can also be obtained for the corresponding mean-field hedging price processes.

\section{Conclusion}\label{sec:Conclusion}

We have shown that superhedging and quadratic hedging mean-field games arise as risk aversion limits of a mean-field game of competitive investment and hedging under exponential utility preferences. The limiting mean-field price processes and hedging strategies are shown to be limits of the compensating capital process and optimal strategy adjustment. Our BSDE characterizations provide direct constructions of the mean-field equilibria and reveal the impact of the competition weight on the MFE. Moreover, we establish analytic expansions of exponential MFE strategies under perturbations of the liability profile, whose coefficients are determined by suitable quadratic hedging problems. Additional perturbation results are established for the quadratic and superhedging MFE (hedging) strategies. These results clarify how risk aversion, contingent claim liabilities, and relative performance concerns shape equilibrium hedging strategies.

\section*{Acknowledgments}
Dirk Becherer acknowledges financial support by DFG CRC/TRR 388 ``Rough Analysis, Stochastic Dynamics and Related Fields'' - Project ID 516748464. Stefanie Hesse thanks Deutsche Forschungsgemeinschaft (DFG, German Research Foundation, Project-ID 410208580, IRTG 2544 ``Stochastic Analysis in Interaction'') for funding. Ludovic Tangpi acknowledges financial support by NSF CAREER award DMS-2143861.

\section*{AI Usage Statement}

Generative AI tools, specifically ChatGPT (GPT-5 series and GPT-6.1), were used during the preparation of this manuscript to assist with language editing and rephrasing, literature searches, and feedback on mathematical arguments. All mathematical arguments were developed by the authors. The authors assume responsibility for all content.


\bibliographystyle{alpha}
\bibliography{references.bib}

\appendix

\section{Appendix}\label{sec:appendix}

\subsection{Properties of $\Pi^0$, Integrability, and Change-of-Measure Results}

The next statement is similar to \cite[Lemma~B.1]{lacker2023superposition}, but uses the $\Pi^0$-projection to directly obtain a process suitable for integration.

\begin{lemma}\label{lemma:La}
	For any process $\eta\in \mathbb{H}^2(\mathbb{P})$, we have for every $t\in [0,T]$
	\begin{align*}
		\mathbb{E}\left[\int_0^t \eta _s \cdot \ddd W_s^0 \middle\vert \mathcal{F}_t^0\right]= \int_0^t \Pi^0(\eta)_s\cdot \ddd W_s^0 \quad \text{and} \quad 
		\mathbb{E}\left[\int_0^t \eta _s \ddd s \middle\vert \mathcal{F}_t^0\right]= \int_0^t \Pi^0(\eta)_s \ddd s.
	\end{align*}
	In particular, as $\widehat{W}^0:=W^0+\int_0^\cdot \varphi_s \ddd s$ in \Cref{DefWHat} and $\varphi$ is a bounded and $\mathbb{F}^0$-predictable process, we obtain for every $\eta\in \mathbb{H}^2(\mathbb{P})$ for every $t\in [0,T]$
    \begin{equation*}
        \mathbb{E}\left[\int_0^t \eta _s \ddd \widehat{W}_s^0 \middle\vert \mathcal{F}_t^0\right]=\mathbb{E}\left[\int_0^t \eta _s \left(\ddd W_s^0 + \varphi_s \ddd s \right)\middle\vert \mathcal{F}_t^0\right]=\int_0^t \Pi^0(\eta) \ddd \widehat{W}_s^0.
    \end{equation*}
\end{lemma}

\begin{proof}
    This follows by the same proof as in \cite[Lemma~A.2]{becherer2027common}. 
\end{proof}

\begin{lemma}\label{lemma:zBMOozBMOOld}
	For $z\in \mathbb{H}_{\bmo}^2(\mathbb{P})$ we have $\norm{\Pi^0(z)}_{\mathbb{H}_{\bmo}^2(\mathbb{P})}\le \norm{z}_{\mathbb{H}_{\bmo}^2(\mathbb{P})}$, and $\Pi^0(z)$ is in $ \mathbb{H}_{\bmo}^2(\mathbb{P})$.
\end{lemma}

\begin{proof}
    This follows by the same proof as in \cite[Lemma~A.3]{becherer2027common}.
\end{proof}

\begin{lemma}\label{lemma:BMOqMartAllMoments}
    We have $\cap_{q>0} L^q(\mathbb{Q})=\cap_{q>0} L^q(\mathbb{P})$ which implies $\cap_{q>0} \mathbb{S}^q(\mathbb{Q})=\cap_{q>0} \mathbb{S}^q(\mathbb{P})$. Moreover, for $z\in \mathbb{H}_{\bmo}^2$ and $N:=\int_0^\cdot z_s \ddd \widehat{W}_s^0$ we have that
    \begin{itemize}
        \item[(i)] $N$ is in  $\cap_{q>0}\mathbb{S}^q(\mathbb{P})=\cap_{q>0}\mathbb{S}^q(\mathbb{Q})$, and
        \item[(ii)] for all $t\in [0,T]$ we have $ N_t\in \cap_{q>0} L^q(\mathbb{P})=\cap_{q>0} L^q(\mathbb{Q})$.
    \end{itemize}
    In particular, $N\in\mathbb{S}^2(\mathbb{P})\cap\mathbb{S}^2(\mathbb{Q})$.
\end{lemma}

\begin{proof}
    First, $\cap_{q>0} L^q(\mathbb{Q})=\cap_{q>0} L^q(\mathbb{P})$ follows from Hölder's inequality and the integrability of the Radon-Nikodym densities $\frac{\ddd\mathbb{P}}{\ddd \mathbb{Q}}$ and $\frac{\ddd \mathbb{Q}}{\ddd \mathbb{P}}$ from \hyperref[item:RadonNikodymDensMuNuMoments4]{\Cref*{proposition:ChangeOfMeasureMuNu}.4}. Consequently also $\cap_{q>0} \mathbb{S}^q(\mathbb{Q})=\cap_{q>0} \mathbb{S}^q(\mathbb{P})$. As $N$ is continuous with $N_0=0$ and in $\bmo(\mathbb{Q})$, the energy inequality \cite[Sec.~2.1]{kazamaki1994continuous} yields that $\langle N \rangle_T$ is in $ \cap_{q>0} L^q(\mathbb{Q})$. By the Burkholder-Davis-Gundy inequality \cite[Chapter IV, Theorem~4.1]{revuz2005continuous} we obtain that $N$ is in $\cap_{q>0}\mathbb{S}^q(\mathbb{Q})$ and thus, in particular, for all $t\in [0,T]$ $N_t\in \cap_{q>0}L^{q}(\mathbb{Q})$. This provides the desired statements.
\end{proof}

\begin{corollary}\label{corollary:Alpha0FInL2AndRepr} 
    Let \Cref{ass:AinitialSigmaFieldIntro} hold. Then, for any strategy $\theta\in \mathbb{H}_{\bmo}^2$, $\kappa:=\xi + \rho \mathbb{E}[\int_0^T \theta_s \ddd \widehat{W}_s^0\vert \mathcal{F}_T^0]$ is in $L^2(\mathcal{F}_T,\mathbb{Q})$ and of the form $\kappa=\xi+\int_0^T \rho \Pi^0(\theta)_s \ddd \widehat{W}_s^0$ with $\rho \Pi^0(\theta)\in \mathbb{H}_{\bmo}^2$.
\end{corollary}

\begin{proof} 
    Using \Cref{lemma:La}, we obtain the identity
    $\kappa=\xi + \int_0^T \rho \Pi^0(\theta) \ddd \widehat{W}_s^0$. By \Cref{lemma:zBMOozBMOOld} $\Pi^0(\theta)$ is in $\mathbb{H}_{\bmo}^2$ and since $\rho$ is bounded and $\mathcal{F}_0$-measurable $\rho \Pi^0(\theta)$ is in $\mathbb{H}_{\bmo}^2$. Since moreover $\xi$ is bounded we obtain together with \Cref{lemma:BMOqMartAllMoments}.(ii) that $\kappa$ is in  $L^2(\mathcal{F}_T,\mathbb{Q})$.
\end{proof}

\begin{lemma}\label{lemma:weakinP1EquivWeakinP2ForAllp}
    Let $X^n$, $n\in \N$, and $X$ be $\R$-valued random variables. Then  $X^n\rightarrow X$ weakly in $L^p(\mathbb{Q}) $ for all $p\in [1,\infty)$ if and only if $X^n\rightarrow X$ weakly in $L^p(\mathbb{P})$ for all $p\in [1,\infty)$.
\end{lemma}

\begin{proof}
    We only prove one implication, since the converse follows by interchanging $\mathbb{P}$ and $\mathbb{Q}$. 

    Assume that $X^n\rightarrow X$ weakly in $L^p(\mathbb{Q})$ for every $p\in [1,\infty)$. Let $p\in (1,\infty)$. By \hyperref[item:RadonNikodymDensMuNuMoments4]{\Cref*{proposition:ChangeOfMeasureMuNu}.4}, there exists $r>1$ such that $\frac{\ddd \mathbb{P}}{\ddd \mathbb{Q}}\in L^r(\mathbb{Q})$. Since $X^n,X\in L^s(\mathbb{Q})$ for every $s<\infty$, Hölder's inequality yields $X^n,X\in L^p(\mathbb{P})$. Define $p':=p/(p-1)$ and let $\psi\in L^{p'}(\mathbb{P})$. Then 
    \begin{align*}
        \mathbb{E}^{\mathbb{P}}\left[(X^n-X)\psi\right]
        =\mathbb{E}^{\mathbb{Q}}\left[(X^n-X)\frac{\ddd \mathbb{P}}{\ddd \mathbb{Q}}\psi\right]. 
    \end{align*}
    If we can argue that there is some $q\in (1,\infty)$ such that $\frac{\ddd \mathbb{P}}{\ddd \mathbb{Q}}\psi \in L^q(\mathbb{Q})$, we are done. We start with $q,u\in (1,\infty)$, $u':=u/(u-1)$ and we are going to choose $q,u$ more precisely later. We have
    \begin{align*}
        \mathbb{E}^{\mathbb{Q}}\left[\abs{\psi \frac{\ddd \mathbb{P}}{\ddd \mathbb{Q}}}^q\right]
        &=\mathbb{E}^{\mathbb{P}}\left[ \left(\frac{\ddd \mathbb{P}}{\ddd \mathbb{Q}}\right)^{q-1} \abs{\psi}^q\right]\\
        &\le \left(\mathbb{E}^{\mathbb{P}}\left[\abs{\psi}^{qu}\right]\right)^{\frac{1}{u}} \left(\mathbb{E}^{\mathbb{P}}\left[\left(\frac{\ddd \mathbb{P}}{\ddd \mathbb{Q}}\right)^{(q-1)u'}\right]\right)^{\frac{1}{u'}}\\
        &=\left(\mathbb{E}^{\mathbb{P}}\left[\abs{\psi}^{qu}\right]\right)^{\frac{1}{u}} \left(\mathbb{E}^{\mathbb{Q}}\left[\left(\frac{\ddd \mathbb{P}}{\ddd \mathbb{Q}}\right)^{(q-1)u'+1}\right]\right)^{\frac{1}{u'}}
    \end{align*}
    If we can choose $q, u\in (1,\infty)$ in such a way that $1 \le qu \le p'$ and $1\le (q-1)u'+1\le  r$, we are done. By substituting $u'=u/(u-1)$, we obtain that this is equivalent to finding $q, u\in (1,\infty)$ in such a way that $q-1\le \frac{(r-1)(u-1)}{u}$ and $qu \le p'$. Hence, for $1<u<p'$ and $q:=1+\frac{1}{2}\min\{\frac{(r-1)(u-1)}{u}, \frac{p'}{u}-1\}$, we obtain the desired inequalities and also $u,q\in (1,\infty)$. Thus $X^n\to X$ weakly in $L^p(\mathbb{P})$ for every $p\in(1,\infty)$. Hence, also $X^n\rightarrow X$ weakly in $L^1(\mathbb{P})$. 
\end{proof}

\subsection{Auxiliary BSDE Results and Proofs}\label{subsec:appendixAuxBSDEResults}

\begin{lemma}\label{lemma:ExistenceSoluBSDEsingleAgentProbForExponentialMFG}
    For $\kappa\in L^\infty(\mathcal{F}_T)$ and $\alpha\in \mathcal{A}$ the BSDE \eqref{BSDEBech} with terminal condition $\kappa$ 
    admits a unique solution $(Y^{\kappa},Z^{\kappa},U^{\kappa})\in \mathbb{S}^2(\mathbb{P})\times \mathbb{H}_{\bmo}^2(\mathbb{P},\R^{d^0})\times \mathbb{H}_{\bmo}^2(\mathbb{P}, \R^{d^\perp})$, and $Y^\kappa$ is even in $\mathbb{S}^\infty(\mathbb{P})$.
\end{lemma}

\begin{proof}
    First, since $\varphi$ is bounded and $\alpha$ is in $\mathcal{A}$ the generator $f(t,(z,u))=-z\varphi_t-\frac{\tabs{\varphi_t}^2}{2 \alpha}+\frac{\alpha}{2}\tabs{u}^2$ satisfies the quadratic growth and local Lipschitz conditions of \cite[Lemma~2.1]{hu2016multi}. Since in addition $\kappa$ is bounded, \cite[Lemma~2.1]{hu2016multi} yields a solution $(Y^{\kappa},Z^{\kappa},U^{\kappa})\in \mathbb{S}^\infty(\mathbb{P})\times \mathbb{H}_{\bmo}^2(\mathbb{P},\R^{d^0})\times \mathbb{H}_{\bmo}^2(\mathbb{P}, \R^{d^\perp})$ to the BSDE \eqref{BSDEBech} with terminal condition $\kappa$. It remains to show uniqueness in $\mathbb{S}^2(\mathbb{P})\times \mathbb{H}_{\bmo}^2(\mathbb{P},\R^{d^0})\times \mathbb{H}_{\bmo}^2(\mathbb{P}, \R^{d^\perp})$. To this end, let $(Y',Z',U')$ be a further solution of the BSDE \eqref{BSDEBech} in $\mathbb{S}^2(\mathbb{P})\times \mathbb{H}_{\bmo}^2(\mathbb{P})\times \mathbb{H}_{\bmo}^2(\mathbb{P})$. We define $\hat{Y}:=Y^\kappa-Y', \hat{Z}:=Z^\kappa-Z', \hat{U}:=U^\kappa-U'$. Then the process $(\hat{Y},\hat{Z},\hat{U})$ solves the BSDE 
    \begin{align}
        \hat{Y}_t&=\int_t^T  \frac{\alpha}{2}\left(\abs{U_s^\kappa}^2-\abs{U'_s}^2\right) \ddd s  -\int_t^T \hat{Z}_s \ddd \widehat{W}_s^0 -\int_t^T \hat{U}_s \ddd W_s^\perp\notag\\
        &=\int_t^T  \frac{\alpha}{2}\left(U_s^\kappa+U'_s\right)\hat{U}_s \ddd s  -\int_t^T \hat{Z}_s \ddd \widehat{W}_s^0 -\int_t^T \hat{U}_s \ddd W_s^\perp.
        \label{auxiliaryBSDEUnderPWUniqueReWrittenOld}
    \end{align}
    Since the market price of risk $\varphi$ is bounded and hence in $\mathbb{H}_{\bmo}^2(\mathbb{P})$ and $U^\kappa,U'$ are in $\mathbb{H}_{\bmo}^2$ and $\alpha$ is $\mathcal{F}_0$-measurable and bounded, by \Cref{proposition:ChangeOfMeasureMuNu}
    \begin{align*}
        \frac{\ddd \widehat{\mathbb{P}}^{U'}}{\ddd \mathbb{P}}\bigg\vert_{\mathcal{F}_t}:=\mathscr{E}\left(- \int_0^\cdot \varphi_s \ddd W_s^0+\int_0^\cdot \frac{\alpha}{2}\left(U_s^\kappa+U'_s\right) \ddd W_s^\perp\right)_t
    \end{align*}
    defines an equivalent martingale measure $\widehat{\mathbb{P}}^{U'}$ with independent  $\widehat{\mathbb{P}}^{U'}$-Brownian motions $\widehat{W}^0=W^0+\int_0^\cdot\varphi_s \ddd s$ and $\widehat{W}^{\perp, (U^\kappa,U')}:=W^\perp - \int_0^\cdot \frac{\alpha}{2} (U_s^\kappa+U_s') \ddd s$. The BSDE \eqref{auxiliaryBSDEUnderPWUniqueReWrittenOld} is written under the new measure $\widehat{\mathbb{P}}^{U'}$ as
    \begin{align}
         \hat{Y}_t&= -\int_t^T \hat{Z}_s \ddd \widehat{W}_s^{0} -\int_t^T \hat{U}_s \ddd \widehat{W}_s^{\perp,(U^\kappa,U')}. \label{HatYeq}
    \end{align}
    By \hyperref[item:HBMOmuEqHBMOnu3]{\Cref*{proposition:ChangeOfMeasureMuNu}.3}, the norms $\tnorm{\cdot}_{\mathbb{H}_{\bmo}^2( \widehat{\mathbb{P}}^{U'})}$ and $\tnorm{\cdot}_{\mathbb{H}_{\bmo}^2(\mathbb{P})}$ are equivalent. Hence, $\hat{Y}_t\in L^2(\widehat{\mathbb{P}}^{U'})$. Taking $\mathcal{F}_t$-conditional expectations under $\widehat{\mathbb{P}}^{U'}$ in \eqref{HatYeq} therefore yields $\hat{Y}_t=0$ for every $t\in [0,T]$ almost surely.  By continuity of $\hat{Y}$, it follows $\hat{Y}\equiv 0$ up to indistinguishability. Thus, also $\hat{Z}$ and $\hat{U}$ equal $0$ $\widehat{\mathbb{P}}^{U'}\otimes dt$-almost everywhere. Since the measure $\widehat{\mathbb{P}}^{U'}$  is equivalent to $\mathbb{P}$, we obtain uniqueness of the solution of the BSDE \eqref{BSDEBech} in $\mathbb{S}^2(\mathbb{P})\times \mathbb{H}_{\bmo}^2(\mathbb{P})\times \mathbb{H}_{\bmo}^2( \mathbb{P})$. 
\end{proof}

\begin{proof}[Proof of \Cref{prop:penalizationAlpha0}]
    We provide details, how the statement follows by known BSDE arguments. Let $\alpha>0$ be deterministic. We define $\Delta Y^\alpha:=Y^{\alpha}-Y^{L^2}$, $\Delta Z^{\alpha}:=Z^{\alpha}-Z^{L^2}$ and $\Delta U^{\alpha}:=U^{\alpha}-U^{L^2}$.

    We start by proving statement (i). By applying Itô's lemma we obtain for all $t\in [0,T]$
    \begin{align*}
        \abs{\Delta Y_t^\alpha}^2
        =\abs{\Delta Y_T^\alpha}^2 - \int_t^T 2 \Delta Y_s^\alpha \left(-\frac{\alpha}{2}\abs{U_s^\alpha}^2 \ddd s + \Delta Z_s^\alpha \ddd \widehat{W}_s^0 + \Delta U_s^\alpha \ddd \widehat{W}_s^\perp\right)
        -\int_t^T \abs{\Delta Z_s^\alpha}^2 \ddd s -\int_t^T \abs{\Delta U_s^\alpha}^2 \ddd s.
    \end{align*}
    Since $\Delta Y_T^\alpha=0$ we thus obtain
    \begin{align}
        &\abs{\Delta Y_t^{\alpha}}^2 + \int_t^T \abs{\Delta Z_s^{\alpha}}^2 \ddd s + \int_t^T \abs{\Delta U_s^{\alpha}}^2 \ddd s \notag\\
        &\le \norm{\Delta Y^{\alpha}}_{\mathbb{S}^\infty} \int_t^T \alpha \abs{U_s^\alpha}^2\ddd s
        -\int_t^T 2 \Delta Y_s^{\alpha} \Delta Z_s^{\alpha} \ddd \widehat{W}_s^0 - \int_t^T 2 \Delta Y_s^{\alpha} \Delta U_s^\alpha \ddd \widehat{W}_s^\perp. \label{EstimateDeltaYAlphaSingle}
    \end{align}
    Since $\tnorm{Y^\alpha}_{\mathbb{S}^\infty}\le \tnorm{\xi}_{L^\infty}$ according to \Cref{proposition:BSDEEqualMinimalSupersoluPlusExAndUniqueness} and $\tnorm{Y^{L^2}}_{\mathbb{S}^\infty} \le \tnorm{\xi}_{L^\infty}$, since $Y_t^{L^2}=\mathbb{E}^{\mathbb{Q}}[\xi\vert \mathcal{F}_t]$, we obtain $\tnorm{\Delta Y^\alpha}_{\mathbb{S}^\infty}\le 2\tnorm{\xi}_{L^\infty}$. Since, moreover $Z^\alpha,Z^{L^2},U^\alpha$ and $U^{L^2}$ are in $\mathbb{H}_{\bmo}^2$ the last two terms in estimate \eqref{EstimateDeltaYAlphaSingle} are $\mathbb{Q}$-martingale increments. Taking $\mathcal{F}_t$-conditional expectations w.r.t.\ the measure $\mathbb{Q}$ in \eqref{EstimateDeltaYAlphaSingle} we obtain 
    \begin{align}
        \mathbb{E}^{\mathbb{Q}}\left[\int_t^T \abs{\Delta Z_s^\alpha}^2 \ddd s \bigg \vert \mathcal{F}_t\right]
        + \mathbb{E}^{\mathbb{Q}}\left[\int_t^T \abs{\Delta U_s^\alpha}^2 \ddd s \bigg \vert \mathcal{F}_t\right]
        \le \alpha \norm{\Delta Y^\alpha}_{\mathbb{S}^\infty}\mathbb{E}^{\mathbb{Q}}\left[\int_t^T \abs{U_s^\alpha}^2 \ddd s \bigg \vert \mathcal{F}_t \right]. \label{ineqDeltaZAlphaL2}
    \end{align}
    By the BSDE \eqref{DiffBSDEunderQAsDifferential} and  the BSDE \eqref{KappaBSDEAlpha0} with terminal condition $\kappa=\xi$, we have 
    \begin{equation}
        \Delta Y_t^\alpha=\frac{\alpha}{2}\mathbb{E}^{\mathbb{Q}}\left[\int_t^T \tabs{U_s^\alpha}^2\ddd s\middle \vert \mathcal{F}_t\right]. \label{DelatYAlphaL2}
    \end{equation}
    Hence, inserting \eqref{DelatYAlphaL2} into  \eqref{ineqDeltaZAlphaL2} and using that by \Cref{proposition:BSDEEqualMinimalSupersoluPlusExAndUniqueness} there is some constant $C>0$ such that, for all deterministic $\alpha>0$, it holds  $\tnorm{U^\alpha}_{\mathbb{H}_{\bmo}^2}^2\le C$, we obtain that there is some constant $C>0$ such that for all deterministic $\alpha>0$ we have
    \begin{equation*}
        \norm{\Delta Z^\alpha}_{\mathbb{H}_\bmo^2(\mathbb{Q})}+ \norm{\Delta U^\alpha}_{\mathbb{H}_\bmo^2(\mathbb{Q})}\le C \alpha.
    \end{equation*}
    Since $\tnorm{\cdot}_{\mathbb{H}_{\bmo}^2(\mathbb{P})}$ and $\tnorm{\cdot}_{\mathbb{H}_{\bmo}^2(\mathbb{Q})}$ are equivalent (cf. \hyperref[item:HBMOmuEqHBMOnu3]{\Cref*{proposition:ChangeOfMeasureMuNu}.3})
    it also follows that there is a constant $C>0$ such that for all $\alpha>0$ 
    \begin{align*}
        \norm{U^{\alpha}-U^{L^2}}_{\mathbb{H}_{\bmo}^2(\mathbb{P})}+\norm{Z^{\alpha}-Z^{L^2}}_{\mathbb{H}_{\bmo}^2(\mathbb{P})}<C \alpha.
    \end{align*}

    Next, we prove statement (ii). Since $\Delta Y_T^\alpha=0$, we obtain
    \begin{align}
        \Delta Y_t^{\alpha}&=\Delta Y_T^{\alpha}+\int_t^T \frac{\alpha}{2}\abs{U_s^{\alpha}}^2\ddd s -\int_t^T \Delta Z_s^{\alpha} \ddd \widehat{W}_s^0-\int_t^T \Delta U_s^{\alpha} \ddd \widehat{W}_s^\perp\notag\\
        &=\int_t^T \frac{\alpha}{2}\abs{U_s^{\alpha}}^2\ddd s -\int_t^T \Delta Z_s^{\alpha} \ddd \widehat{W}_s^0-\int_t^T \Delta U_s^{\alpha} \ddd \widehat{W}_s^\perp.\label{DeltaYAlphaL2Single}
    \end{align}
    Taking $\mathcal{F}_t$-conditional expectations in \eqref{DeltaYAlphaL2Single}  w.r.t.\ the measure $\mathbb{Q}$ and using that $\Delta Z^\alpha$ and $\Delta U^\alpha$ are in $\mathbb{H}_{\bmo}^2$ and thus the stochastic integrals in \eqref{DeltaYAlphaL2Single} are true $\mathbb{Q}$-martingale increments, we obtain 
    \begin{align*}
        \Delta Y_t^{\alpha}
        &=\frac{\alpha}{2}\mathbb{E}^{\mathbb{Q}}\left[\int_t^T \abs{U_s^{\alpha}}^2\ddd s\bigg \vert \mathcal{F}_t\right].
    \end{align*}
    By the bound \eqref{UnBound} from \Cref{proposition:BSDEEqualMinimalSupersoluPlusExAndUniqueness} and since $\Delta Y^\alpha$ is càdlàg, the claim follows.
\end{proof}

\begin{proof}[Proof of \Cref{lemma:BSDEVarepsBSuperConv}]
    Let $B\in L^\infty(\mathcal{F}_T)$, $\varepsilon\in [-1,1]$, $(Y^{\infty, \xi +\varepsilon B}, Z^{\infty, \xi +\varepsilon B},U^{\infty, \xi +\varepsilon B})\in \mathbb{S}^\infty\times \mathbb{H}_\bmo^2\times \mathbb{H}_\bmo^2$ be the unique minimal supersolution to \hyperref[definition:minimalBSDEgXi]{BSDE$(g,\xi+ \varepsilon B)$} and let $(Y^{\infty, \xi}, Z^{\infty, \xi},U^{\infty, \xi})\in \mathbb{S}^\infty\times \mathbb{H}_\bmo^2\times \mathbb{H}_\bmo^2$ be the unique minimal supersolution to  \hyperref[definition:minimalBSDEgXi]{BSDE$(g,\xi)$}. Let $A^{\infty, \xi +\varepsilon B}$ and $A^{\infty, \xi}$ be its corresponding (càdlàg) increasing adapted process with $A_0^{\infty, \xi +\varepsilon B}=A_0^{\infty,\xi}=0$ (cf.\ \Cref{definition:minimalBSDEgXi},  \Cref{DefSupersoluByProcessK}). In particular, $A^{\infty, \xi +\varepsilon B}$ and $A^{\infty,\xi}$ are of finite variation and we obtain from \Cref{DefSupersoluByProcessK}
    \begin{align}
        &Y_t^{\infty, \xi}=\xi- \int_t^T Z_r^{\infty, \xi} \ddd \widehat{W}_r^0 + (A_T^{\infty, \xi} - A_t^{\infty, \xi}), \quad t\in [0,T], \text{ and} \label{YInftyXiwithAt}\\
        &Y_t^{\infty, \xi+ \varepsilon B}=\xi+ \varepsilon B- \int_t^T Z_r^{\infty,\xi+\varepsilon B} \ddd \widehat{W}_r^0 + (A_T^{\infty,\xi+ \varepsilon B}-A_t^{\infty,\xi+ \varepsilon B}), \quad t\in [0,T]. \label{YInftyXiPlusVarepsBwithAt}
    \end{align}
    We define $\Delta Y^{\infty, \varepsilon}:= Y^{\infty,\xi+ \varepsilon B}-Y^{\infty, \xi},\Delta Z^{\infty, \varepsilon}:= Z^{\infty,\xi+ \varepsilon B}-Z^{\infty, \xi},\Delta U^{\infty, \varepsilon}:= U^{\infty,\xi+ \varepsilon B}-U^{\infty, \xi}$, and $\Delta A^{\infty, \varepsilon}:= A^{\infty,\xi+ \varepsilon B}-A^{\infty, \xi}$. By Itô's lemma and noting that any jump of $\Delta Y^{\infty, \varepsilon}$ is equal to minus the jump of $\Delta A^{\infty, \varepsilon}$, we obtain 
    \begin{align*}
        \abs{\Delta Y_t^{\infty, \varepsilon}}^2&=\abs{\varepsilon B}^2 - \int_t^T 2 \Delta Y_s^{\infty, \varepsilon} \Delta Z_s^{\infty, \varepsilon} \ddd \widehat{W}_s^0 + \int_t^T 2\Delta Y_{s-}^{\infty, \varepsilon} \ddd(\Delta A_s^{\infty, \varepsilon})\\
        &\qquad - \int_t^T \abs{\Delta Z_s^{\infty, \varepsilon}}^2 \ddd s- \sum_{t<s\le T} \abs{\Delta A_s^{\infty, \varepsilon}-\Delta A_{s-}^{\infty, \varepsilon}}^2.
    \end{align*}
    Since $\Delta Y^{\infty, \varepsilon}$ is bounded in $\mathbb{S}^\infty$ and $\Delta Z^{\infty, \varepsilon}$ is in $\mathbb{H}_\bmo^2$,  the integral w.r.t.\ $\widehat{W}^0$ is a $\mathbb{Q}$-martingale increment. Thus, taking $\mathcal{F}_t$-conditional expectations under  $\mathbb{Q}$ yields
    \begin{align}
        &\abs{\Delta Y_t^{\infty, \varepsilon}}^2 + \mathbb{E}^{\mathbb{Q}}\left[\int_t^T \abs{\Delta Z_s^{\infty, \varepsilon}}^2 \ddd s \middle \vert \mathcal{F}_t\right]+\mathbb{E}^{\mathbb{Q}}\left[\sum_{t<s\le T} \abs{\Delta A_s^{\infty, \varepsilon}-\Delta A_{s-}^{\infty, \varepsilon}}^2 \middle \vert \mathcal{F}_t\right]\notag\\
        &=\mathbb{E}^{\mathbb{Q}}\left[\abs{\varepsilon B}^2 + \int_t^T 2\Delta Y_{s-}^{\infty, \varepsilon} \ddd(\Delta A_s^{\infty, \varepsilon})  \middle \vert \mathcal{F}_t\right]\notag\\
        &\le \varepsilon^2 \norm{B}_{L^\infty}^2 + 2 \norm{\Delta Y^{\infty, \varepsilon}}_{\mathbb{S}^\infty} \left(\mathbb{E}^{\mathbb{Q}}\left[A_T^{\infty, \xi + \varepsilon B}- A_t^{\infty, \xi + \varepsilon B}\middle \vert \mathcal{F}_t\right]+\mathbb{E}^{\mathbb{Q}}\left[A_T^{\infty, \xi }- A_t^{\infty, \xi }\middle \vert \mathcal{F}_t\right]\right). \label{EqBMODeltaZinftyVareps}
    \end{align}
    Since $Z^{\infty,\xi},Z^{\infty,\xi+ \varepsilon B}$ are in $\mathbb{H}_\bmo^2$, the integrals w.r.t.\ $\widehat{W}^0$ in \eqref{YInftyXiwithAt} and \eqref{YInftyXiPlusVarepsBwithAt} are $\mathbb{Q}$-martingale increments. Hence, taking $\mathcal{F}_t$-conditional expectations under the measure $\mathbb{Q}$ and using that $\tnorm{Y^{\infty, \xi}}_{\mathbb{S}^\infty}\le \tnorm{\xi}_{L^\infty}$ and $\tnorm{Y^{\infty,\xi+ \varepsilon B}}_{\mathbb{S}^\infty}\le \tnorm{\xi+ \varepsilon B}_{L^\infty}$ by \Cref{prop:penalization}, yields 
    \begin{align}
        &\mathbb{E}^{\mathbb{Q}}\left[A_T^{\infty,\xi}-A_t^{\infty,\xi}\middle \vert \mathcal{F}_t\right]=Y_t^{\infty,\xi}-\mathbb{E}^{\mathbb{Q}}\left[\xi\vert \mathcal{F}_t\right]\le 2\norm{\xi}_{L^\infty}, \label{AinftyxicondexpLe2Xi}\\
        &\mathbb{E}^{\mathbb{Q}}\left[A_T^{\infty,\xi+\varepsilon B}-A_t^{\infty,\xi+ \varepsilon B}\middle \vert \mathcal{F}_t\right]=Y_t^{\infty,\xi+\varepsilon B}-\mathbb{E}^{\mathbb{Q}}\left[\xi+ \varepsilon B\vert \mathcal{F}_t\right]\le 2 \norm{\xi+ \varepsilon B}_{L^\infty}\le  2(\norm{\xi}_{L^\infty}+ \norm{B}_{L^\infty}). \label{AinftyxiPlusVarepscondexpLe2Xi}
    \end{align}
    Let $(Y^{\infty, \xi -\tabs{\varepsilon} \tnorm{B}_{L^\infty}}, Z^{\infty, \xi -\tabs{\varepsilon} \tnorm{B}_{L^\infty}},U^{\infty, \xi -\tabs{\varepsilon} \tnorm{B}_{L^\infty}}),\ (Y^{\infty, \xi +\tabs{\varepsilon} \tnorm{B}_{L^\infty}}, Z^{\infty, \xi +\tabs{\varepsilon} \tnorm{B}_{L^\infty}},U^{\infty, \xi +\tabs{\varepsilon} \tnorm{B}_{L^\infty}}) \in \mathbb{S}^\infty\times \mathbb{H}_\bmo^2\times \mathbb{H}_\bmo^2$ be the unique minimal supersolution to \hyperref[definition:minimalBSDEgXi]{BSDE$(g,\xi- \tabs{\varepsilon} \tnorm{B}_{L^\infty})$} and \hyperref[definition:minimalBSDEgXi]{BSDE$(g,\xi+ \tabs{\varepsilon} \tnorm{B}_{L^\infty})$}. The following monotonicity and cash-additivity for minimal supersolutions is a direct consequence of the definition of minimal supersolutions, for a more detailed proof, see proof of \cite[Proposition~3.3]{drapeau2013minimal}. Since $\xi-\tabs{\varepsilon} \tnorm{B}_{L^\infty}\le \xi + \varepsilon B \le \xi + \tabs{\varepsilon} \tnorm{B}_{L^\infty}$, we obtain by monotonicity 
    \begin{align*}
        Y_t^{\infty, \xi-\tabs{\varepsilon} \tnorm{B}_{L^\infty}}\le Y_t^{\infty, \xi + \varepsilon B}\le Y_t^{\infty, \xi +\tabs{\varepsilon} \norm{B}_{L^\infty}}.
    \end{align*}
    Since the generator $g$ does not depend on $Y$, it is straightforward to conclude cash-additivity
    \begin{align*}
        Y^{\infty, \xi-\tabs{\varepsilon} \tnorm{B}_{L^\infty}}=Y^{\infty, \xi} - \tabs{\varepsilon} \norm{B}_{L^\infty}, \qquad Y^{\infty, \xi + \tabs{\varepsilon} \norm{B}_{L^\infty}}=Y^{\infty, \xi}+\tabs{\varepsilon} \norm{B}_{L^\infty}.
    \end{align*}
    Hence,
    \begin{align*}
        Y_t^{\infty, \xi}-\tabs{\varepsilon} \tnorm{B}_{L^\infty}\le Y_t^{\infty, \xi + \varepsilon B}\le Y_t^{\infty, \xi} +\tabs{\varepsilon} \norm{B}_{L^\infty}
    \end{align*}
    and since $\Delta Y^{\infty, \varepsilon}$ is in addition càdlàg, we get
    \begin{align}
        \norm{\Delta Y^{\infty, \varepsilon}}_{\mathbb{S}^\infty}
        =\norm{Y^{\infty, \xi +\varepsilon B}-Y^{\infty, \xi}}_{\mathbb{S}^\infty}\le \tabs{\varepsilon} \norm{B}_{L^\infty}. \label{DeltaYinftyVarpesLevarespB}
    \end{align}
    Inserting \eqref{AinftyxicondexpLe2Xi}, \eqref{AinftyxiPlusVarepscondexpLe2Xi} and \eqref{DeltaYinftyVarpesLevarespB} into \eqref{EqBMODeltaZinftyVareps} yields the estimate \eqref{ZinftyXIplusvareps}.
\end{proof}

\end{document}